\documentclass{aastex7}
\usepackage{newtxtext,newtxmath}
\usepackage[T1]{fontenc}
\usepackage{graphicx}	
\usepackage{amsmath}	
\usepackage{multirow}
\usepackage{threeparttable}
\usepackage{color}
\usepackage{CJK}
\usepackage{placeins}

\shorttitle{}
\shortauthors{Wang et al.}

\begin{document}
\begin{CJK*}{UTF8}{gbsn}

\title{Observations of 174 pulsars at 8.60~GHz using the TMRT}

\correspondingauthor{Zhen Yan, Zhi-Qiang Shen}

\author[orcid=0000-0002-5400-6622]{Xiao-Wei Wang}
\affiliation{State Key Laboratory of Radio Astronomy and Technology, Shanghai Astronomical Observatory, Chinese Academy of Sciences, Shanghai 200030, China}
\affiliation{Shanghai Astronomical Observatory, Chinese Academy of Sciences, Shanghai 200030, China}
\email{xiaoweiwang@shao.ac.cn}

\author[orcid=0000-0002-9322-9319]{Zhen Yan}
\affiliation{State Key Laboratory of Radio Astronomy and Technology, Shanghai Astronomical Observatory, Chinese Academy of Sciences, Shanghai 200030, China}
\affiliation{Shanghai Astronomical Observatory, Chinese Academy of Sciences, Shanghai 200030, China}
\affiliation{School of Astronomy and Space Sciences, University of Chinese Academy of Sciences, Beijing 100049, China}
\email[show]{yanzhen@shao.ac.cn}

\author[orcid=0000-0003-3540-8746]{Zhi-Qiang Shen}
\affiliation{State Key Laboratory of Radio Astronomy and Technology, Shanghai Astronomical Observatory, Chinese Academy of Sciences, Shanghai 200030, China}
\affiliation{Shanghai Astronomical Observatory, Chinese Academy of Sciences, Shanghai 200030, China}
\affiliation{School of Astronomy and Space Sciences, University of Chinese Academy of Sciences, Beijing 100049, China}
\affiliation{School of Physical Science and Technology, ShanghaiTech University, Shanghai 201210, China}
\email[show]{zshen@shao.ac.cn}

\author[orcid=0000-0002-1868-9665]{Rong-Bing Zhao}
\affiliation{State Key Laboratory of Radio Astronomy and Technology, Shanghai Astronomical Observatory, Chinese Academy of Sciences, Shanghai 200030, China}
\affiliation{Shanghai Astronomical Observatory, Chinese Academy of Sciences, Shanghai 200030, China}
\affiliation{School of Astronomy and Space Sciences, University of Chinese Academy of Sciences, Beijing 100049, China}
\email{}

\author[orcid=0000-0001-6613-1247]{Ya-Jun Wu}
\affiliation{State Key Laboratory of Radio Astronomy and Technology, Shanghai Astronomical Observatory, Chinese Academy of Sciences, Shanghai 200030, China}
\affiliation{Shanghai Astronomical Observatory, Chinese Academy of Sciences, Shanghai 200030, China}
\affiliation{School of Astronomy and Space Sciences, University of Chinese Academy of Sciences, Beijing 100049, China}
\email{}


\author[orcid=0009-0005-4491-7739]{Zhi-Peng Huang}
\affiliation{School of Optoelectronic Information Engineering, Hubei University of Education, Wuhan 430205, China}
\affiliation{Institute of Astronomy and High Energy Physics, Hubei University of Education, Wuhan 430205, China}
\email{}

\author[orcid=0009-0000-3250-8931]{Rui Wang}
\affiliation{School of Information Engineering, Sanming University, Sanming 365004, China}
\email{}

\author[orcid=0000-0002-2953-7376]{Kuo Liu}
\affiliation{State Key Laboratory of Radio Astronomy and Technology, Shanghai Astronomical Observatory, Chinese Academy of Sciences, Shanghai 200030, China}
\affiliation{Shanghai Astronomical Observatory, Chinese Academy of Sciences, Shanghai 200030, China}
\email{}

\author[orcid=0000-0002-8617-2510]{Chu-Yuan Zhang}
\affiliation{Shanghai Astronomical Observatory, Chinese Academy of Sciences, Shanghai 200030, China}
\affiliation{School of Astronomy and Space Sciences, University of Chinese Academy of Sciences, Beijing 100049, China}
\email{}

\author[orcid=0009-0007-2754-0495]{Fan Yang}
\affiliation{Shanghai Astronomical Observatory, Chinese Academy of Sciences, Shanghai 200030, China}
\affiliation{School of Astronomy and Space Sciences, University of Chinese Academy of Sciences, Beijing 100049, China}
\email{}

\author[orcid=0009-0004-0226-3952]{Zhen-Long Liao}
\affiliation{Shanghai Astronomical Observatory, Chinese Academy of Sciences, Shanghai 200030, China}
\affiliation{School of Astronomy and Space Sciences, University of Chinese Academy of Sciences, Beijing 100049, China}
\email{}

\author[orcid=0009-0000-5645-1079]{Yang-Yang Lin}
\affiliation{Shanghai Astronomical Observatory, Chinese Academy of Sciences, Shanghai 200030, China}
\affiliation{College of Science, Shanghai University, Shanghai 200444, China}
\email{}

\begin{abstract}
We present simultaneous observations of 174 pulsars at 2.25 and 8.60~GHz with the Shanghai Tianma Radio Telescope (TMRT). Using updated timing ephemerides derived from the 2.25~GHz data, we phase-aligned and combined multi-epoch 8.60~GHz observations to improve sensitivity. All 174 pulsars were detected at both frequencies, including 169 non-recycled pulsars and five recycled pulsars. For non-recycled pulsars, the period--width relations follow $W_{10} \propto P^{-0.26\pm0.07}$ and $P^{-0.27\pm0.10}$ at 2.25 and 8.60~GHz, respectively, where $W_{10}$ is the width at 10\% of the profile peak. Among the 117 pulsars included in the pulse width evolution analysis, seven show clear profile broadening from 2.25 to 8.60~GHz. Eight pulsars show fractional changes in $W_{10}$ exceeding 50\% in magnitude, with four exhibiting narrowing and four broadening. Inferred geometric emission heights are typically below 500~km at both frequencies. The flux density modulation index varies non-monotonically with dispersion measure (DM), with the DM range of strongest modulation shifting from $\sim30~\mathrm{pc~cm^{-3}}$ at 2.25~GHz to $\sim80~\mathrm{pc~cm^{-3}}$ at 8.60~GHz. Broadband spectral fits for 172 pulsars show that 67 are best described by single power-law spectra (weighted mean spectral index of $-1.51$ and standard deviation of $0.40$), while the remaining sources exhibit more complex spectral behavior. All pulsars best described by broken power-law spectra show spectral steepening above the break frequency. Finally, we find that pulsar pseudo-luminosity exhibits the strongest correlation with spin-down luminosity at both frequencies when the pulse duty cycle and beam solid angle are taken into account.
\end{abstract}

\section{Introduction}
\label{sec:intro}

Despite decades of observational efforts, the physical processes responsible for pulsars' coherent radio emission and the location of the emission region remain uncertain. Multi-frequency observations are therefore crucial for developing a comprehensive picture of pulsar radio emission across a broad frequency range (e.g., \citealt{Johnston08, Jankowski18}). However, the frequency coverage of existing observations is highly uneven. Historically, most pulsar observations have been conducted at or below $\sim$1.4~GHz (e.g., \citealt{lorimer95, Posselt21, whx23}). In recent years, systematic observations and studies at low frequencies ($\lesssim$300~MHz) have expanded rapidly, enabled by the Green Bank Telescope (GBT; \citealt{McEwen20}), the LOw-Frequency ARray (LOFAR; e.g., \citealt{phs15, Kondratiev16, bkk16, Bilous20}), the Murchison Widefield Array (MWA; e.g., \citealt{Xue17, Murphy17, lbm25}), and the Long Wavelength Array (LWA; \citealt{kts25}). By contrast, observations at frequencies of several GHz and above remain comparatively limited. This scarcity is largely attributable to the steep radio spectra of most pulsars, commonly described by $S_\nu \propto \nu^{\alpha_{\rm{s}}}$, with reported mean spectral indices of $-1.4$ to $-1.8$ (e.g., \citealt{Sieber73, mgj94, Maron00, Bates13, Jankowski18}). Consequently, pulsar flux densities decrease rapidly with increasing frequency, making high-frequency detections observationally demanding. This imbalance is evident in the Australia Telescope National Facility (ATNF) Pulsar Catalogue (v2.6.5; \citealt{Manchester05}): 3020 of 4303 listed pulsars ($\sim$70\%) have cataloged flux density values at 1.4~GHz, whereas only 516 ($\sim$12\%) have measurements above 2~GHz, and merely seven ($\sim$0.2\%) have measurements above 8~GHz. Although these catalog entries do not encompass every high-frequency detection reported in the literature, they illustrate how poorly pulsars have been characterized at high radio frequencies.

Integrated pulse profiles provide one of the most direct observational probes of the radio emission geometry of pulsars. Formed by folding hundreds to thousands of individual pulses, these profiles represent one-dimensional cuts through the emission beam and generally exhibit stable shapes spanning a wide range of widths and morphologies (e.g., \citealt{Lyne88, Posselt21}). Pulse profiles can consist of single, double, or multiple components, motivating empirical descriptions such as the core--cone model \citep{Rankin83, rankin93}, the patchy beam model \citep{Lyne88}, and the fan beam model \citep{dyks10, wpz14}. The frequency evolution of pulse profiles provides additional information about the geometry and altitude of the radio-emitting region. Observationally, pulse widths and component separations often decrease with increasing frequency (e.g., \citealt{thorsett91, Chen14}). This trend is commonly interpreted within the framework of "radius-to-frequency mapping" (RFM; \citealt{Komesaroff70, Cordes78}), in which high-frequency radiation originates at lower altitudes, closer to the neutron star surface. High-frequency observations may therefore probe regions deeper within the magnetosphere above the polar cap and provide constraints that are difficult to obtain from low-frequency observations alone.

Broadband flux density measurements provide complementary constraints on the physics of pulsar radio emission. Measurements over a wide frequency range are needed to determine whether a pulsar spectrum follows a single power law or exhibits more complex features, such as spectral curvature or breaks (e.g., \citealt{Sieber73, Maron00, Jankowski18}). Although their interpretation is generally model-dependent, such spectral departures can help test predictions of specific models for pulsar radio emission (e.g., \citealt{Kramer96, lmb99, kf13}), constrain the properties of the magnetospheric pair plasma (e.g., \citealt{ggm02}), or probe propagation effects in the immediate pulsar environment (e.g., \citealt{Kijak11b, rla16}). Knowledge of pulsar radio spectra is also important for constraining the luminosity function of the Galactic pulsar population \citep{Bates13}. In addition to the intrinsic frequency dependence of their radio spectra, observed pulsar flux densities can exhibit temporal variations on different timescales due to interstellar scintillation (e.g., \citealt{Scheuer68, Rickett69, Rickett84}). Flux density variations caused by interstellar scintillation on short timescales (typically minutes to hours) have been investigated across a broad frequency range (e.g., \citealt{cordes86, mss96, jnk98, mms07, wvm22}). In contrast, probing longer-term variations caused by scintillation involves dedicated, extended monitoring campaigns, which have been conducted mainly at relatively low frequencies (e.g., $\lesssim1.4$~GHz; \citealt{chp70, sdc90, Stinebring00, Kumamoto21, Gitika23}), while comparable studies at frequencies of several GHz and above remain relatively limited (e.g., \citealt{Jankowski18}).

Considerable effort has been devoted to observing pulsars at relatively high radio frequencies (e.g., above 8~GHz; \citealt{Sieber75, Bartel78, Morris81, wjk93, Kramer94, sgg95, Xilouris95, Xilouris96, kxj97, kjdw97, mkt97, mkw04, Lohmer08, Keith11, Maron13, Johnston06, Zhao17, lyw19}), with the detection of pulsed radio emission from pulsars to date reaching as high as 138~GHz (for PSR~J0358+5413; \citealt{torne17}), which provides valuable insights into pulsar radio emission. The principal obstacle to expanding current high-frequency pulsar samples is the limited sensitivity imposed by the steep radio spectra of most pulsars. According to the radiometer equation \citep{lorimer04}, when the telescope, receiver, bandwidth, and other observing parameters are fixed, the minimum detectable flux density decreases as $S_{\min}\propto t_{\rm int}^{-1/2}$, where $t_{\rm int}$ is the effective integration time. The sensitivity of high-frequency pulsar observations can therefore be improved either by extending individual observations or by phase-aligning and combining data obtained over multiple epochs. The latter approach can take advantage of archival data but requires an accurate timing ephemeris that remains valid throughout the entire observing span, particularly for pulsars affected by glitches (e.g., \citealt{els11}) and/or substantial timing noise (e.g., \citealt{hlk10}).

The capability of the Shanghai Tianma Radio Telescope (TMRT) to perform simultaneous pulsar observations at 2.25 and 8.60~GHz was demonstrated by \citet{yan18} in pioneering work as early as 2018. This simultaneous observation mode has further been used to study magnetars and interstellar scintillation (e.g., \citealt{wys25, hys26}). In addition, as an early demonstration of the multi-epoch co-add approach, we leveraged dual-frequency TMRT observations to derive updated timing ephemerides from the 2.25~GHz data, which we then used to phase-align and combine the simultaneously acquired 8.60~GHz data. This approach led to the detection of nine recycled pulsars and increased the number of recycled pulsars with published pulse profiles above 8~GHz from four to eleven \citep{Wang24}.

\begin{figure*}[ht!]
    \centering
    \begin{minipage}{0.49\textwidth}
        \centering
        \includegraphics[width=\linewidth]{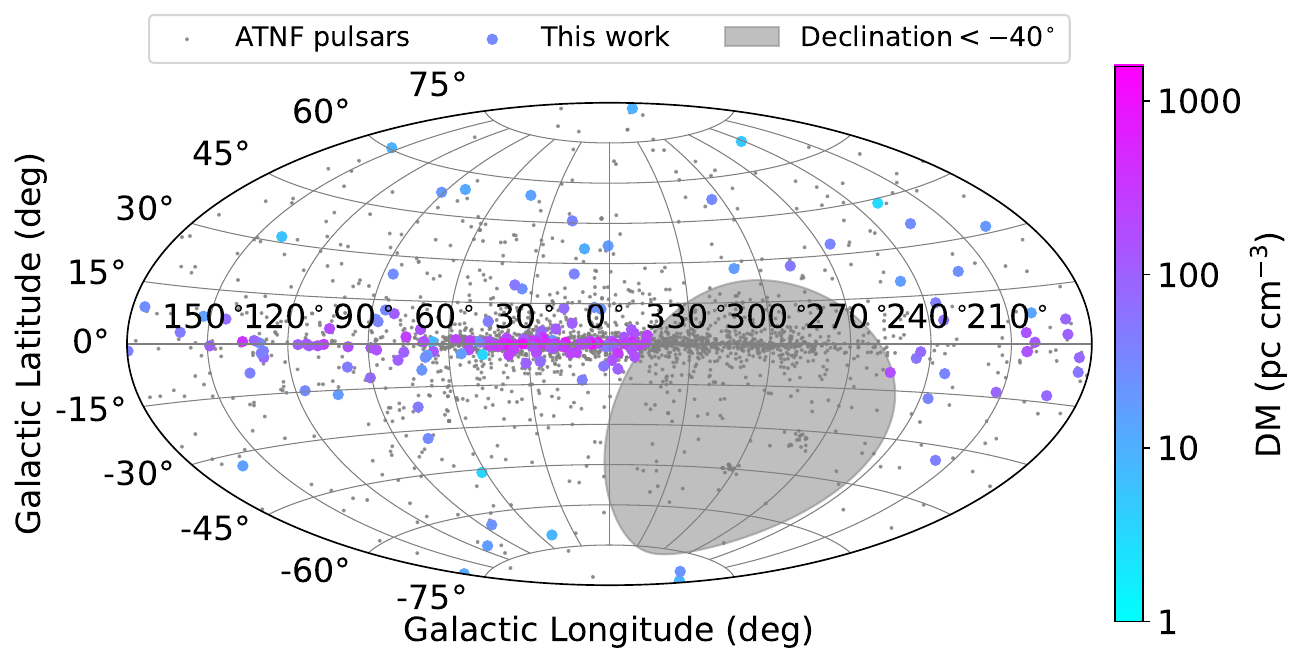}
    \end{minipage}
    \hfill
    \begin{minipage}{0.49\textwidth}
        \centering
        \includegraphics[width=\linewidth]{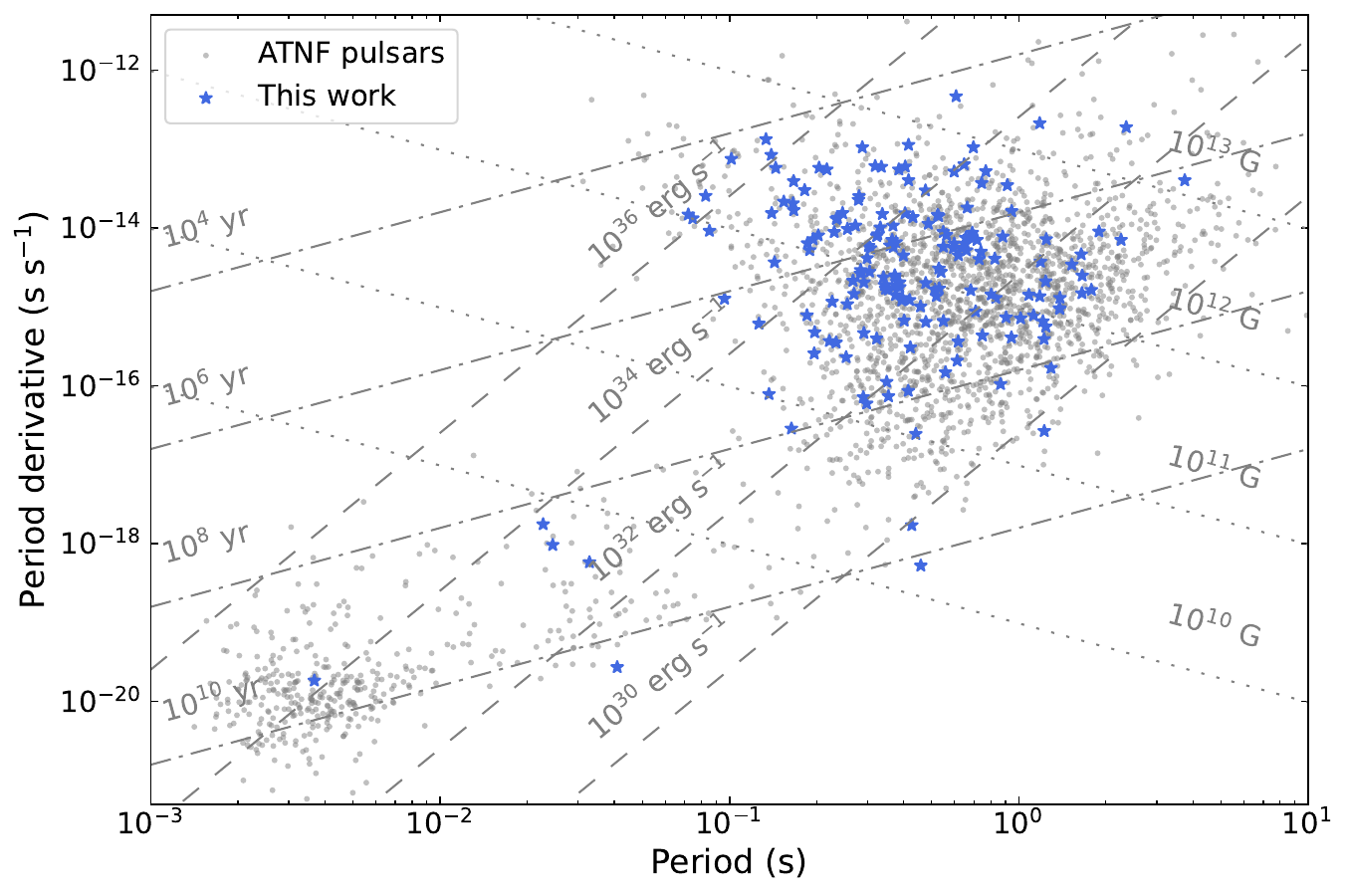}
    \end{minipage}

    \caption{Left panel: Galactic distribution of the 174 pulsars in our sample (colored circles), along with the known pulsar population from the ATNF Pulsar Catalogue (gray dots). The gray shaded area shows the region with declination $<-40^\circ$. Right panel: $P$--$\dot{P}$ diagram of the 174 pulsars in our sample (blue stars), overlaid on the known pulsar population (gray dots). Lines of constant surface magnetic field strength $B_{\rm{s}}$ (dotted), characteristic age $\tau_{\rm{c}}$ (dash-dotted), and spin-down luminosity $\dot{E}$ (dashed) are provided for reference.}
    \label{fig:population_overview}
\end{figure*}

Following our previous work, we analyze a substantially larger collection of simultaneous 2.25 and 8.60~GHz observations obtained with the TMRT, primarily by phase-aligning and combining data from multiple epochs. We report the detection of 174 pulsars at 8.60~GHz, including 169 non-recycled pulsars (also called ``normal'' pulsars), four mildly recycled pulsars, and one fully recycled pulsar (we empirically refer to fully recycled pulsars as those with spin period $P<10$~ms, and to mildly recycled pulsars as those with $10~\rm ms<P<100$~ms and low surface magnetic field strengths ($B_{\rm s}<10^{10}~$G); cf. \citealt{tlk12}). The Galactic distribution of the detected pulsars and their locations in the period--period derivative ($P$--$\dot{P}$) diagram are shown in Figure~\ref{fig:population_overview}. In the following, we will concentrate on the frequency evolution of integrated pulse profiles, pulse widths, flux density variability, broadband radio spectra, and radio pseudo-luminosities for pulsars in our sample. Section~\ref{sec:obs} describes our observations, while Section~\ref{sec:reduction_analysis} details the data reduction and analysis. The results and discussion are presented in Section~\ref{sec:result_discussion}, and our main conclusions are summarized in Section~\ref{sec:5}.

\section{Observations}
\label{sec:obs}
The data presented in this work comprise simultaneous observations of 174 pulsars at 2.25 and 8.60~GHz obtained with the TMRT. The Modified Julian Date (MJD) ranges covered by the analyzed observations for each pulsar are listed in Table~\ref{table:basic observing parameters and results}. Observations were conducted with the S/X dual-band receiver, which provides simultaneous frequency coverage of 2.2--2.3~GHz in the S-band and 8.2--9.0~GHz in the X-band. In each band, signals from two circular polarizations were sampled and digitized using the Digital Backend System (DIBAS; \citealt{Yan15, yan18}), whose functionalities are inherited from the Green Bank Ultimate Pulsar Processing Instrument \citep{GUPPI}. The data were recorded at center frequencies of 2.25 and 8.60~GHz with nominal bandwidths of 500 and 1000~MHz, respectively, with the usable bandwidths being approximately 100 and 800~MHz after band-edge excision.

Most data were acquired using an incoherent-dedispersion online-folding mode. In both bands, the data were folded in real time into 30~s subintegrations using ephemerides obtained either from the ATNF Pulsar Catalogue or through dedicated TMRT timing campaigns. Each subintegration comprised 1024 phase bins and 512 frequency channels per band, except for a small number of observations recorded with 2048 frequency channels per band. The resulting data were written to local storage in 8-bit \textsc{PSRFITS} format \citep{PSRCHIVE}, with all four Stokes parameters ($I, Q, U, V$) retained. A small subset of data was acquired in incoherently dedispersed pulsar search mode. For these observations, total-intensity (Stokes $I$) data were recorded at the same center frequencies and nominal bandwidths in 8-bit \textsc{PSRFITS} format, with a sampling time of $131.072~\mu$s and 512 frequency channels per band.

The integration time for each observation was primarily chosen according to its scientific objective and the expected flux density of the target. Most observations were conducted as part of routine timing programs, with typical integration times of 5--30 min for non-recycled pulsars and 1--3 h for recycled pulsars. We also included a subset of long-track observations, typically lasting $\gtrsim$3~h, that were originally conducted for interstellar scintillation studies.

We caution that our pulsar sample is subject to several selection effects. First, TMRT observations are generally restricted to pulsars with declinations $\gtrsim-40^\circ$ to ensure favorable observing conditions. Second, because our sample includes only pulsars detected at 8.60~GHz, it may be biased toward sources that are intrinsically brighter or have flatter radio spectra, as well as toward those for which longer effective integration times were available. Statistical properties inferred from this sample should therefore be interpreted with appropriate caution. These limitations, however, do not affect the primary aim of this work, namely to provide a large dataset of high-frequency pulsar observations obtained with the TMRT.

\subsection{The System Equivalent Flux Density of the TMRT at 2.25 and 8.60~GHz}
\label{sec:sefd}
Since we use the radiometer equation to estimate the mean flux densities of the pulsars observed in this work (see Section~\ref{sec:reduction_analysis}), it is important to characterize the system equivalent flux density (SEFD) of the TMRT, whose designed optimal elevation is approximately $50^\circ$. We first extracted the S- and X-band SEFD measurements reported by \citet{wzy16} over an elevation range of $\sim10^{\circ}$--$80^\circ$ (see their Figures~16 and 18) and fitted each band with a fifth-order polynomial to characterize the general elevation dependence of the SEFD.

\begin{figure}
    \centering
    \includegraphics[width=0.5\linewidth]{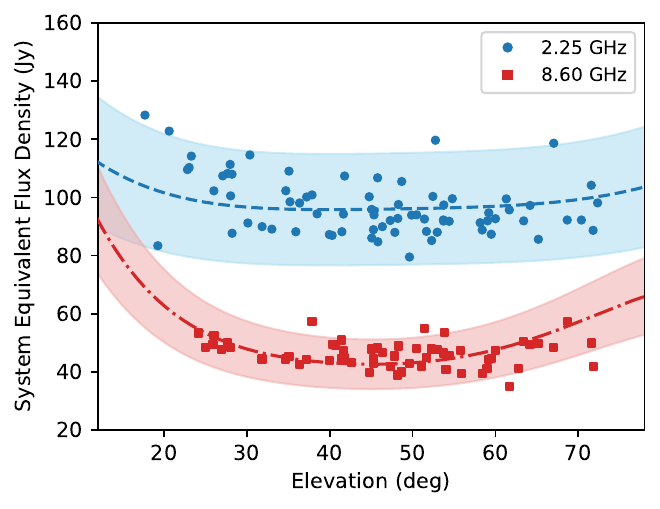}
    \caption{Elevation dependence of the TMRT SEFD at 2.25 and 8.60~GHz. The blue circles and red squares represent SEFD measurements derived from on--off observations of bright radio sources at 2.25 and 8.60~GHz, respectively (see Section~\ref{sec:sefd}). The dashed and dash-dotted curves show the adopted fifth-order polynomial relations at the two observing frequencies, with coefficients listed in Table~\ref{tab:sefd_coeff}. The shaded regions denote the assumed $\pm$20\% fractional uncertainties for the SEFD derived from the corresponding polynomial.}
    \label{fig:sefd_el_plot}
\end{figure}

The measurements of \citet{wzy16} were obtained during a single observing epoch for each band and therefore may not fully represent epoch-to-epoch variations in the SEFD. Therefore, we collected flux calibrator observations at multiple epochs from the archive database of the TMRT. Each calibration observation consisted of an on-source and off-source pointing, with the latter typically offset by $1^\circ$ in right ascension or declination. The calibrators were bright radio sources (primarily 3C286 and 3C380), with flux densities at 2.25 and 8.60~GHz determined using the polynomial expressions reported by \citet{pb17}. The SEFD measurements were then derived as $S_{\rm src}P_{\rm off}/(P_{\rm on}-P_{\rm off})$, where $S_{\rm src}$ is the flux density of the source, and $P_{\rm on}$ and $P_{\rm off}$ denote the mean baseline power density of the on- and off-source pointing, respectively. This procedure is similar to that described by \citet{etc13} (see their Appendix~B and Equation~15). The resulting SEFD measurements are shown in Figure~\ref{fig:sefd_el_plot}. We then adjusted only the constant term of the previously obtained best-fitting polynomial in each band to minimize the root-mean-square error (RMSE) relative to the multi-epoch SEFD measurements, thereby accounting for potential epoch-to-epoch variations while preserving the overall elevation-dependent trend determined from \citet{wzy16}. The resulting RMSEs are 9.3~Jy (fractional RMSE of 0.09) and 5.4~Jy (fractional RMSE of 0.11) at 2.25 and 8.60~GHz, respectively. The final adopted elevation-dependent SEFD (in Jy) is expressed as
\begin{equation}
    \label{eq:sefd_elevation}
    \mathrm{SEFD}_{\nu}(\theta)
    = \sum_{k=0}^{5} a_{k,\nu}\theta^k,
\end{equation}
where $\theta$ is the mean elevation angle of the observation (in degrees) and the coefficients $a_{k,\nu}$ are listed in Table~\ref{tab:sefd_coeff}. We further adopt a conservative fractional uncertainty of 20\% for the SEFD given by Equation~\ref{eq:sefd_elevation}, which approximately encompasses the overall scatter of the SEFD measurements about the adopted relations (Figure~\ref{fig:sefd_el_plot}). The minimum SEFD achieved at intermediate elevations reflects the design of the TMRT, which is optimized for an elevation of approximately $50^\circ$.

A caveat is that currently only two usable calibration observations at 2.25~GHz and none at 8.60~GHz are available at elevations below $20^\circ$. Consequently, the SEFD relations given by Equation~\ref{eq:sefd_elevation} are less directly constrained by our multi-epoch SEFD measurements in this low-elevation regime.

\begin{deluxetable}{lcccccc}
\tablecaption{Coefficients of the fifth-order polynomial (see Equation~\ref{eq:sefd_elevation}) describing the elevation dependence of the TMRT SEFD at 2.25 and 8.60~GHz.}
\label{tab:sefd_coeff}

\tablehead{
\colhead{$\nu~$(GHz)} &
\colhead{$a_0$} &
\colhead{$a_1$} &
\colhead{$a_2$} &
\colhead{$a_3$} &
\colhead{$a_4$} &
\colhead{$a_5$}
}

\startdata
$2.25$ &
$1.4930\times10^{2}$ &
$-4.6272\times10^{0}$ &
$1.5406\times10^{-1}$ &
$-2.4432\times10^{-3}$ &
$1.7942\times10^{-5}$ &
$-4.3919\times10^{-8}$ \\
$8.60$ &
$2.0210\times10^{2}$ &
$-1.4227\times10^{1}$ &
$5.3379\times10^{-1}$ &
$-1.0478\times10^{-2}$ &
$1.0499\times10^{-4}$ &
$-4.1144\times10^{-7}$ \\
\enddata
\end{deluxetable}

\section{Data Reduction and Analysis}
\label{sec:reduction_analysis}

During offline data reduction, search-mode data were folded with \textsc{DSPSR}\footnote{\url{https://dspsr.sourceforge.net/}} \citep{DSPSR} to produce archive files with 30~s subintegrations, 512 frequency channels, and 1024 phase bins. Folding-mode data recorded with 2048 frequency channels were frequency-scrunched to 512 channels using the \texttt{pam} program in \textsc{PSRCHIVE}\footnote{\url{https://psrchive.sourceforge.net/}} \citep{PSRCHIVE}. Although full-Stokes data were recorded in the online-folding mode, the subsequent analysis was restricted to total intensity, because the absence of contemporaneous noise-diode observations precluded reliable polarization calibration.

RFI was first mitigated automatically with the \textsc{CLFD}\footnote{\url{https://github.com/v-morello/clfd}} package \citep{CLFD}. The resulting archives were then inspected visually, and residual RFI was excised interactively using the \texttt{pazi} program in \textsc{PSRCHIVE}. Observations severely affected by RFI, instrumental failures, or other factors that compromised data quality (such as 8.60~GHz observations obtained during rainfall) were excluded from further analysis. For most pulsars, the fraction of zapped subintegrations was below 10\% at both frequencies, although it tended to be slightly higher at 8.60~GHz. As individual observations varied in duration and some were excluded at only one frequency, the number of usable observations and total effective integration times can differ between the two bands for individual pulsars, as listed in Table~\ref{table:basic observing parameters and results}.

After RFI excision, each observation was scrunched in time and frequency using the \textsc{PSRCHIVE} program \texttt{pam}, yielding a single total-intensity pulse profile for each observing epoch and frequency band. Multiple observing epochs were available for most pulsars. To improve the signal-to-noise ratio (S/N), the single-epoch profiles were phase-aligned and co-added separately at 2.25 and 8.60~GHz, following the procedure described and validated in \citet{Wang24}. In that work, the robustness of the multi-epoch summation technique was demonstrated using PSR~J0358+5413 (B0355+54), for which the profile obtained from a single continuous observation of $\sim$10~h was found to be morphologically consistent with that obtained by summing 43 observations spanning $\sim$500 days with a comparable total integration time.

The mean flux densities at 2.25 and 8.60~GHz ($S_{2.25}$ and $S_{8.60}$) were estimated using the radiometer equation \citep{lorimer04, lrf11}. For a folded pulse profile with $N_{\rm bin}$ phase bins, the root-mean-square (rms) noise (in Jy) in each phase bin is given by
\begin{equation}
    \sigma_{\mathrm{rms},\nu}
    =
    \frac{\beta\,\mathrm{SEFD}_{\nu}(\theta)}
    {\sqrt{
        n_{\mathrm{pol}}\,
        \Delta\nu\,
        T_{\mathrm{int},\nu}/N_{\rm bin}
    }},
    \label{eq:radiometer_bin}
\end{equation}
where $\mathrm{SEFD}_\nu(\theta)$ is determined from Equation~\ref{eq:sefd_elevation}, $\Delta\nu$ and $T_{\mathrm{int},\nu}$ are the effective bandwidth and integration time remaining after RFI excision, respectively, $n_{\mathrm{pol}}=2$ is the number of summed polarizations, and $\beta \approx 1$ is the digitization loss factor adopted for the 8-bit TMRT data. The mean flux density is then calculated as
\begin{equation}
    S_{\nu}
    =
    \frac{\sum_{i=1}^{N_{\rm on}}\sigma_{\mathrm{rms},\nu}
    \left(S/N\right)_i}{N_{\rm bin}}
     ,
    \label{eq:mean_flux}
\end{equation}
where $N_{\rm on}$ is the number of phase bins within the on-pulse region and $(S/N)_i$ is the S/N of the $i$th on-pulse bin relative to the rms of the off-pulse region.

Two methods were used to determine the final mean flux density reported for a given pulsar at a given frequency. First, for pulsars detected in every usable observing epoch within the relevant frequency band (i.e., the peak S/N $>3$ within the expected on-pulse region), we estimated the flux density at each epoch using Equations~\ref{eq:radiometer_bin} and \ref{eq:mean_flux} and adopted the mean of the resulting flux density time series $\langle S_\nu \rangle$ as the reported mean flux density. Second, for pulsars that were not individually detected in one or more epochs, the mean flux density was instead measured directly from the summed profile (including those non-detection epochs). For a summed profile formed by co-adding $N_\nu$ epochs of observation at frequency $\nu$, we adopted the following effective SEFD in the radiometer equation:
\begin{equation}
    \mathrm{SEFD}_{\mathrm{eff},\nu}
    =
    \frac{
        \sum_{i=1}^{N_\nu}
        n_{\mathrm{sub},i}n_{\mathrm{chan},i}
    }{
        \sum_{i=1}^{N_\nu}
            n_{\mathrm{sub},i}n_{\mathrm{chan},i}/
            \mathrm{SEFD}_{\nu}(\theta_i)
    },
\end{equation}
where $n_{\mathrm{sub},i}$ and $n_{\mathrm{chan},i}$ are the numbers of subintegrations and frequency channels, respectively, in the $i$th epoch after RFI excision.

\begin{figure}
    \centering
    \includegraphics[width=0.4\linewidth]{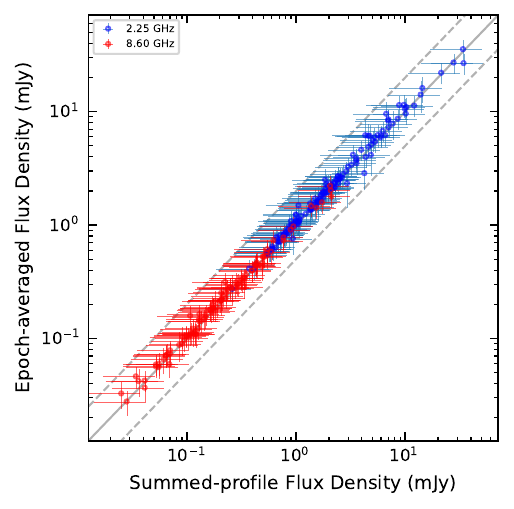}
    \caption{Comparison of flux densities derived from the summed profiles with the mean values obtained from individual-epoch measurements. Blue and red symbols denote measurements at 2.25 and 8.60~GHz, respectively. The solid gray line indicates equality, and the dashed lines indicate deviations by a factor of two.}
    \label{fig:flux_comparison}
\end{figure}

The former procedure provided flux density measurements for 150 pulsars at 2.25~GHz and 100 pulsars at 8.60~GHz. For these pulsars, the uncertainty in the mean flux density was estimated as $\sqrt{(0.20 {\langle S_\nu \rangle})^2 + \left(\frac{\sigma_{S_\nu}}{\sqrt{N}}\right)^2}$, where $\sigma_{S_{\nu}}$ is the standard deviation of the flux density time series, $N$ is the number of epochs, and the 20\% fractional term accounts for the conservatively assumed uncertainty in the SEFD (see Section~\ref{sec:sefd}). For the remaining pulsars, whose flux densities were measured from the summed profiles, we adopted a conservative fractional uncertainty of 50\%. To assess whether these two procedures introduce systematic differences in the derived flux densities, we also applied the summed-profile method to pulsars for which flux densities were already derived from individual-epoch measurements, and compared the resulting flux densities with the epoch-averaged values. Figure~\ref{fig:flux_comparison} shows this comparison. The two estimates agree well at both observing frequencies over more than two orders of magnitude in flux density, with no evident systematic offset.

To measure pulse widths, each summed profile was fitted with a sum of Gaussian components to generate a noiseless template. The pulse widths at 50\% and 10\% of the profile peak ($W_{50}$ and $W_{10}$) were then derived from these templates. For pulsars with an interpulse, the width measurement was restricted to the main pulse feature. The noiseless templates and derived widths were visually inspected; where baseline fluctuations affected the template fits, the fitting was further restricted to the selected on-pulse regions. In addition, a width measurement was considered valid only when the corresponding intensity level exceeded the rms noise ($\sigma_{\rm rms}$) measured in a manually selected off-pulse region. The associated measurement uncertainties were estimated by repeating the width calculation after shifting the relevant intensity threshold by $\pm\sigma_{\rm rms}$. Because the resulting upper and lower uncertainties were frequently asymmetric, the larger of the two was adopted as a conservative uncertainty. Applying these criteria, we obtained valid $W_{50}$ measurements for 174 pulsars at 2.25~GHz ($W_{50,2.25}$) and 169 pulsars at 8.60~GHz ($W_{50,8.60}$), together with valid $W_{10}$ measurements for 166 pulsars at 2.25~GHz ($W_{10,2.25}$) and 126 pulsars at 8.60~GHz ($W_{10,8.60}$).

\section{Results and Discussion}
\label{sec:result_discussion}

We report detections of 174 pulsars at both 2.25 and 8.60~GHz, including 169 non-recycled pulsars, four mildly recycled pulsars (PSRs~J0737$-$3039A, J1518+4904, J2007+2722, and J2222$-$0137), and one fully recycled pulsar (PSR~J0125$-$2327). The observing parameters and derived properties are summarized in Table~\ref{table:basic observing parameters and results}. Except for PSRs~J0528+2200, J1817$-$3618, J1825$-$0935, J1840+5640, and J1901$-$0906, multi-epoch observations were phase-aligned and summed to increase the effective integration time and thus improve the S/N of the integrated pulse profiles. The faintest pulsar we detected at 8.60~GHz, PSR~J2330$-$2005, has an estimated mean flux density of $3\pm2~\mu$Jy. For 125 pulsars ($\sim$72\% of the sample), our observations provide the first reported detections above 8~GHz. Figure~\ref{fig:xband_profile} displays the integrated pulse profiles for all 174 pulsars at 8.60~GHz, and Figure~\ref{fig:sband_profile} shows the corresponding 2.25~GHz profiles.

\subsection{Comparison with Previous Flux Density Measurements Obtained at 8--9~GHz}

\begin{figure}
    \centering
    \includegraphics[width=0.5\linewidth]{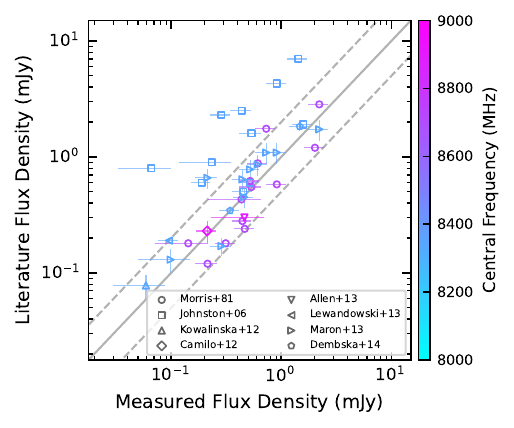}
    \caption{Comparison of the 8.60~GHz flux densities measured in this work with previously published measurements at 8--9~GHz. Symbol colors denote the central frequency of each literature measurement. The solid gray line indicates equality, while the dashed lines indicate deviations by a factor of two. Note that the flux densities reported by \citet{Morris81} and \citet{Johnston06} have no quoted uncertainties}.
    \label{fig:flux_comparison_literature}
\end{figure}

Figure~\ref{fig:flux_comparison_literature} compares our 8.60~GHz flux density measurements with 40 previously published measurements of 30 pulsars at comparable frequencies of 8--9~GHz from \citet{Morris81}, \citet{Johnston06}, \citet{Camilo12}, \citet{kkm12}, \citet{Allen2013}, \citet{Lewandowski13}, \citet{Maron13}, and \citet{Dembska14}. Of these, 31 agree with our results to within a factor of two after accounting for the reported uncertainties. The largest discrepancy is found for PSR~J1730$-$3350, for which we measured a flux density of $0.07\pm0.03$~mJy at 8.60~GHz, compared with that of 0.8~mJy reported by \citet{Johnston06} at 8.356~GHz. The remaining eight discrepant measurements involve seven pulsars from \citet{Johnston06} (PSRs~J0630$-$2834, J0659+1414, J0738$-$4042, J0742$-$2822, J0922+0638, J0953+0755, and J1752$-$2806) and one from \citet{Maron13} (PSR~J2018+2839). Note that published measurements can also differ substantially from one another, as illustrated by PSR~J0953+0755, for which \citet{Morris81} and \citet{Johnston06} reported its flux densities to be 0.58 and 4.3~mJy at 8.7 and 8.356~GHz, respectively.

A systematic offset is found for the 11 pulsars also observed by \citet{Johnston06}, with mean and median flux density ratios ($S_{\rm{TMRT}} / S_{\rm{literature}}$) of 0.39 and 0.26, respectively, compared with 1.03 and 0.84 for the remaining 29 literature measurements. The origin of this systematic offset remains unclear, and further independent flux density measurements at comparable frequencies are needed to investigate its cause.

\begin{figure}[htbp]
    \centering
    \includegraphics[width=0.95\linewidth]{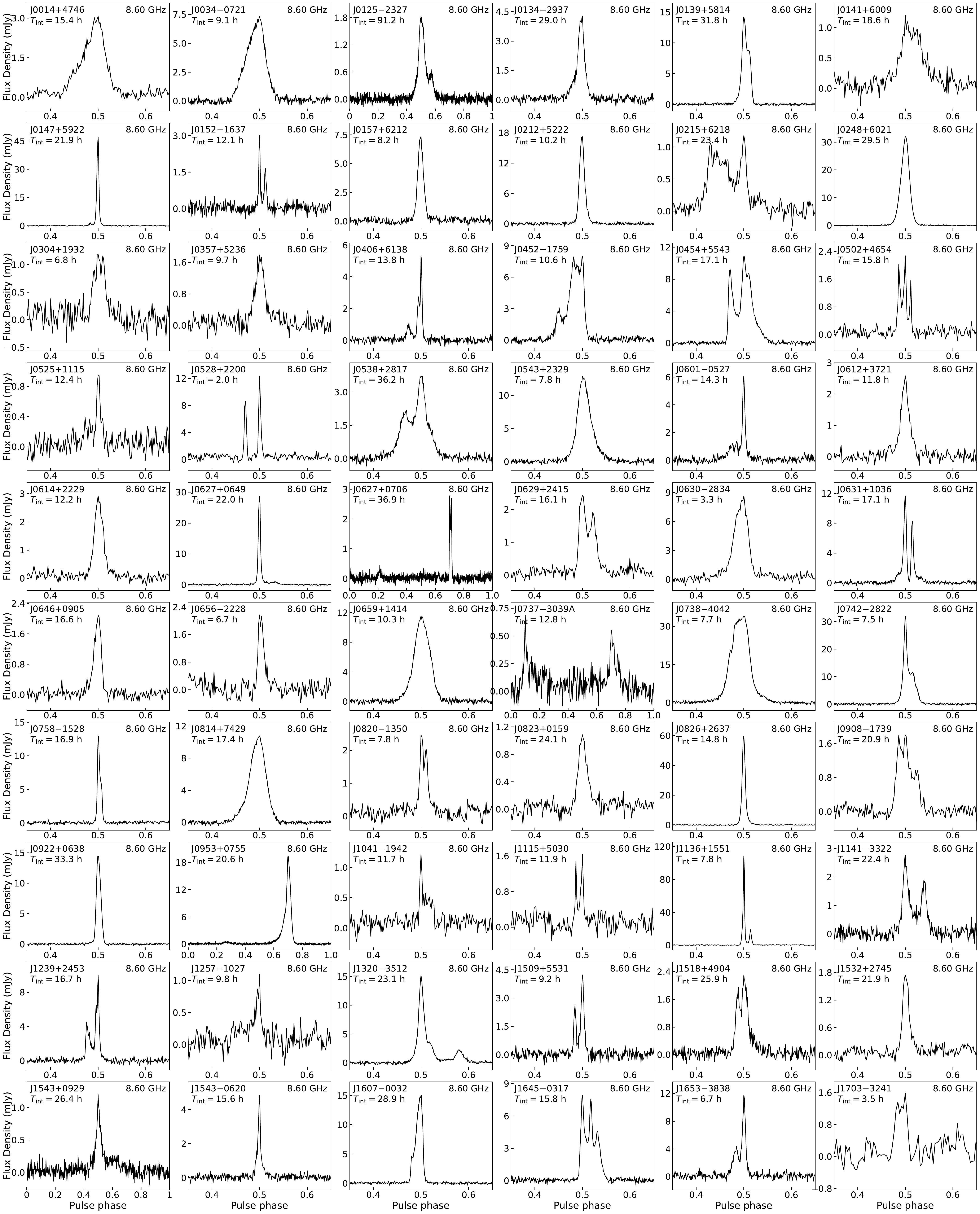}
    \caption{Integrated pulse profiles for 174 pulsars at 8.60~GHz. The peak of each profile is aligned at pulse phase 0.5. For profiles with an interpulse, the peak of the main pulse is instead aligned at phase 0.7. The main pulse of PSR~J0737$-$3039A is identified as the dominant component at 2.25~GHz (see Figure~\ref{fig:sband_profile}). In some cases, profiles are downsampled by factors of 2 or 4 to improve the S/N.}
    \label{fig:xband_profile}
\end{figure}
\addtocounter{figure}{-1}
\begin{figure}[htbp]
    \centering
    \includegraphics[width=0.95\linewidth]{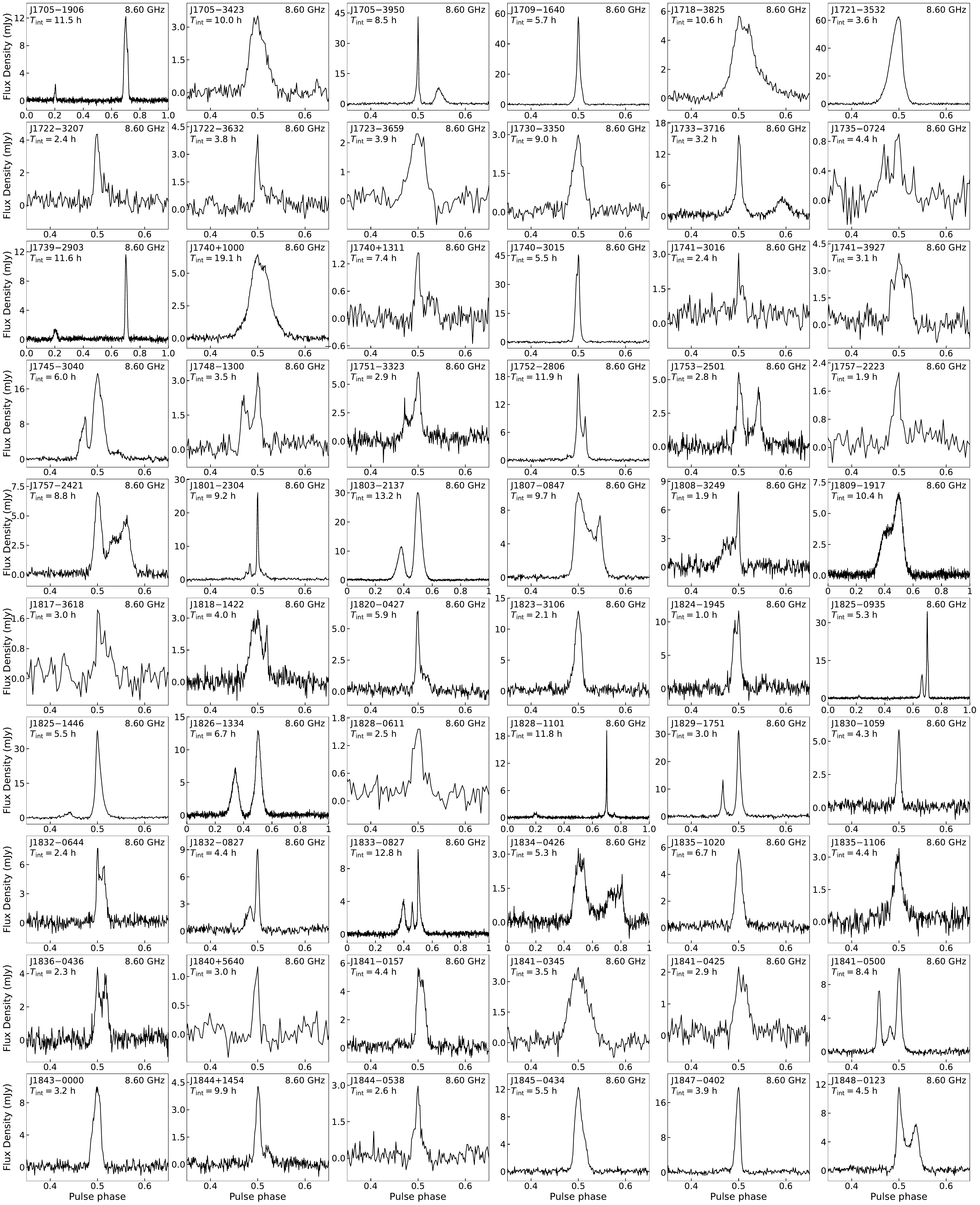}
    \caption{continued.}
\end{figure}
\addtocounter{figure}{-1}
\begin{figure}[htbp]
    \centering
    \includegraphics[width=0.95\linewidth]{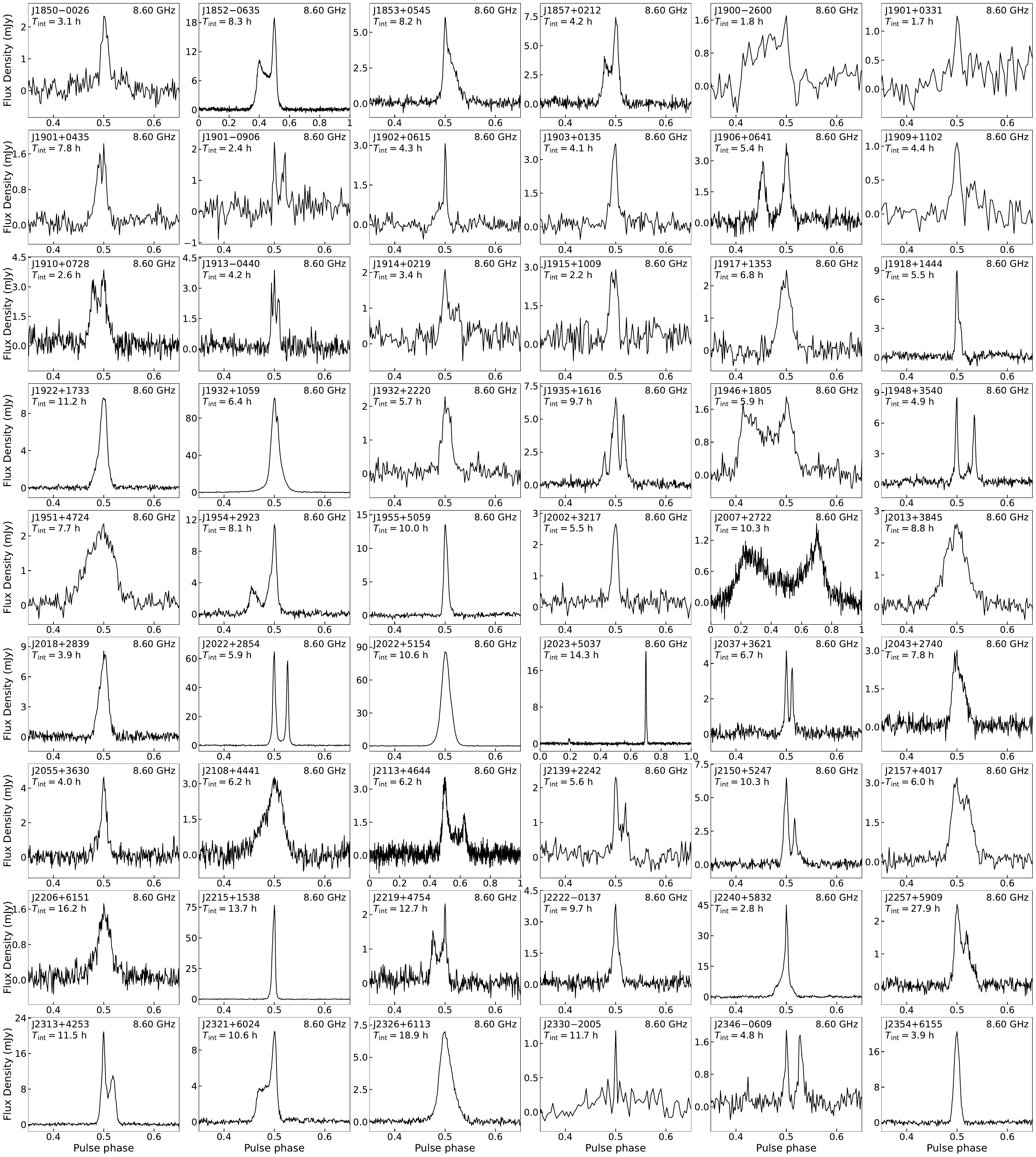}
    \caption{continued.}
\end{figure}

\startlongtable
\begin{longrotatetable}
\tabletypesize{\footnotesize}
\begin{deluxetable}{lccccccccccccc}

\tablecaption{Observing parameters and derived properties for 174 pulsars observed with the TMRT at 2.25 and 8.60~GHz. For each pulsar, the table lists the names, spin period, dispersion measure (DM), observing span, number of observations, effective integration times after RFI excision, mean flux densities, and the pulse widths measured at 50\% and 10\% of the peak intensity at the two observing frequencies. The final column indicates previous observations above 8~GHz reported in the literature, where ``n'' denotes no previous report and the flags ``f'' and ``p'' denote published flux densities and pulse profiles, respectively.}
\label{table:basic observing parameters and results}
\tablehead{
    \multicolumn{1}{l}{PSRJ} & \colhead{PSRB} & \colhead{$P$} & \colhead{DM} & \colhead{Obs. span} &
    \colhead{$N_{2.25}$/$N_{8.60}$} & \colhead{$T_{2.25}$/$T_{8.60}$} &
    \colhead{$S_{2.25}$} & \colhead{$S_{8.60}$} &
    \colhead{$W_{50,2.25}$} & \colhead{$W_{50,8.60}$} &
    \colhead{$W_{10,2.25}$} & \colhead{$W_{10,8.60}$} & \colhead{Prev. $>$8~GHz}\\
    \multicolumn{1}{l}{} & \colhead{} & \colhead{(ms)} & \colhead{(pc cm$^{-3}$)} & \colhead{(MJD)} &
    \colhead{} & \colhead{(h/h)} &
    \colhead{(mJy)} & \colhead{(mJy)} &
    \colhead{(deg)} & \colhead{(deg)} &
    \colhead{(deg)} & \colhead{(deg)} & \colhead{}
}

\startdata
J0014+4746 & B0011+47 & 1240.7 & 30.4 & 58809$-$60765 & 108/65 & 30.7/15.4 & 2.46$\pm$1.23\tablenotemark{a} & 0.13$\pm$0.07\tablenotemark{a} & 15.1$\pm$1.4 & 18.3$\pm$2.8 & 41.9$\pm$4.2 & 38.0$\pm$9.1 & n\\
J0034$-$0721 & B0031$-$07 & 943.0 & 16.1 & 58809$-$59394 & 35/34 & 7.9/9.1 & 6.23$\pm$1.41 & 0.31$\pm$0.06 & 13.4$\pm$0.4 & 15.8$\pm$1.1 & 33.4$\pm$1.4 & 29.9$\pm$2.1 & f+p\\
J0125$-$2327 & \nodata & 3.7 & 9.6 & 59916$-$60765 & 47/43 & 101.7/91.2 & 1.56$\pm$0.32 & 0.15$\pm$0.03 & 33.1$\pm$22.9 & 17.2$\pm$1.8 & 55.6$\pm$4.6 & 55.2$\pm$8.8 & n\\
J0134$-$2937 & \nodata & 137.0 & 21.8 & 59302$-$60723 & 97/85 & 35.9/29.0 & 1.12$\pm$0.56\tablenotemark{a} & 0.08$\pm$0.04\tablenotemark{a} & 3.9$\pm$0.2 & 4.9$\pm$0.7 & 16.5$\pm$1.1 & 15.8$\pm$3.5 & n\\
J0139+5814 & B0136+57 & 272.5 & 73.8 & 58915$-$59985 & 79/70 & 34.8/31.8 & 2.52$\pm$0.51 & 0.32$\pm$0.07 & 6.3$\pm$0.2 & 6.3$\pm$0.2 & 11.3$\pm$0.4 & 10.6$\pm$0.7 & f\\
J0141+6009 & B0138+59 & 1222.9 & 34.9 & 58915$-$60505 & 120/84 & 26.8/18.6 & 1.61$\pm$0.80\tablenotemark{a} & 0.04$\pm$0.02\tablenotemark{a} & 12.3$\pm$0.7 & 18.3$\pm$3.5 & 34.5$\pm$2.5 & \nodata & n\\
J0147+5922 & B0144+59 & 196.3 & 40.1 & 59744$-$60362 & 81/62 & 26.1/21.9 & 1.41$\pm$0.31 & 0.26$\pm$0.13\tablenotemark{a} & 2.1$\pm$0.4 & 1.4$\pm$0.4 & 9.1$\pm$0.7 & 3.2$\pm$0.4 & f+p\\
J0152$-$1637 & B0149$-$16 & 832.7 & 12.0 & 58809$-$59954 & 54/47 & 13.9/12.1 & 0.82$\pm$0.17 & 0.02$\pm$0.01\tablenotemark{a} & 5.6$\pm$0.4 & 4.9$\pm$4.2 & 8.8$\pm$0.4 & 7.0$\pm$1.4 & n\\
J0157+6212 & B0154+61 & 2351.7 & 30.2 & 58809$-$59986 & 66/44 & 12.6/8.2 & 1.09$\pm$0.23 & 0.10$\pm$0.05\tablenotemark{a} & 4.9$\pm$0.4 & 4.9$\pm$0.4 & 10.9$\pm$1.1 & 9.1$\pm$0.7 & n\\
J0212+5222 & \nodata & 376.4 & 38.2 & 59104$-$60008 & 52/60 & 9.6/10.2 & 1.35$\pm$0.34 & 0.25$\pm$0.05 & 4.9$\pm$0.2 & 4.2$\pm$0.2 & 11.3$\pm$1.1 & 8.8$\pm$0.7 & n\\
J0215+6218 & \nodata & 548.9 & 84.0 & 59029$-$60174 & 99/64 & 38.8/23.4 & 1.24$\pm$0.62\tablenotemark{a} & 0.07$\pm$0.04\tablenotemark{a} & 28.2$\pm$0.4 & 28.9$\pm$0.7 & 39.1$\pm$4.2 & \nodata & n\\
J0248+6021 & \nodata & 217.1 & 370.0 & 58915$-$60008 & 111/99 & 30.4/29.5 & 5.93$\pm$1.19 & 0.73$\pm$0.15 & 6.7$\pm$0.4 & 6.7$\pm$0.4 & 15.1$\pm$0.7 & 13.7$\pm$0.4 & n\\
J0304+1932 & B0301+19 & 1387.6 & 15.8 & 59402$-$59994 & 24/17 & 9.8/6.8 & 1.00$\pm$0.50\tablenotemark{a} & 0.03$\pm$0.01\tablenotemark{a} & 10.9$\pm$0.4 & 9.9$\pm$1.4 & 14.8$\pm$0.7 & \nodata & n\\
J0357+5236 & B0353+52 & 197.0 & 103.7 & 59738$-$60083 & 29/21 & 14.4/9.7 & 0.62$\pm$0.12 & 0.04$\pm$0.02\tablenotemark{a} & 7.0$\pm$0.7 & 7.7$\pm$1.4 & 19.7$\pm$2.8 & \nodata & n\\
J0406+6138 & B0402+61 & 594.6 & 65.4 & 58809$-$59986 & 55/36 & 20.5/13.8 & 0.92$\pm$0.19 & 0.05$\pm$0.03\tablenotemark{a} & 1.8$\pm$0.2 & 2.8$\pm$1.8 & 14.8$\pm$0.4 & 12.3$\pm$0.7 & n\\
J0452$-$1759 & B0450$-$18 & 548.9 & 39.7 & 58809$-$59999 & 67/64 & 11.5/10.6 & 8.35$\pm$1.93 & 0.30$\pm$0.06 & 18.3$\pm$0.4 & 11.3$\pm$0.4 & 25.0$\pm$0.4 & 24.3$\pm$1.1 & n\\
J0454+5543 & B0450+55 & 340.7 & 14.6 & 59020$-$60096 & 68/63 & 23.5/17.1 & 6.70$\pm$3.35\tablenotemark{a} & 0.46$\pm$0.09 & 17.9$\pm$0.4 & 17.6$\pm$0.4 & 29.6$\pm$0.7 & 26.7$\pm$1.1 & f+p\\
J0502+4654 & B0458+46 & 638.6 & 42.2 & 58915$-$60096 & 86/52 & 26.1/15.8 & 0.76$\pm$0.15 & 0.03$\pm$0.02\tablenotemark{a} & 10.2$\pm$0.4 & 9.2$\pm$0.4 & 12.7$\pm$0.7 & 12.0$\pm$1.4 & n\\
J0525+1115 & B0523+11 & 354.4 & 79.4 & 59661$-$60178 & 38/27 & 17.7/12.4 & 0.57$\pm$0.12 & 0.02$\pm$0.01\tablenotemark{a} & 13.7$\pm$9.9 & 3.5$\pm$1.6 & 17.6$\pm$1.4 & \nodata & n\\
J0528+2200 & B0525+21 & 3745.5 & 50.9 & 59140$-$59140 & 1/1 & 2.8/2.0 & 2.00$\pm$1.00\tablenotemark{a} & 0.12$\pm$0.06\tablenotemark{a} & 13.7$\pm$0.2 & 12.0$\pm$0.4 & 16.5$\pm$0.4 & 13.4$\pm$0.4 & f\\
\nodata & \nodata & \nodata & \nodata & \nodata & \nodata & \nodata & \nodata & \nodata & \nodata & \nodata & \nodata & \nodata & \nodata\\
\enddata
\tablecomments{$^{\alpha}$Flux densities are derived from the summed profiles. References for literature results above 8~GHz are \citet{Sieber75, Bartel78, Morris81, Kramer94, sgg95, Xilouris95, Xilouris96, kxj97, Johnston06, Lohmer08, Keith11, Camilo12, kkm12, Allen2013, Lewandowski13, Maron13, Dembska14, Zhao17, Zhao19}. (This table is available in its entirety in machine-readable form in the online article.)}
\end{deluxetable}
\end{longrotatetable}

\clearpage
\figsetstart
\figsetnum{6}
\figsettitle{Multi-frequency Profiles of the 174 Pulsars.}

\figsetgrpstart
\figsetgrpnum{6.1}
\figsetgrptitle{Multi-frequency profiles (PSRs~J0014+4746--J0528+2200)}
\figsetplot{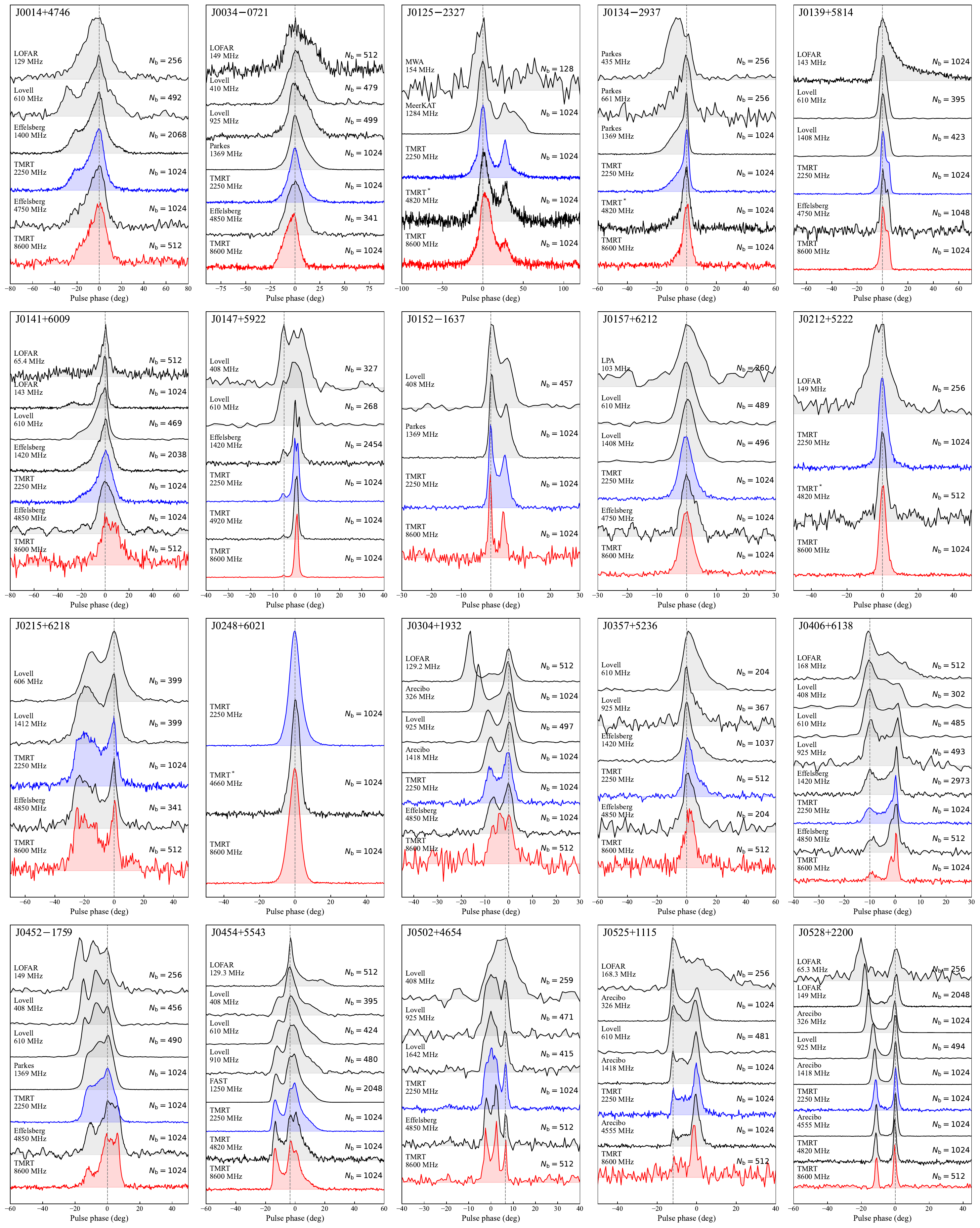}
\figsetgrpnote{Multi-frequency profiles of the 174 pulsars. Our 2.25 and 8.60~GHz TMRT profiles are shown in blue and red, respectively. Vertical dashed lines in each panel indicate the 2.25~GHz reference components used for profile alignment.}
\figsetgrpend

\figsetgrpstart
\figsetgrpnum{6.2}
\figsetgrptitle{Multi-frequency profiles (PSRs~J0538+2817--J0823+0159)}
\figsetplot{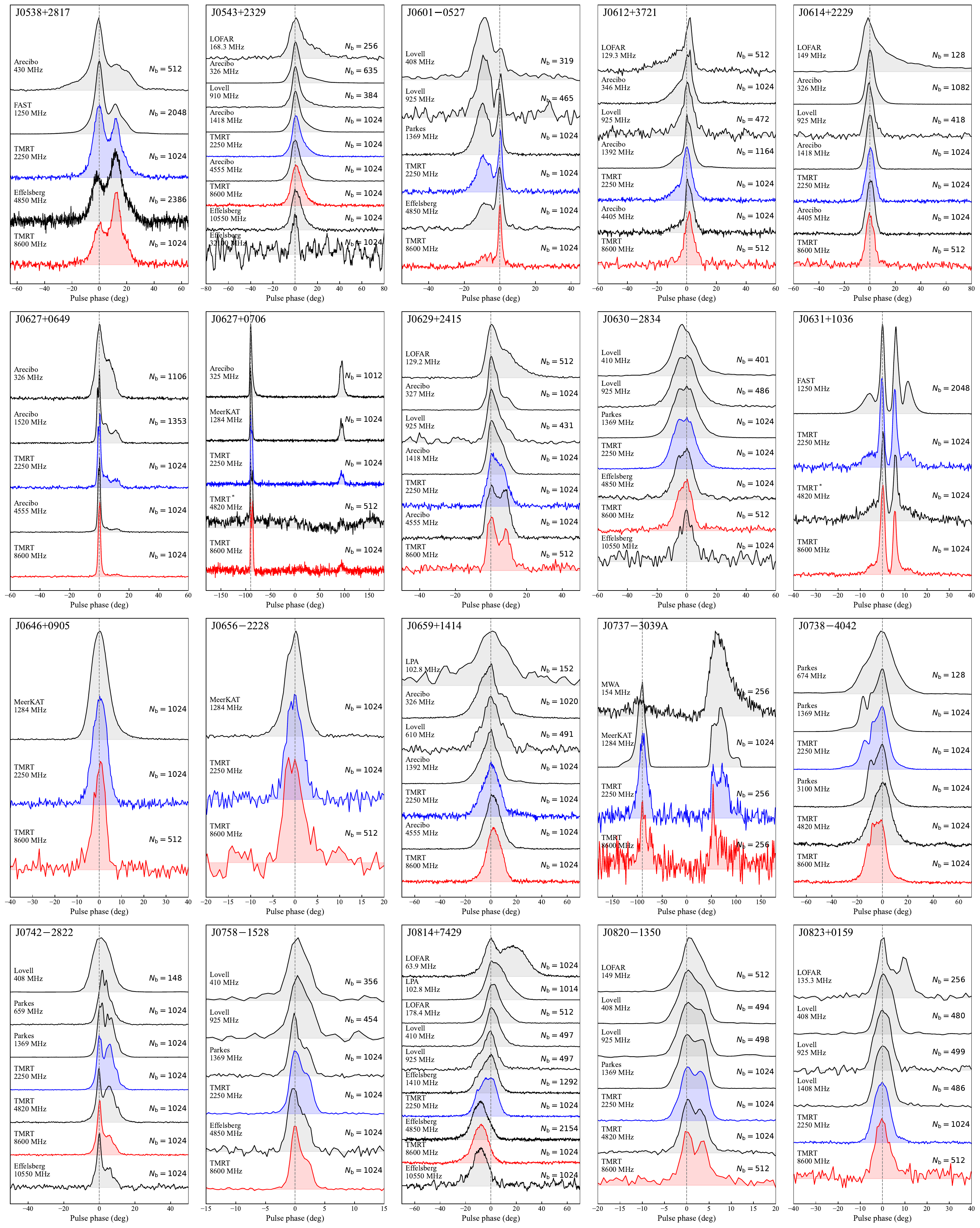}
\figsetgrpnote{Multi-frequency profiles of the 174 pulsars. Our 2.25 and 8.60~GHz TMRT profiles are shown in blue and red, respectively. Vertical dashed lines in each panel indicate the 2.25~GHz reference components used for profile alignment.}
\figsetgrpend

\figsetgrpstart
\figsetgrpnum{6.3}
\figsetgrptitle{Multi-frequency profiles (PSRs~J0826+2637--J1703$-$3241)}
\figsetplot{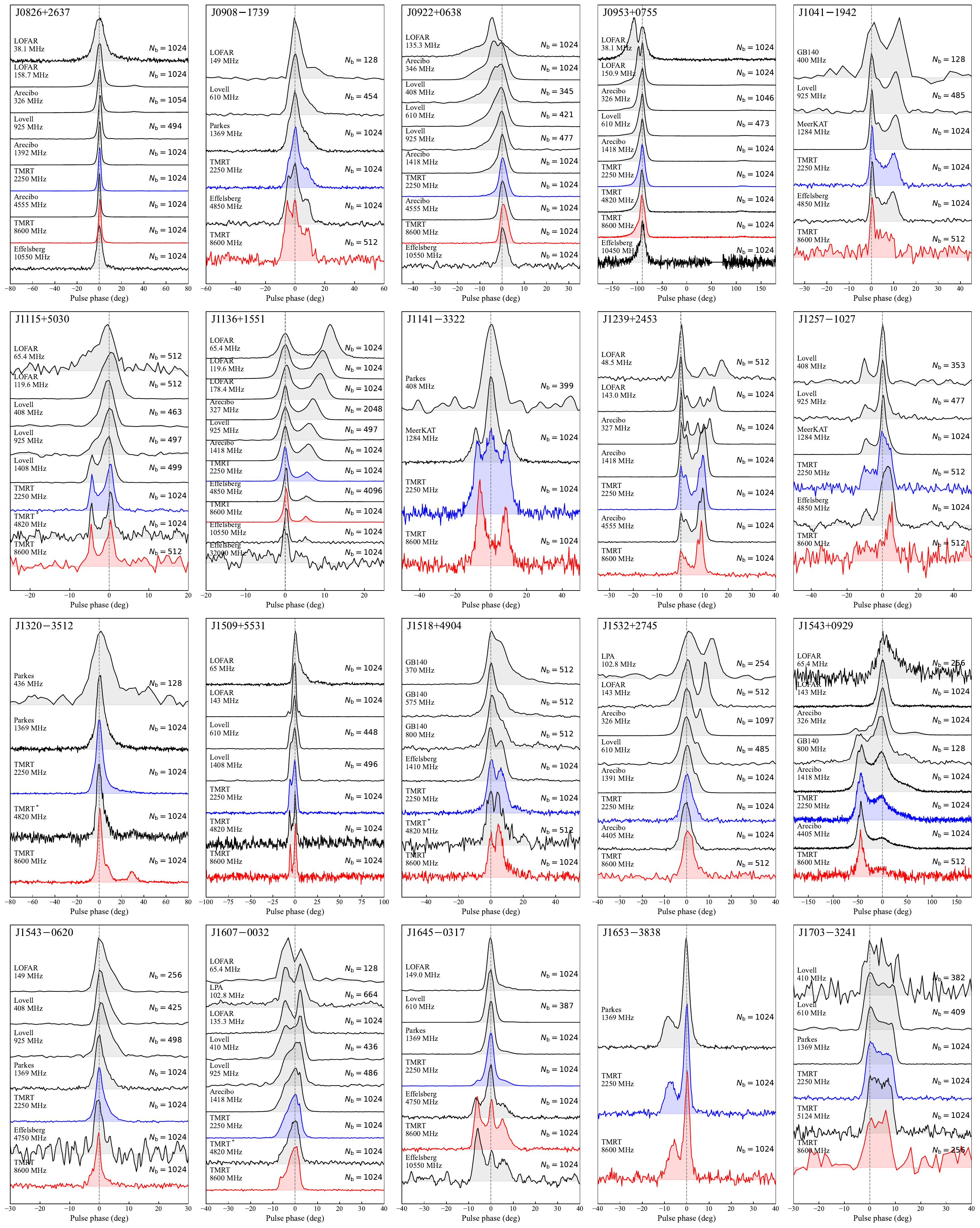}
\figsetgrpnote{Multi-frequency profiles of the 174 pulsars. Our 2.25 and 8.60~GHz TMRT profiles are shown in blue and red, respectively. Vertical dashed lines in each panel indicate the 2.25~GHz reference components used for profile alignment.}
\figsetgrpend

\figsetgrpstart
\figsetgrpnum{6.4}
\figsetgrptitle{Multi-frequency profiles (PSRs~J1705$-$1906--J1748$-$1300)}
\figsetplot{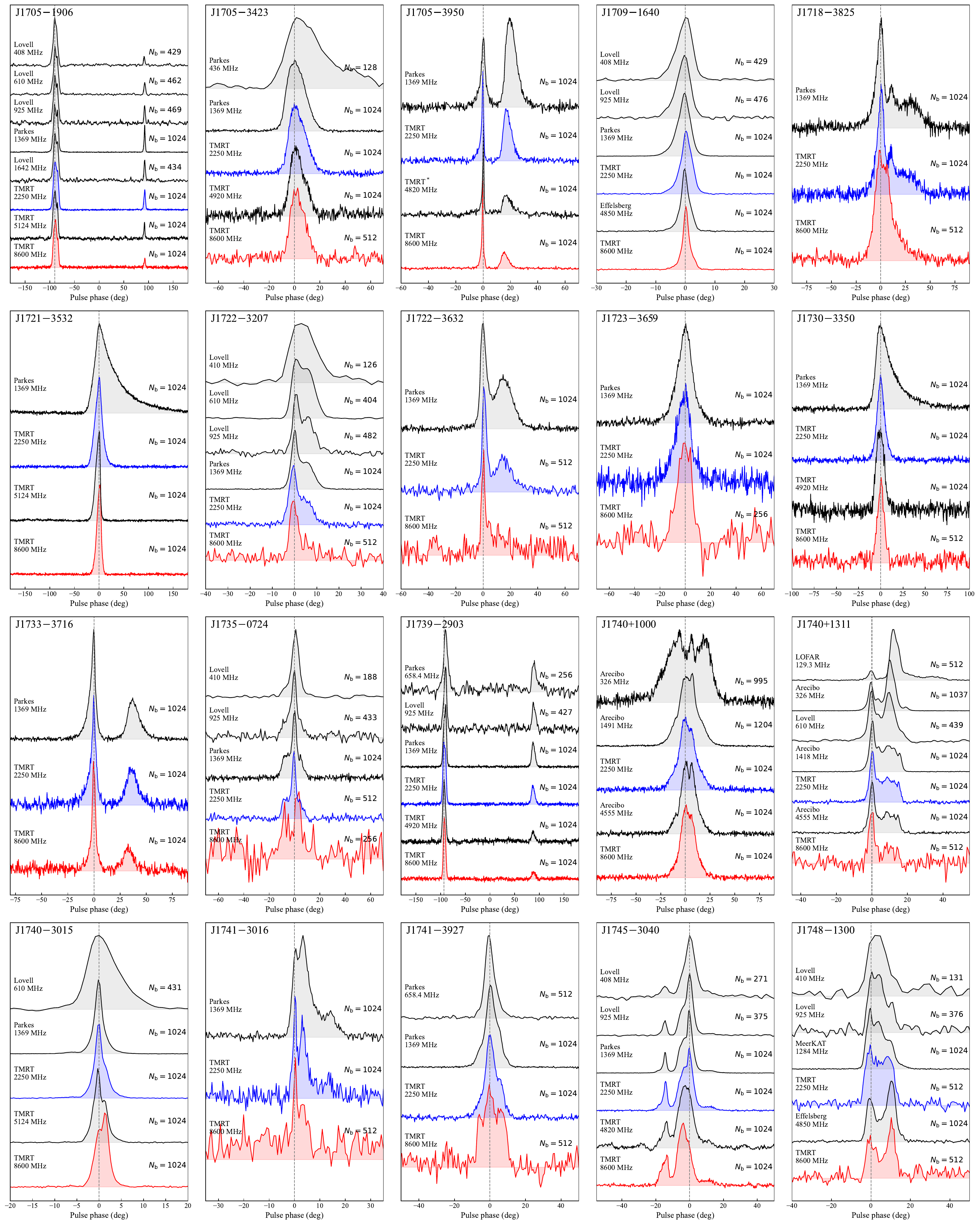}
\figsetgrpnote{Multi-frequency profiles of the 174 pulsars. Our 2.25 and 8.60~GHz TMRT profiles are shown in blue and red, respectively. Vertical dashed lines in each panel indicate the 2.25~GHz reference components used for profile alignment.}
\figsetgrpend

\figsetgrpstart
\figsetgrpnum{6.5}
\figsetgrptitle{Multi-frequency profiles (PSRs~J1751$-$3323--J1828$-$1101)}
\figsetplot{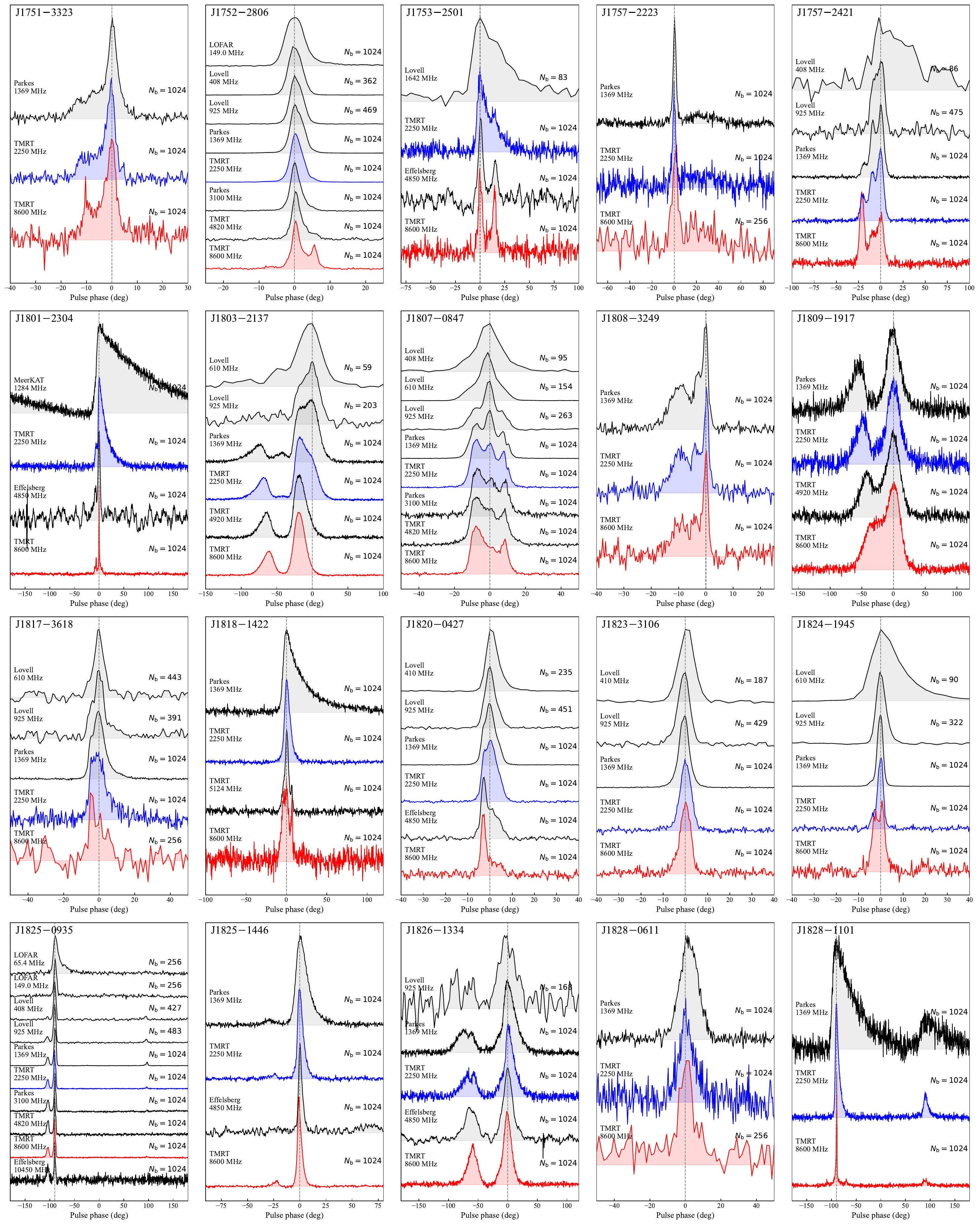}
\figsetgrpnote{Multi-frequency profiles of the 174 pulsars. Our 2.25 and 8.60~GHz TMRT profiles are shown in blue and red, respectively. Vertical dashed lines in each panel indicate the 2.25~GHz reference components used for profile alignment.}
\figsetgrpend

\figsetgrpstart
\figsetgrpnum{6.6}
\figsetgrptitle{Multi-frequency profiles (PSRs~J1829$-$1751--J1848$-$0123)}
\figsetplot{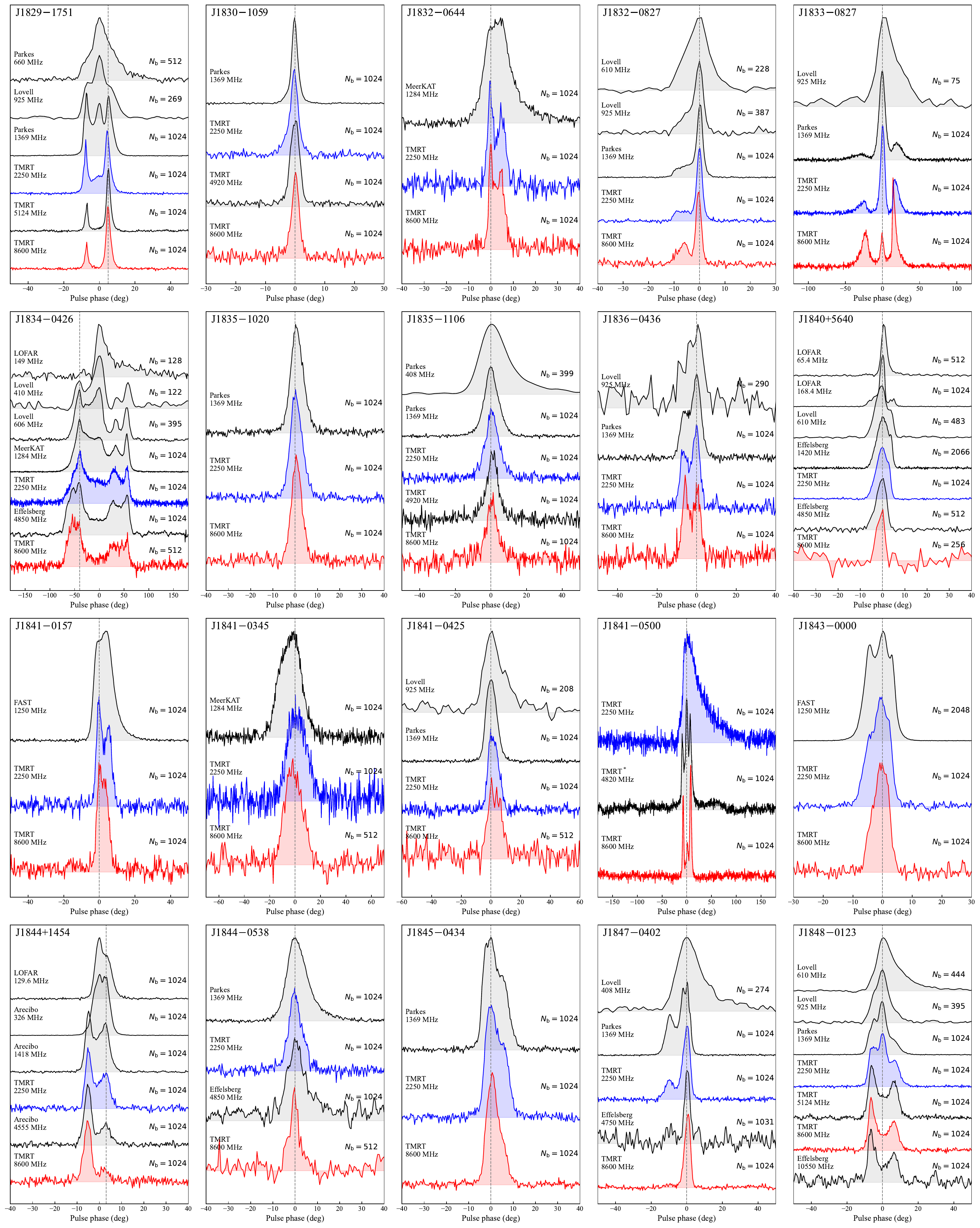}
\figsetgrpnote{Multi-frequency profiles of the 174 pulsars. Our 2.25 and 8.60~GHz TMRT profiles are shown in blue and red, respectively. Vertical dashed lines in each panel indicate the 2.25~GHz reference components used for profile alignment.}
\figsetgrpend

\figsetgrpstart
\figsetgrpnum{6.7}
\figsetgrptitle{Multi-frequency profiles (PSRs~J1850$-$0026--J1932+1059)}
\figsetplot{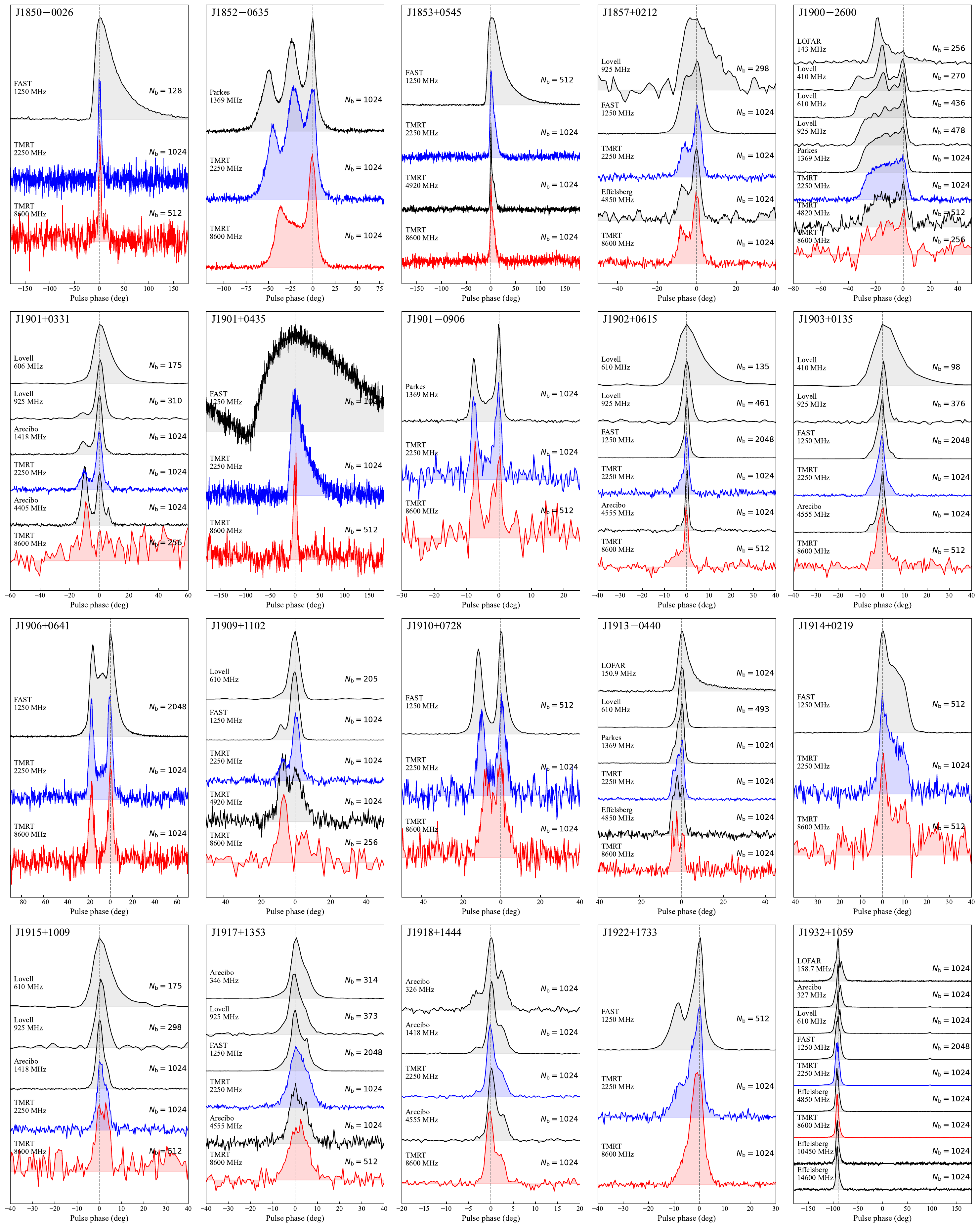}
\figsetgrpnote{Multi-frequency profiles of the 174 pulsars. Our 2.25 and 8.60~GHz TMRT profiles are shown in blue and red, respectively. Vertical dashed lines in each panel indicate the 2.25~GHz reference components used for profile alignment.}
\figsetgrpend

\figsetgrpstart
\figsetgrpnum{6.8}
\figsetgrptitle{Multi-frequency profiles (PSRs~J1932+2220--J2139+2242)}
\figsetplot{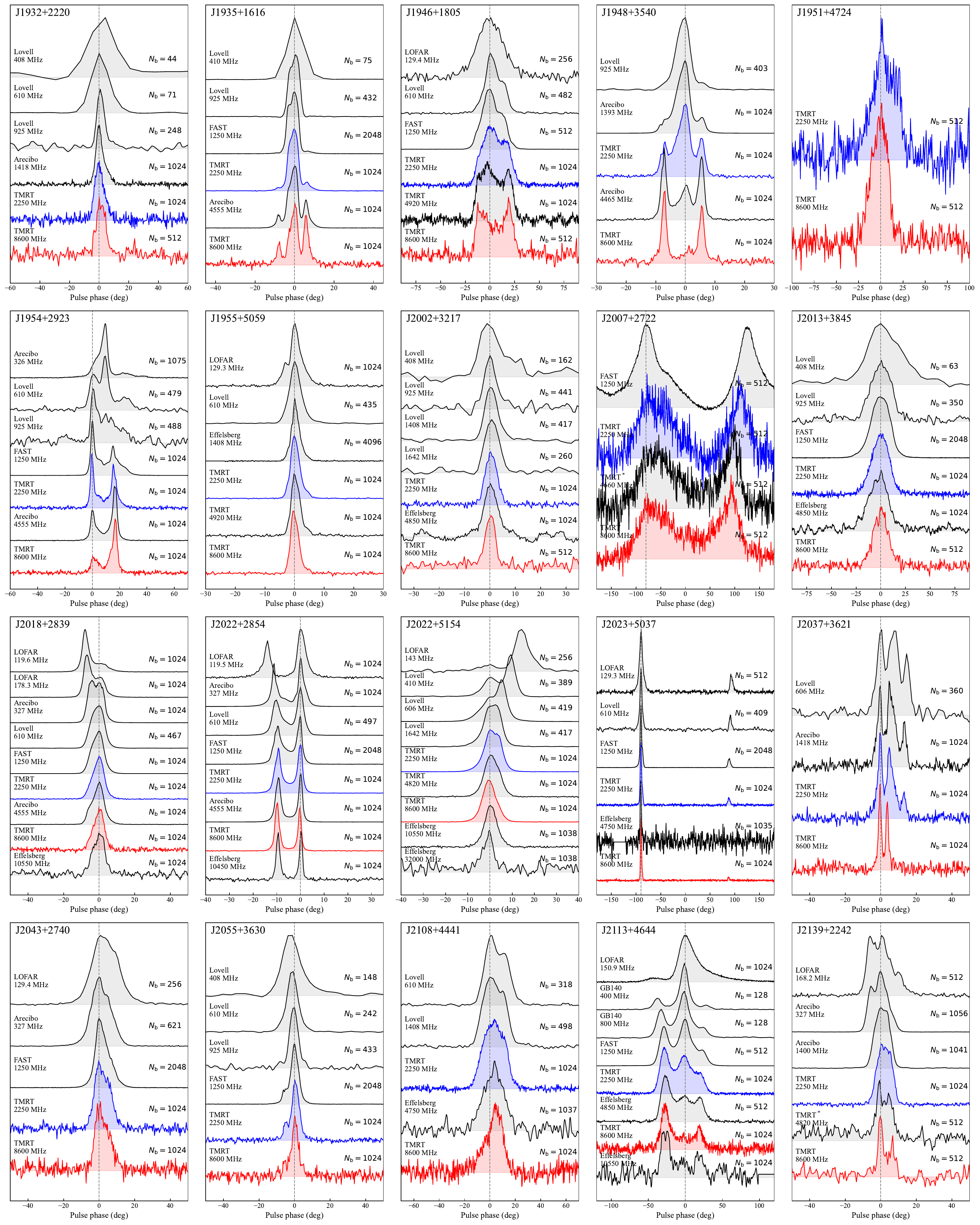}
\figsetgrpnote{Multi-frequency profiles of the 174 pulsars. Our 2.25 and 8.60~GHz TMRT profiles are shown in blue and red, respectively. Vertical dashed lines in each panel indicate the 2.25~GHz reference components used for profile alignment.}
\figsetgrpend

\figsetgrpstart
\figsetgrpnum{6.9}
\figsetgrptitle{Multi-frequency profiles (PSRs~J2150+5247--J2354+6155)}
\figsetplot{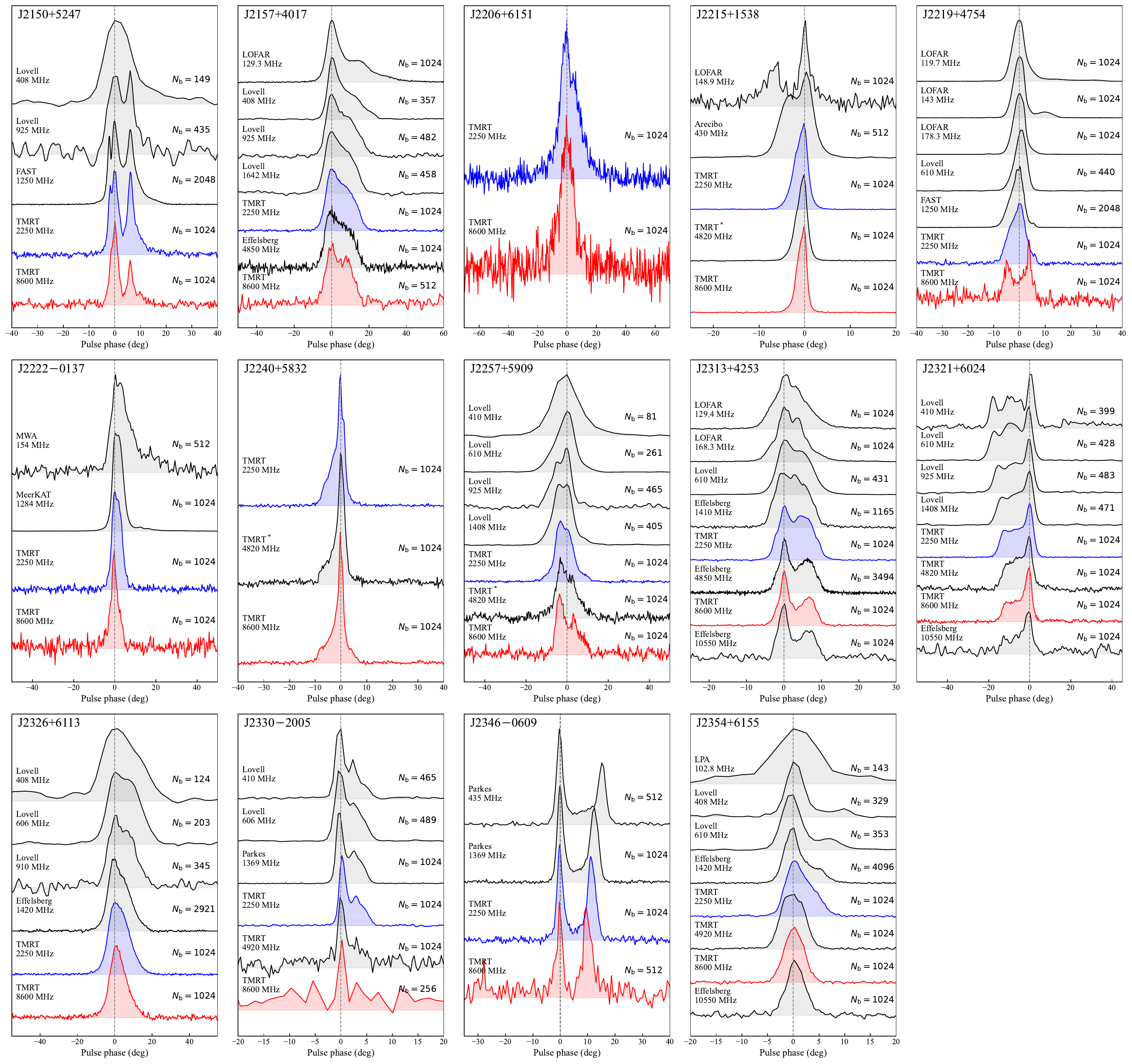}
\figsetgrpnote{Multi-frequency profiles of the 174 pulsars. Our 2.25 and 8.60~GHz TMRT profiles are shown in blue and red, respectively. Vertical dashed lines in each panel indicate the 2.25~GHz reference components used for profile alignment.}
\figsetgrpend
\figsetend

\begin{figure}[htbp]
\plotone{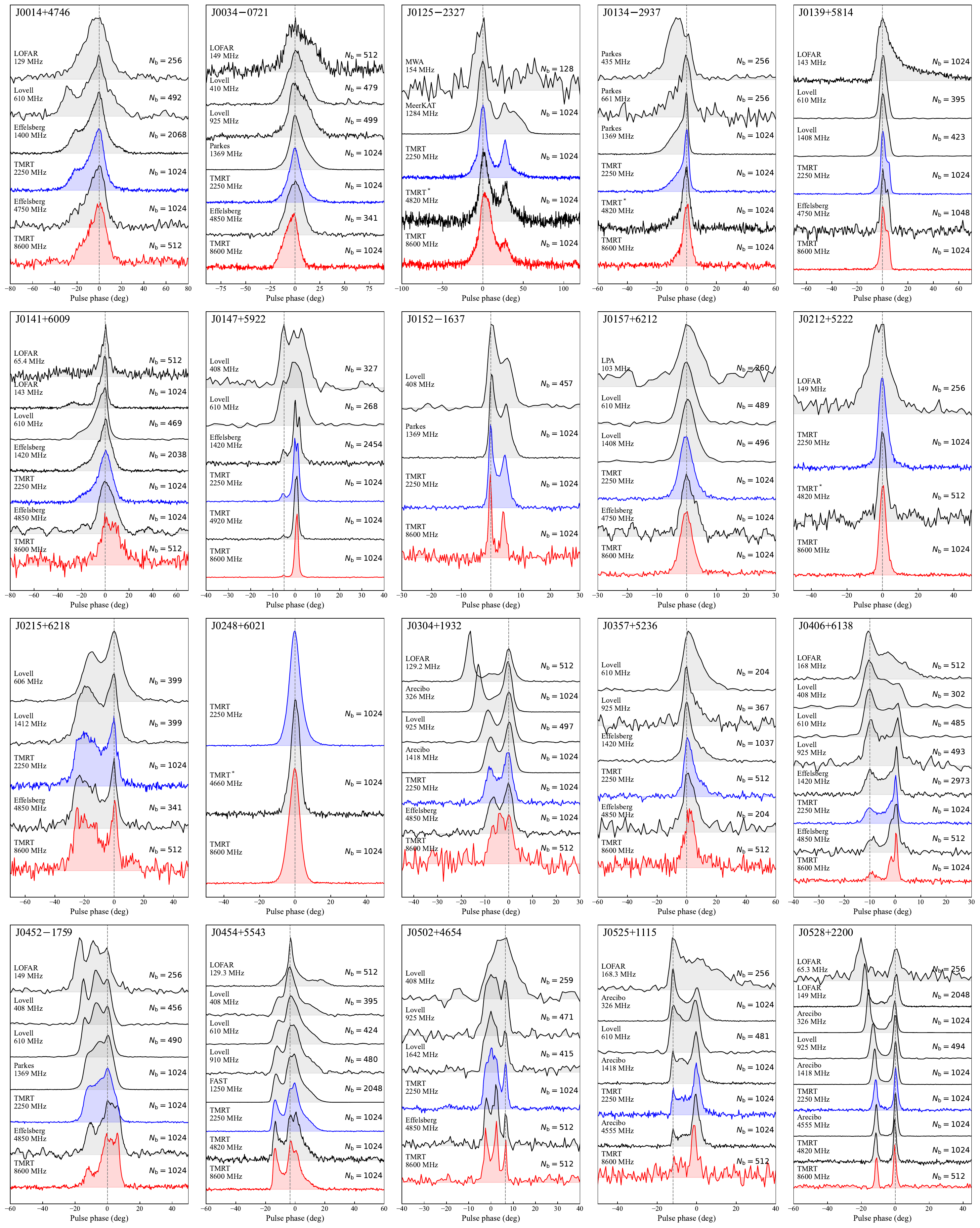}
\digitalasset
\caption{Multi-frequency profiles of the 174 pulsars. The 2.25 and 8.60~GHz TMRT profiles are shown in blue and red, respectively. For each pulsar, profiles at different observing frequencies are aligned by eye using a reference component from the 2.25~GHz profile, which is indicated by the vertical dashed line in each panel.} References for the archival profiles are provided in Section~\ref{sec:multifrequency_profile}. The complete figure set is available in the online journal.
\label{fig:multifreq_profile}
\end{figure}

\subsection{Multi-frequency Pulse Profiles}
\label{sec:multifrequency_profile}

Our new 8.60~GHz detections extend the available frequency coverage of most pulsars in the sample, enabling comparisons between the integrated profiles obtained in this work and archival profiles at other frequencies. Profiles at other frequencies were primarily drawn from the EPN database and the literature, including observations obtained with the Arecibo telescope \citep{cn95, acj96, wcl99, odr19, wrvo23}, the Green Bank 140-ft telescope (GB140; \citealt{antt94, nst96}), LOFAR \citep{nsk15, phs15, bkk16}, the Lovell telescope \citep{dsb98, gl98, llc98}, the Effelsberg telescope \citep{sgg95, kxj97, kjdw97, hx97b, hkk98, kkwj98, kxl98, hoe99}, the Five-hundred-meter Aperture Spherical radio Telescope (FAST; \citealt{hww21, whx23}), the Parkes telescope \citep{lor94, mhq98, jnk98, kj06, jk17}, the Large Phased Array (LPA; \citealt{kl99}), MWA \citep{lbm25}, MeerKAT \citep{pkj23}, and the TMRT \citep{Zhao19}. For a subset of pulsars, we also included unpublished archival TMRT observations to bridge the frequency gap between 2.25 and 8.60~GHz (marked with an asterisk in Figure~\ref{fig:multifreq_profile}), taken with the TMRT C-band receiver (4--8~GHz) with a typical observing bandwidth of 1~GHz (effective bandwidth of $\sim$800~MHz). The multi-frequency profiles were aligned by eye using a reference component from the 2.25~GHz profiles.

As shown in Figure~\ref{fig:multifreq_profile}, the pulsars exhibit a wide variety of frequency-dependent profile evolution. Some retain simple, approximately Gaussian profiles with little evolution across the observed frequency range (e.g., PSRs~J0157+6212 and J0248+6021). Others display more canonical evolutionary trends, including a weakening central component and relative enhancement of the outrider components at higher frequencies (e.g., PSRs~J1141$-$3322 and J1852$-$0635), or decreasing pulse widths and/or component separations with increasing frequency (e.g., PSRs~J1705$-$3950 and J2346$-$0609). In contrast, a small number of pulsars exhibit anomalous profile broadening toward higher frequencies (e.g., PSR~J1824$-$1945; see Section~\ref{sec:width_evolution}).

A detailed investigation of these diverse evolutionary behaviors within the framework of specific pulsar emission models is beyond the scope of this work. Instead, we provide qualitative descriptions of the profile evolution for 130 pulsars in Appendix~\ref{sec:profile_description}. These include 125 pulsars newly detected at frequencies $\geq$8~GHz and five previously detected pulsars for which no corresponding integrated pulse profiles above 8~GHz had previously been published (see the last column of Table~\ref{table:basic observing parameters and results}).


\subsection{Pulse Widths}
\label{sec:width}

In this section, we use the measured $W_{10}$ at 2.25 and 8.60~GHz to investigate the period--width relation, the frequency evolution of pulse widths, and the radio emission heights. Only non-recycled pulsars are considered in the following analysis. To minimize biases from interstellar scattering, we exclude the 2.25~GHz $W_{10}$ measurements of seven pulsars (PSRs~J1721$-$3532, J1753$-$2501, J1801$-$2304, J1828$-$1101, J1841$-$0500, J1853+0545, and J1901+0435). After applying these selection criteria, the final samples comprise 156 and 123 valid $W_{10}$ measurements at 2.25 and 8.60~GHz, including 117 pulsars with measurements at both frequency bands.

\subsubsection{Period--Width Relations}
\label{sec:Period-width}

The relation between the observed pulse widths and pulsar spin period is commonly described by a power-law (PL) relation of the form $W =A P^\mu$, where $W$ denotes the pulse width (usually $W_{10}$), $A$ is the amplitude (a normalization constant), $P$ is the spin period, and $\mu$ is the PL index. Previous studies, summarized in Table~\ref{table: period-width relation}, have found a broadly inverse relation of roughly $W_{10} \propto P^{-0.3}$ across a range of pulsar samples and observing frequencies, indicating that more rapidly rotating pulsars generally have broader pulse profiles.

\begin{figure}[ht!]
\gridline{
    \fig{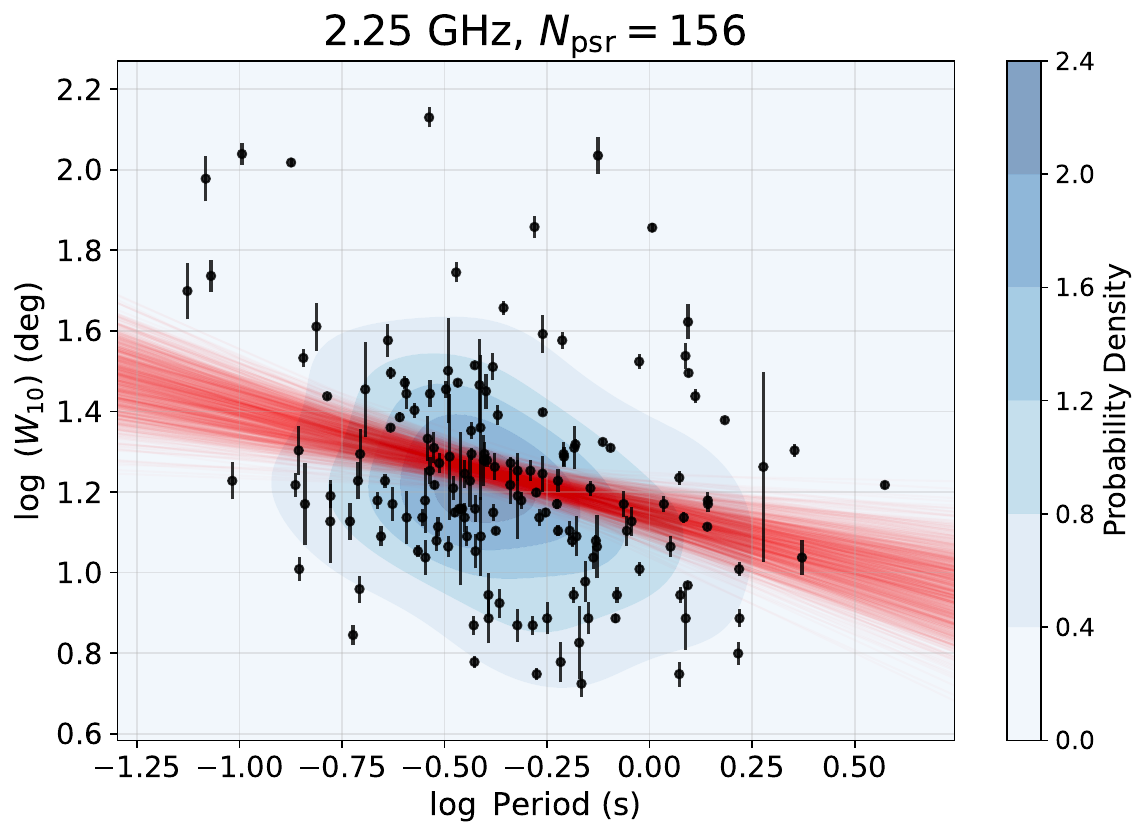}{0.48\textwidth}{}
    \fig{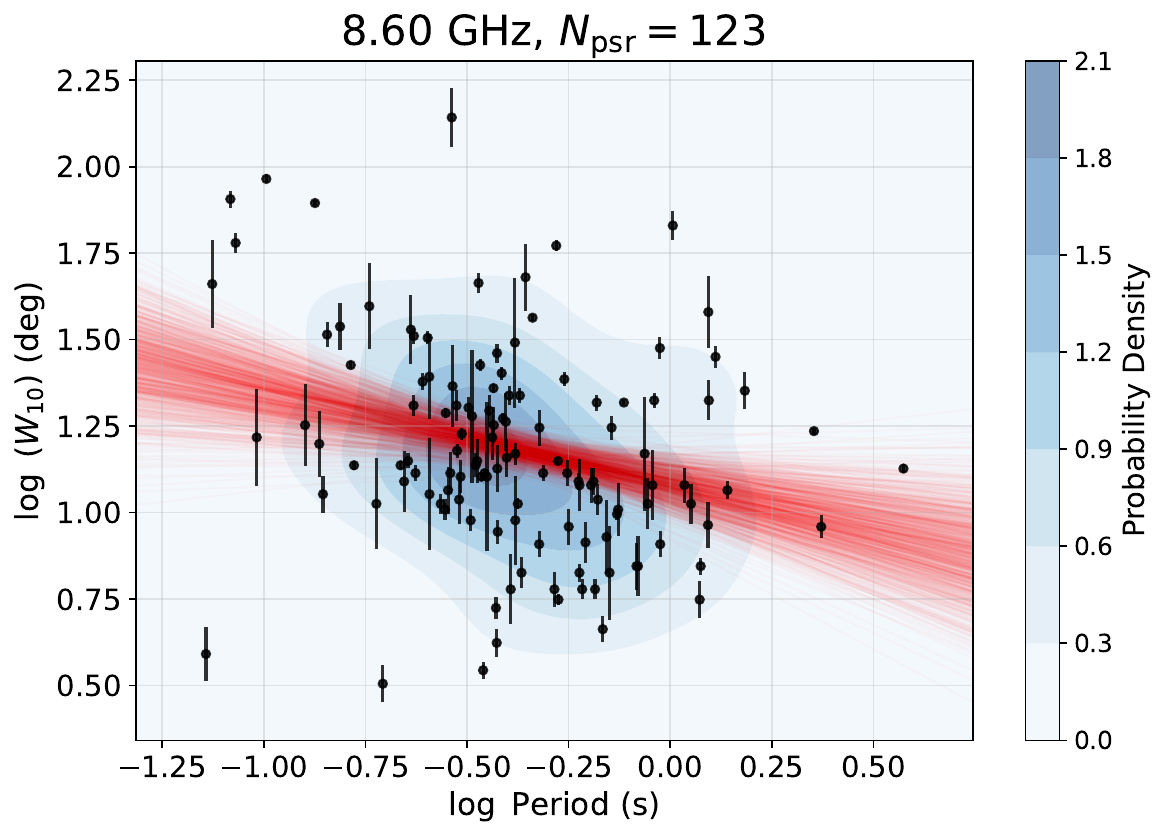}{0.48\textwidth}{}
}
\caption{Pulse width $W_{10}$ as a function of spin period for 156 and 123 non-recycled pulsars at 2.25 and 8.60~GHz, respectively. The contours present the probability density distributions estimated using kernel density estimation, while the red solid lines show the OLS fits obtained from 1000 bootstrap iterations.}
\label{fig:w10_p_relation}
\end{figure}

We used the $W_{10}$ obtained in this work to determine whether this inverse relation persists at 2.25 and 8.60~GHz. We employed a bootstrap resampling method. In each iteration, a new dataset of equal size was drawn from the original data with replacement, and an ordinary least-squares (OLS) fit was then performed in logarithmic space. This procedure was repeated 1000 times. The best-fitting parameters and their $1\sigma$ uncertainties were taken as the means and standard deviations of the resulting bootstrap distributions, respectively. Figure~\ref{fig:w10_p_relation} shows the measured $W_{10}$ values as a function of spin period, together with the 1000 bootstrap fits. The resulting best-fitting relations are
\begin{equation}
\label{eq:3}
    W_{10,2.25}=(14\pm1)^{\circ}P^{-0.26\pm0.07},
\end{equation}
and
\begin{equation}
\label{eq:4}
    W_{10,8.60}=(12\pm1)^{\circ}P^{-0.27\pm0.10},
\end{equation}
where $P$ is expressed in seconds. The PL indices derived at the two frequencies are mutually consistent and agree within their uncertainties with previous results, supporting the established inverse period--width relation. The substantial scatter in pulse widths within a given spin period slice, however, indicates that additional factors also play an important role in determining the observed profile width, such as the viewing geometry.

A comparison of our fitted amplitude $A$ with literature values spanning a wide frequency range suggests that $A$ gradually decreases from $\sim$16--18$^\circ$ at sub-GHz frequencies to 12$\pm$1$^\circ$ at 8.60~GHz. This trend is consistent with the general narrowing of pulse profiles toward higher frequencies, which is commonly attributed to the RFM \citep{Komesaroff70, Cordes78} or propagation effects within the pulsar magnetosphere (e.g., \citealt{McKinnon97}). We caution, however, that the fitted amplitude may also depend on differences in the pulsar samples considered in individual studies.

\begin{deluxetable}{lccccc}
\tablecaption{Literature results for the period--width ($W_{10}$--$P$) relation for different pulsar samples and observing frequencies. Columns 2--4 give the central observing frequency, bandwidth (BW), and the number of pulse width measurements included in the fit ($N_{\mathrm{W}}$), respectively. Columns 5 and 6 give the fitted amplitude ($A$) and PL index ($\mu$), respectively.}
\label{table: period-width relation}
\tablehead{\multicolumn{1}{l}{Reference} & \colhead{Frequency} & \colhead{BW} & \colhead{$N_{\mathrm{W}}$} & \multicolumn{2}{c}{Results} \\
\cline{5-6}
\colhead{} & \colhead{(GHz)} & \colhead{(MHz)} & \colhead{} & \colhead{$A$ (deg)} & \colhead{$\mu$}}
\startdata
\citet{phs15} & 0.143 & 48 & 77 & 16(2) & $-$0.3(4) \\
\citet{ygg25}\tablenotemark{a} & 0.185 & 30.72 & 74 & \nodata & $-$0.25(4) \\
\citet{McEwen20} & 0.35 & 100 & 670 & 18.5(4) & $-$0.27(1) \\
\citet{Posselt21}\tablenotemark{a} & 1.284 & 775 & 762 & 14.2(4) & $-$0.29(3) \\
\citet{Johnston19} & 1.368 & 256 & 484 & 15.8(6) & $-$0.28(3) \\
\citet{Zhao19} & 4.82, 4.92, 5.12 & 1000 & 63 & 13.2(1) & $-$0.37(9) \\
\enddata
\tablenotetext{a}{Ordinary least-squares (OLS) results from the referenced works are quoted for consistency.}
\end{deluxetable}

\subsubsection{Frequency Evolution of Pulse Widths}
\label{sec:width_evolution}

Pulse widths generally decrease with increasing observing frequency, as expected from models invoking either RFM (e.g., \citealt{Cordes78}) or magnetospheric propagation effects (e.g., \citealt{McKinnon97}). However, several studies have reported pulsars exhibiting the opposite trend, with pulse width increasing toward higher frequencies (e.g., \citealt{kkwj98, Johnston08, Chen14, nsk15, Posselt21, jjd25}). To quantify the pulse width evolution between 2.25 and 8.60~GHz, we define the fraction of pulse width change in $W_{10}$ as $\eta_{10} \equiv (W_{10,8.60} -W_{10,2.25})/W_{10,2.25}$, with its uncertainty estimated by propagating the measurement uncertainties in the two pulse widths. Similar quantities have been used by \citet{kkwj98} and \citet{Chen14}\footnote{Whereas \citet{kkwj98} and the present work calculated the fraction of pulse width change directly from $W_{10}$ measurements at two frequencies, \citet{Chen14} first fitted multi-frequency $W_{10}$ measurements using the Thorsett relationship \citep{thorsett91} and then derived fractional changes between selected frequencies from the best-fitting relationship.} to investigate pulse width changes at frequencies below 4.75~GHz.

\begin{figure}
    \centering
    \includegraphics[width=0.8\linewidth]{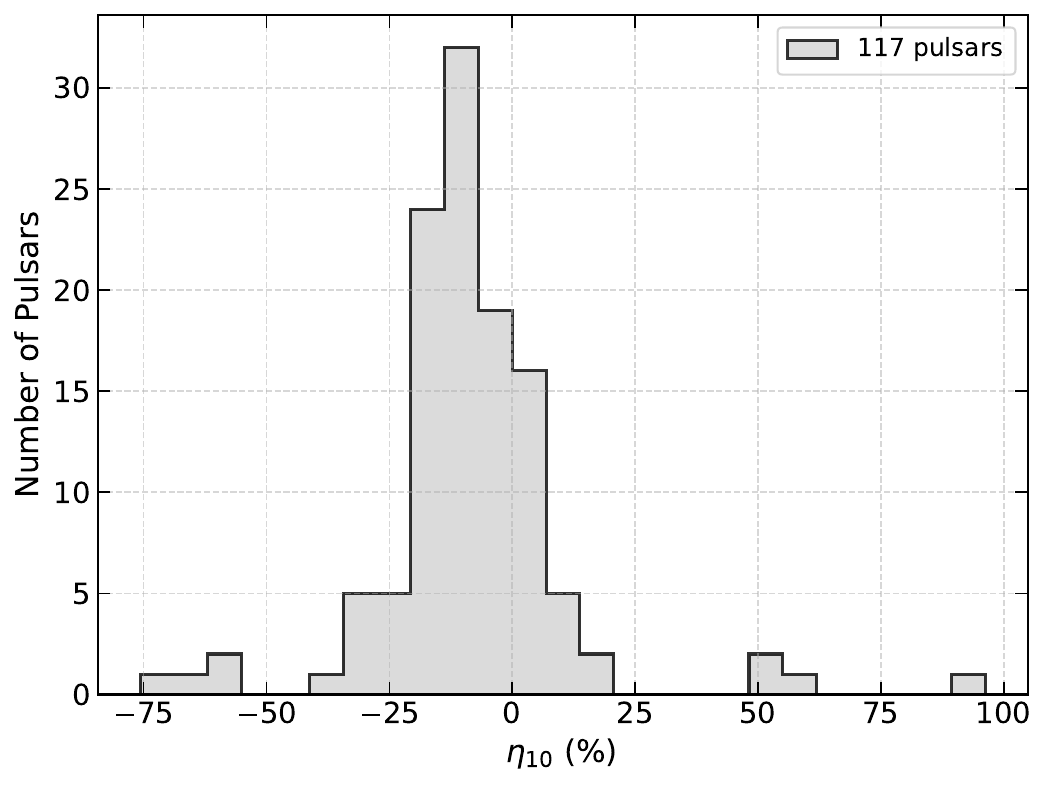}
    \caption{Distribution of the pulse width change fraction $\eta_{10}$  between 2.25 and 8.60~GHz for 117 pulsars, where $\eta_{10}$ is defined as $(W_{10,8.60} - W_{10,2.25})/W_{10,2.25}$.}
    \label{fig:w10_frac_change}
\end{figure}

Figure~\ref{fig:w10_frac_change} shows the distribution of $\eta_{10}$ for the 117 pulsars. Negative values are more prevalent than positive ones, indicating that apparent pulse width narrowing toward higher frequency is more common in our sample. Taking uncertainties in $\eta_{10}$ into account, 51 pulsars ($\sim44$\%) show evident pulse width narrowing, while 59 ($\sim50$\%) show no significant width variation ($\eta_{10}$ consistent with zero within the uncertainties). One caveat is that for some pulsars, the low S/N of the 8.60~GHz profiles may partly hinder the detection of width changes. The remaining seven pulsars ($\sim6$\%), i.e., PSRs~J0908$-$1739, J0953+0755, J1320$-$3512, J1645$-$0317, J1752$-$2806, J1824$-$1945, and J1935+1616, exhibit significant pulse width broadening between 2.25 and 8.60~GHz. This is consistent with previous findings that some pulsars exhibit increasing pulse widths at higher frequencies.

Although pulse width evolution is generally less pronounced above $\sim$1~GHz (e.g., \citealt{thorsett91, Xilouris96, phs15}), eight pulsars in our sample exhibit particularly large fractional width changes ($|\eta_{10}| >50$\%) between 2.25 and 8.60~GHz. Of these, four pulsars (PSRs~J0147+5922, J0627+0649, J1847$-$0402, and J2037+3621) show narrowing, whereas the remaining four (PSRs~J1320$-$3512, J1645$-$0317, J1824$-$1945 and J1935+1616) exhibit broadening. Inspection of their multi-frequency profiles (see Figure~\ref{fig:multifreq_profile}) suggests that these large fractional width changes are closely linked to frequency-dependent variation in the relative amplitudes of individual components of the pulse profile. For example, PSR~J1320$-$3512 has the largest fractional width increment ($\eta_{10} = 96$\%), largely attributable to a new component at 8.60~GHz that trails the main component by $\sim30^\circ$ in pulse longitude with an amplitude approximately 15\% of the profile peak. The largest fractional decrease in width is observed for PSR~J0627+0649 ($\eta_{10} = -76$\%), mainly associated with a substantial weakening of its trailing component relative to the profile peak, from $\sim0.11$ at 2.25~GHz to only $\sim0.03$ at 8.60~GHz.

\subsubsection{Emission Heights}
\label{sec:height}
The observed pulse width encodes geometric information about the radio emission beam and can therefore be used to estimate the radio emission height of a pulsar. Within the standard dipolar magnetic field framework, the radio emission is assumed to originate at an altitude $h_{\mathrm{em}}$ and to be bounded by the last open magnetic field lines (i.e., a filled beam). Under these assumptions, the half-opening angle $\rho$ of the emission beam is given by
\begin{equation}
\label{eq:rho_hem}
    \rho = \sqrt{\frac{9 \pi h_{\mathrm{em}}}{2 P c}},
\end{equation}
where $c$ is the speed of light \citep{rankin90}. The beam half-opening angle can be inferred from the measured pulse width $W_{10}$ through spherical trigonometry:
\begin{equation}
\label{eq:rho_ab}
    \cos \rho = \cos \alpha \cos(\alpha + \beta) + \sin \alpha \sin(\alpha + \beta) \cos(W_{10}/2),
\end{equation}
where $\alpha$ is the magnetic inclination angle and $\beta$ is the impact angle (the minimum angular separation between the line of sight and the magnetic axis). Combining Equations~(\ref{eq:rho_hem}) and (\ref{eq:rho_ab}) provides an estimate of $h_{\mathrm{em}}$ under the adopted geometric assumptions. We applied this method to estimate the emission heights at 2.25 and 8.60~GHz for pulsars in our sample with measured $W_{10}$ and published geometric parameters ($\alpha$ and $\beta$) derived from rotating vector model (RVM; \citealt{RVM}) fits \citep{ew01, Theureau11, fdr15, jk19, syw22, ljk23, mmb23, whx23, swy25}. This yielded emission height estimates for 54 and 43 pulsars at 2.25 and 8.60~GHz, respectively.

\begin{figure}[ht!]
\gridline{\fig{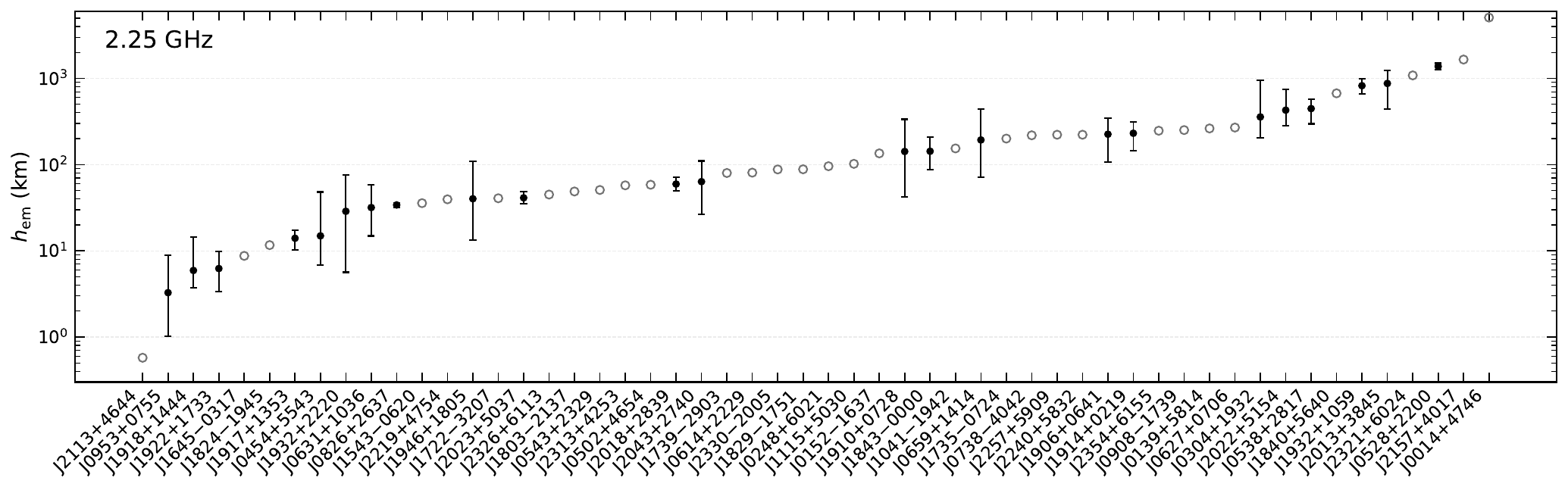}{0.95\columnwidth}{}}
\vspace{-5mm}
\gridline{\fig{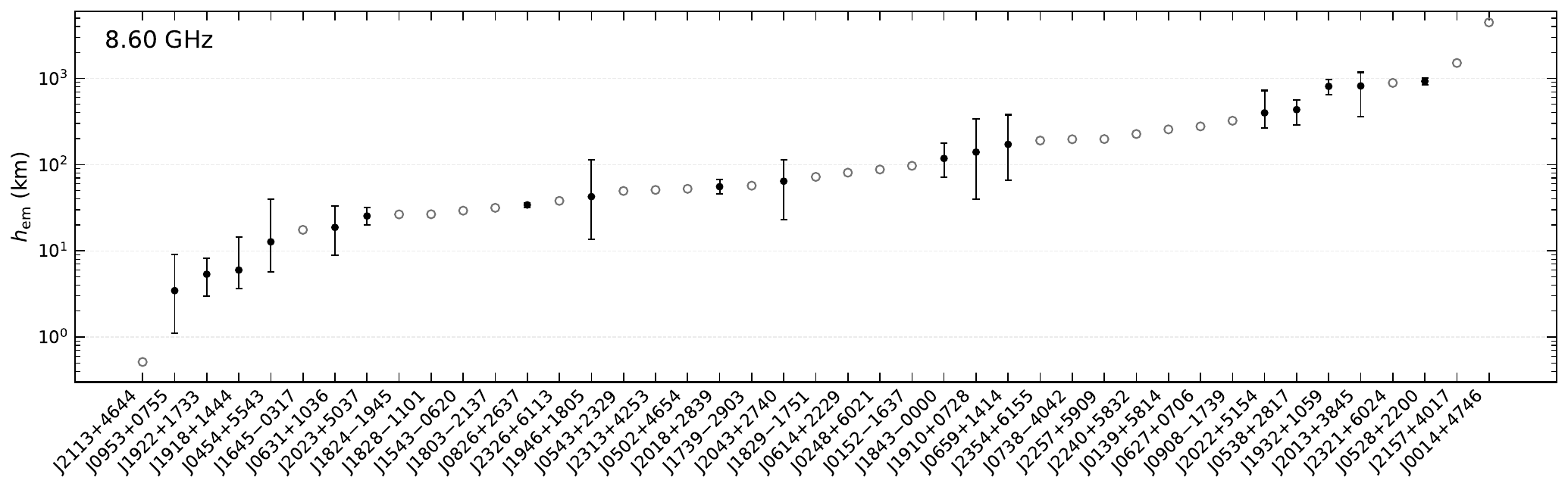}{0.95\columnwidth}{}}
\caption{The geometric emission height estimates for 54 pulsars at 2.25~GHz (top) and 43 pulsars at 8.60~GHz (bottom), sorted by increasing emission height. Filled circles with error bars denote estimates whose uncertainties were propagated from the measured pulse width and geometric parameters, and open circles indicate nominal estimates for which uncertainties in the geometric parameters were unavailable.}
\label{fig:emission_height}
\end{figure}

Figure~\ref{fig:emission_height} shows the derived emission heights at both observing frequencies. For pulsars with published uncertainties in the geometric parameters, we propagated the uncertainties in the measured pulse width and geometric parameters to the inferred emission height using 1000 bootstrap iterations. The median of the resulting distribution was adopted as the emission height estimate, with the 16th and 84th percentiles defining the lower and upper bounds of the uncertainty interval. For pulsars without published uncertainties in the geometric parameters, we estimated only nominal emission heights (open circles in Figure~\ref{fig:emission_height}). We find that the estimated emission heights are below 500~km for 47 of the 54 pulsars at 2.25~GHz ($\sim$87\%) and 37 of the 43 pulsars at 8.60~GHz ($\sim$86\%). The corresponding median emission heights are $\sim$90~km and $\sim$70~km at 2.25 and 8.60~GHz, respectively. These results are broadly consistent with previous studies suggesting that pulsar radio emission generally originates at relatively low altitudes (e.g., \citealt{Johnston19, jkk23}).

We caution, however, that these emission heights should be regarded as approximate, model-dependent estimates rather than precise determinations, because they clearly depend on assumptions about beam geometry. In particular, a filled beam may not be a valid assumption for all pulsars. For example, reconstructed emission maps of the magnetic pole of PSR~J1907+0946 reveal substantial deviations from a uniformly filled beam \citep{dkl19}. Moreover, \citet{Johnston19} found that reproducing the observed pulse width distribution of interpulse pulsars requires both a distribution of emission heights and a mean beam filling factor of $\sim$0.7.

\subsection{Flux Density Modulation Indices}
\label{sec:4.4}

Although most pulsars have relatively stable intrinsic radio luminosities (e.g., \citealt{Stinebring00, Kumamoto21, Gitika23}), their observed flux densities can vary on different timescales due to interstellar scintillation \citep{Scheuer68}. The scintillation strength is characterized by $u = \sqrt{2\nu/\Delta\nu_{\rm d}}$ \citep{Rickett90}, where $\Delta\nu_{\rm d}$ is the scintillation bandwidth. Depending on the value of $u$, scintillation can be divided into the weak ($u < 1$) and strong scintillation regimes ($u > 1$), with the transition between them occurring at the so-called critical frequency $\nu_{\rm{c}}$. Observations at higher frequencies and/or of nearby pulsars are more likely to be in the weak scintillation regime (e.g., \citealt{mss96, rcm00, mms07}), where the phase perturbations of the scattered waves (pulsar signals) are small at the observer plane \citep{Rickett90}. In the strong scintillation regime, where multi-path propagation is significant and scattered waves strongly interfere at the observer plane, two components can be distinguished: diffractive scintillation \citep{Rickett69} and refractive scintillation \citep{sieber82, Rickett84}. These components arise from electron density fluctuations on different spatial scales, typically $10^6$--$10^8$~m for diffractive scintillation and $10^{10}$--$10^{12}$~m for refractive scintillation, and result in flux density variations on timescales of typically minutes and months or longer, respectively.

To characterize the flux density variation at 2.25 and 8.60~GHz, we used our multi-epoch observations, which typically span months to years. We selected pulsars with at least six observing epochs, following the criterion adopted by \citet{Jankowski18}, and further required the peak S/N within the on-pulse region to exceed 3 in every epoch at the frequency under consideration. Note that this selection criterion may preferentially exclude highly modulated pulsars that occasionally fall below our detection threshold during scintillation minima. Nevertheless, a total of 142 and 87 pulsars satisfied these criteria at 2.25 and 8.60~GHz, respectively. For each selected pulsar, the modulation index was calculated as
\begin{equation}
    m_{\nu}=\frac{\sigma_{S_{\nu}}}{\langle S_{\nu} \rangle},
\end{equation}
where $\langle S_{\nu} \rangle$ and $\sigma_{S_{\nu}}$ are the mean and standard deviation, respectively, of the flux density time series at observing frequency $\nu$. The uncertainties in $m_{\nu}$ were estimated via bootstrap resampling with 1000 iterations. The resulting modulation indices are summarized in Table~\ref{table:modulation_index}.

Although the elevation-dependent sensitivity variations have been largely accounted for in the flux density measurements (see Section~\ref{sec:reduction_analysis}), variations in instrumental performance, environmental noise, and atmospheric conditions could still contribute to the measured modulation indices, potentially biasing them upward. To assess their potential impact, we adopted the fractional RMSEs of 0.09 and 0.11 for the measured SEFDs relative to the fitted SEFD--elevation relations at 2.25 and 8.60~GHz (see Section~\ref{sec:sefd}) as proxies for independent epoch-to-epoch flux density fluctuations. Assuming these contributions add approximately in quadrature, an underlying modulation index of 0.1 would be overestimated by about 35\% and 49\% at the two frequencies, respectively, whereas the corresponding overestimation would be only 1.6\% and 2.4\% for an underlying modulation index of 0.5. For comparison, the median ratios of the statistical uncertainties to the measured modulation indices are about 13\% and 15\% at 2.25 and 8.60~GHz, respectively.

\begin{figure}[htp!]
    \centering
    \includegraphics[width=0.8\linewidth]{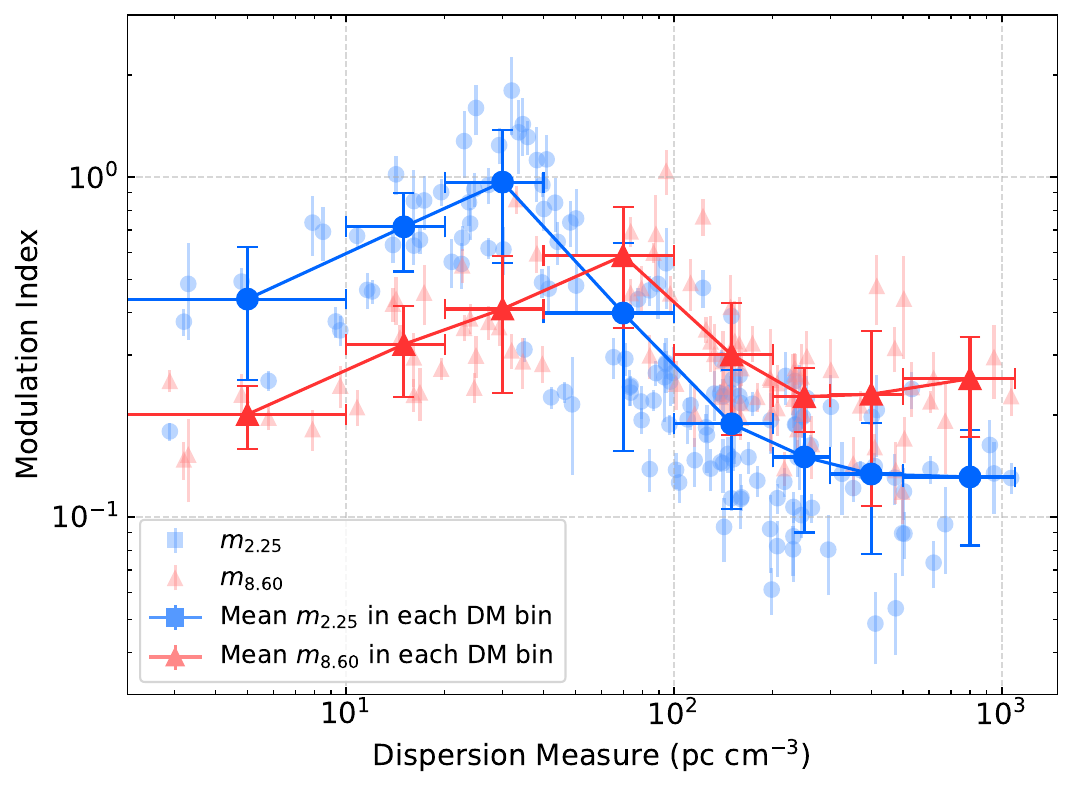}
    \caption{Measured modulation indices as a function of DM for 142 pulsars at 2.25~GHz and 87 pulsars at 8.60~GHz. The semi-transparent blue squares and red triangles represent measurements for individual pulsars at 2.25 and 8.60~GHz, respectively. The symbols connected by solid lines show the mean modulation index in the DM intervals 0--10, 10--20, 20--40, 40--100, 100--200, 200--300, 300--500, and 500--1100~pc~cm$^{-3}$. The horizontal error bars indicate the extent of each DM interval, while the vertical error bars represent the standard deviation of the modulation indices within each interval.}
    \label{fig:modulation_vs_DM}
\end{figure}

Figure~\ref{fig:modulation_vs_DM} shows the calculated modulation indices as a function of DM at both frequencies. Across the sample, the modulation indices exhibit a non-monotonic dependence on DM. For pulsars with DM $\lesssim 40$~pc~cm$^{-3}$, the modulation indices are generally lower at 8.60~GHz than at 2.25~GHz, whereas the opposite holds for DM $\gtrsim$ 80~pc~cm$^{-3}$. At 8.60~GHz, the typical modulation index initially increases with DM, peaks at DM $\sim80$~pc~cm$^{-3}$, and then decreases toward a plateau of $\sim$0.25 at DM $\gtrsim$200~pc~cm$^{-3}$. At 2.25~GHz, the peak occurs at a lower DM of $\sim$30~pc~cm$^{-3}$, and the high-DM plateau has a lower value of $\sim$0.15. \citet{Gitika23} found that the modulation indices of 89 MSPs observed with MeerKAT at 1625~MHz peaked near DM $\sim$25~pc~cm$^{-3}$, a value intermediate between their 944~MHz result and our 2.25~GHz finding. In addition, a general decrease in modulation index with increasing DM has been widely observed \citep{sieber82, Stinebring00, Jankowski18, Kumamoto21, Gitika23, Wang23}, and the apparent flattening at high DMs has been interpreted as reflecting the relative stability of pulsars' intrinsic radio luminosities \citep{Stinebring00, Wang23, Gitika23}.

The observed DM dependence of the modulation index is broadly consistent with expectations from standard interstellar scintillation theory. Because DM is only a statistical proxy for scattering strength, substantial source-to-source scatter is expected owing to differences in pulsar distance, transverse velocity, and the distribution of scattering material along the line of sight. At our observing frequencies, pulsars with very low DMs, such as PSR~J0953+0755 (DM $=2.9$~pc~cm$^{-3}$; \citealt{Stovall15}) with an estimated $\nu_{\rm{c}} \leq 0.7$~GHz \citep{mss96}, are expected to be in the weak scintillation regime. Their observed flux density modulation indices are broadly consistent with the values of $\sim$0.1--0.3 expected for weak scintillation \citep{lorimer04}. As DM increases, pulsars gradually enter the strong scintillation regime. When either the scintillation bandwidth or timescale becomes comparable to the observing bandwidth or integration time (see Section~\ref{sec:obs}), only a few diffractive scintles are averaged per observation, thus allowing substantial flux density modulation. At still higher DMs, the decreasing diffractive scintillation bandwidths and timescales allow an increasing number of scintles to be averaged per observation, progressively suppressing the contribution from diffractive scintillation. The observed flux density modulation is then expected to be dominated by refractive scintillation. In this regime, the refractive modulation index is predicted to scale with pulsar distance approximately as $\propto d^{-0.37}$ (see Equation~4.47 in \citealt{lorimer04}), resulting in a statistical anti-correlation with DM. The plateau observed at very high DMs ($\gtrsim$200~pc~cm$^{-3}$), on the other hand, may reflect contributions from other factors like unaccounted instrumental noise and flux density measurement uncertainties.

\startlongtable
\begin{deluxetable}{lcccc}
\tabletypesize{\footnotesize}
\tablecaption{Measured modulation indices at 2.25 and 8.60~GHz. The dispersion measure (DM) and distance ($d$) are also listed for each pulsar.}
\label{table:modulation_index}

\tablehead{\multicolumn{1}{l}{PSRJ} & \colhead{DM} & \colhead{$d$} & \colhead{$m_{2.25}$} & \colhead{$m_{8.60}$}\\
\multicolumn{1}{l}{} & \colhead{(pc cm$^{-3}$)} & \colhead{(kpc)} & \colhead{} & \colhead{}}

\startdata
J0034$-$0721 & 16.1 & 1.03 & 0.63(8) & 0.23(2) \\
J0125$-$2327 & 9.6 & 1.19 & 0.35(4) & 0.24(3) \\
J0139+5814 & 73.8 & 2.60 & 0.24(2) & 0.46(4) \\
J0147+5922 & 40.1 & 1.90 & 0.81(11) & \nodata \\
J0152$-$1637 & 12.0 & 0.93 & 0.46(4) & \nodata \\
J0157+6212 & 30.2 & 1.82 & 0.61(10) & \nodata \\
J0212+5222 & 38.2 & 1.56 & 1.12(28) & 0.60(8) \\
J0248+6021 & 370.0 & 2.00 & 0.14(1) & 0.21(2) \\
J0357+5236 & 103.7 & 2.90 & 0.13(2) & \nodata \\
J0406+6138 & 65.4 & 4.20 & 0.30(4) & \nodata \\
\nodata & \nodata & \nodata & \nodata & \nodata \\
\enddata
\tablenotetext{}{\textbf{Note.} Pulsar distances are taken from the ATNF Pulsar Catalogue. Where independent distance measurements are unavailable, DM-based distances derived using the YMW16 electron density model \citep{YMW16} are adopted. (This table is available in its entirety in machine-readable form in the online article.)}
\end{deluxetable}

\subsection{Investigating Broadband Pulsar Spectra}
\label{sec:spectral}
\subsubsection{Spectral Models and Fits}
\label{sec:spectral fit}

We modeled the broadband radio spectra of pulsars in our sample by combining our flux density measurements at 2.25 and 8.60~GHz with literature measurements compiled in the repository of the \textsc{pulsar\_spectra}\footnote{\url{https://github.com/NickSwainston/pulsar_spectra}} (v2.1.0; \citealt{Swainston22}) package and additional published measurements (see Table~\ref{table:flux_references} for the full list of references). To maintain consistency, flux density measurements obtained from imaging observations were excluded. Following \citet{Sieber73} and \citet{bkk16}, we retained the reported uncertainties for literature measurements obtained through long-term monitoring campaigns (more than five observing epochs spanning at least one year). A fractional uncertainty of 30\% was assigned to measurements based on fewer epochs or shorter time baselines, whereas 50\% was assigned to single-epoch measurements or those with poorly documented observing setups.

\begin{figure}[htp!]
\plotone{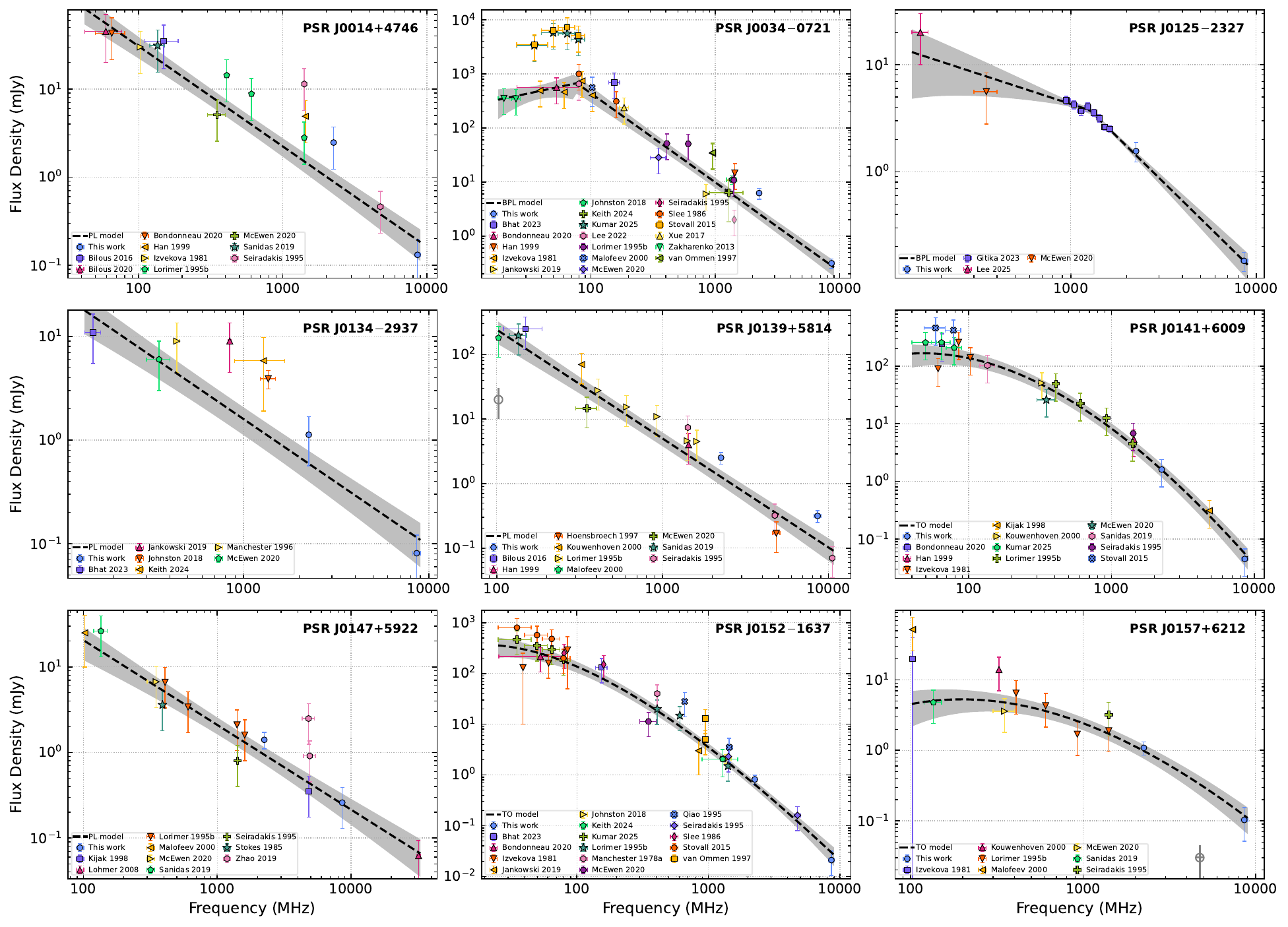}
\digitalasset
\caption{Radio spectra and best-fitting spectral models for 172 pulsars. In each panel, the shaded region represents the $1\sigma$ uncertainty envelope of the best-fitting model. The flux density measurements obtained in this work at 2.25 and 8.60~GHz are shown as blue circles. References for all literature flux density measurements are provided in Table~\ref{table:flux_references}. Gray open circles indicate measurements excluded from the spectral fitting. Note that these exclusions do not necessarily imply that these measurements are incorrect; rather, including them would cause the fitted spectra to deviate from the overall trends of the remaining data points. The excluded measurements are those at 102.5~MHz for PSR~J0139+5814 \citep{Izvekova81}; at 350~MHz for PSRs~J0814+7429 and J2313+4253 \citep{McEwen20}; at 390~MHz for PSR~J2013+3845 \citep{Stokes85}; at 1.36~GHz for PSR~J1607$-$0032 \citep{jk17}; at 4.75~GHz for PSRs~J0157+6212, J0454+5543, J2113+4644, and J2326+6113 \citep{sgg95}; and at 4.85~GHz for PSRs~J1828$-$1101, J1830$-$1059, and J2321+6024 \citep{kkwj98, hx97b}. (The complete figure set is available in the online journal.)}
\label{fig:spectra}
\end{figure}

We considered three commonly used spectral models: a simple power law (PL), a broken power law (BPL), and a power law with a low-frequency turnover (TO), with their mathematical forms and parameter definitions given in \citet{Swainston22}. It should be noted that these spectral models, used to characterize the observed shape of pulsar spectra, represent only a biased subset of possible models and may not be the true spectra produced by the radio emission mechanism(s) of pulsars. Other spectral models with sometimes specific physical motivations have also been proposed (e.g., \citealt{Lohmer08}). Nevertheless, for each pulsar, we selected the best-fitting model using the \texttt{find\_best\_spectral\_fit} function in \textsc{pulsar\_spectra}, based on the corrected Akaike information criterion (AIC). Because the number of free parameters differs among spectral models, the fitting procedure would exclude models for which the number of available flux density measurements ($N_{\rm fit}$) was insufficient for a valid AIC correction\footnote{The PL, BPL, and TO models require at least $N_{\mathrm{fit}}=4$, 6, and 6 flux density measurements, respectively, to be considered in the fitting using \texttt{find\_best\_spectral\_fit}.}. We therefore excluded PSRs~J1951+4724 and J2240+5832, for which only two and three flux density measurements were available, respectively, leaving a final sample of 172 pulsars with spectral fits. The resulting best-fitting spectra are presented in Figure~\ref{fig:spectra}, and the corresponding fitted parameters are summarized in Table~\ref{table:spectra_results}.

Of the 172 pulsars, 67 ($\sim$39\%) were best fitted with the PL model, 41 ($\sim$24\%) with the BPL model, and 64 ($\sim$37\%) with the TO model, although the frequency coverage and number of available flux density measurements may potentially affect model selection. When the sample was restricted to the 136 pulsars for which our 8.60~GHz measurements were the highest-frequency data points included in the fit, we found 59, 33, and 44 pulsars best fitted by the PL, BPL, and TO models, respectively; compared with the full sample, the PL fraction was slightly higher, the TO fraction was lower, and the BPL fraction remained nearly unchanged.

\subsubsection{Spectral Breaks}

Our flux density measurements at 2.25 and 8.60~GHz primarily extended the high-frequency coverage of the spectra. In most cases, this provided only limited additional constraints on low-frequency turnovers, which typically occur at lower observing frequencies (e.g., $\lesssim300$~MHz). We therefore focus here on spectral breaks. \citet{Sieber73} first used the BPL model to describe the spectra of some pulsars. Of the 45 pulsars studied by \citet{mgj94}, 25 were found to exhibit spectral breaks, with steeper spectra above break frequencies ranging from $\sim$0.4 to 9.1~GHz. Subsequent studies have also applied the BPL model and investigated spectral breaks for different pulsar samples (e.g., \citealt{Maron00, bkk16, Jankowski18}).

\begin{figure}[htp!]
    \centering
    \includegraphics[width=0.6\linewidth]{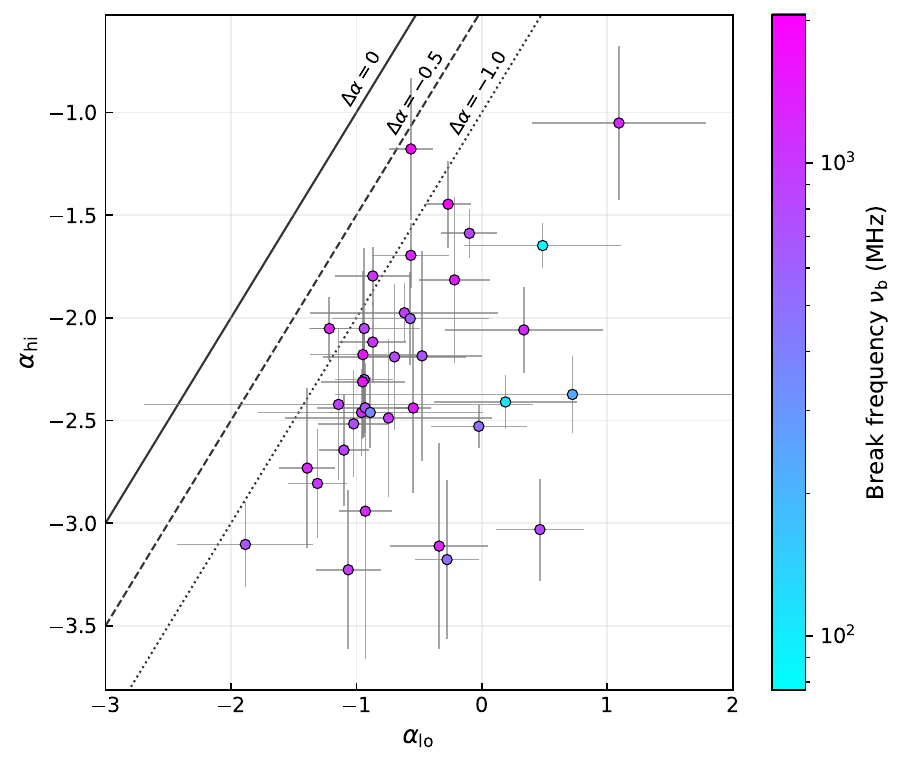}
    \caption{Spectral indices below and above the break frequency for 38 pulsars (see text for details). The colors indicate the frequency of the spectral break, while the solid, dashed, and dotted lines indicate $\Delta \alpha \equiv \alpha_{\mathrm{hi}} - \alpha_{\mathrm{lo}}$ equals $0$, $-0.5$, and $-1.0$, respectively.}
    \label{fig:ahi_vs_alo}
\end{figure}

Figure~\ref{fig:ahi_vs_alo} shows the spectral indices below ($\alpha_{\mathrm{lo}}$) and above ($\alpha_{\mathrm{hi}}$) the break frequency ($\nu_\mathrm{b}$) for 38 pulsars, each with at least three available flux density measurements both below and above the break frequency. All these pulsars exhibit spectral steepening above the break frequency; their break frequencies range from $\sim$0.08 to 2.1~GHz, with a median of approximately 1.0~GHz, lower than the mean value of 2.2$\pm$0.4~GHz found by \citet{mgj94}. Defining the change in spectral indices as $\Delta \alpha \equiv \alpha_{\mathrm{hi}} - \alpha_{\mathrm{lo}}$, we find that $\Delta \alpha$ is typically lower than $-1$, with a median value of $-1.5$. The spectral indices above the break frequency have a median value of $-2.34$ (standard deviation 0.52), generally steeper than those of the PL pulsars in our sample (see the next section).

\startlongtable
\begin{deluxetable}{lcccccccccc}
\tablecaption{Best-fitting spectral models and parameters for 172 pulsars. For each pulsar, the table lists the number of flux density measurements included in the fit ($N_{\mathrm{fit}}$), the fitted frequency range, the preferred spectral model (see Section~\ref{sec:spectral fit}), the relative preference of the best-fitting model ($p_\mathrm{best}$), and the corresponding fitted parameters. Here, $\alpha_{\mathrm{s}}$ is the spectral index, $\beta$ characterizes the smoothness of the turnover, $\alpha_{\mathrm{lo}}$ and $\alpha_{\mathrm{hi}}$ are the spectral indices below and above the break frequency $\nu_\mathrm{b}$, respectively, and $\nu_\mathrm{p}$ is the peak frequency.}
\label{table:spectra_results}
\tablehead{\multicolumn{1}{l}{PSRJ} & \colhead{$N_\mathrm{fit}$} & \colhead{Freq. range} & \colhead{Type} & \colhead{$p_\mathrm{best}$} & \colhead{$\alpha_{\mathrm{s}}$} & \colhead{$\beta$} & \colhead{$\alpha_{\mathrm{lo}}$} & \colhead{$\alpha_{\mathrm{hi}}$} & \colhead{$\nu_\mathrm{b}$} & \colhead{$\nu_\mathrm{p}$} \\
\multicolumn{1}{l}{} & \colhead{} & \colhead{(MHz)} & \colhead{} & \colhead{} & \colhead{} & \colhead{} & \colhead{} & \colhead{} & \colhead{(MHz)} & \colhead{(MHz)}}

\startdata
J0014+4746 & 14 & $59-8600$ & PL & 0.72 & $-1.14\pm0.11$ & \nodata & \nodata & \nodata & \nodata & \nodata \\
J0034$-$0721 & 34 & $20-8600$ & BPL & 0.92 & \nodata & \nodata & $0.49\pm0.62$ & $-1.65\pm0.11$ & $77\pm21$ & \nodata \\
J0125$-$2327 & 12 & $154-8600$ & BPL & 0.86 & \nodata & \nodata & $-0.57\pm0.31$ & $-1.70\pm0.16$ & $1270\pm100$ & \nodata \\
J0134$-$2937\tablenotemark{a} & 8 & $154-8600$ & PL & 0.57 & $-1.22\pm0.15$ & \nodata & \nodata & \nodata & \nodata & \nodata \\
J0139+5814 & 17 & $102-10550$ & PL & 0.55 & $-1.69\pm0.13$ & \nodata & \nodata & \nodata & \nodata & \nodata \\
J0141+6009 & 21 & $49-8600$ & TO & 0.94 & $-5.29\pm0.37$ & $0.14\pm0.01$ & \nodata & \nodata & \nodata & $48\pm17$ \\
J0147+5922 & 15 & $102-32000$ & PL & 0.94 & $-0.99\pm0.13$ & \nodata & \nodata & \nodata & \nodata & \nodata \\
J0152$-$1637 & 31 & $35-8600$ & TO & 0.57 & $-2.91\pm0.87$ & $0.29\pm0.15$ & \nodata & \nodata & \nodata & $19\pm10$ \\
J0157+6212 & 12 & $102-8600$ & TO & 0.50 & $-3.92\pm0.42$ & $0.17\pm0.02$ & \nodata & \nodata & \nodata & $198\pm81$ \\
\nodata & \nodata & \nodata & \nodata & \nodata & \nodata & \nodata & \nodata & \nodata & \nodata & \nodata\\
\enddata
\tablenotetext{}{\textbf{Notes.} References for the literature flux density measurements used in the fits are
listed in Table~\ref{table:flux_references}. (This table is available in its entirety in machine-readable form in the online article.)}
\tablenotetext{a}{Pulsars for which no spectral index is listed in the ATNF Pulsar Catalogue (v2.6.5).}
\end{deluxetable}

\figsetstart
\figsetnum{11}
\figsettitle{Best-fitting radio spectra for 172 pulsars using \textsc{pulsar\_spectra}.}

\figsetgrpstart
\figsetgrpnum{11.1}
\figsetgrptitle{Radio spectra (PSRs~J0014+4746--J0157+6212)}
\figsetplot{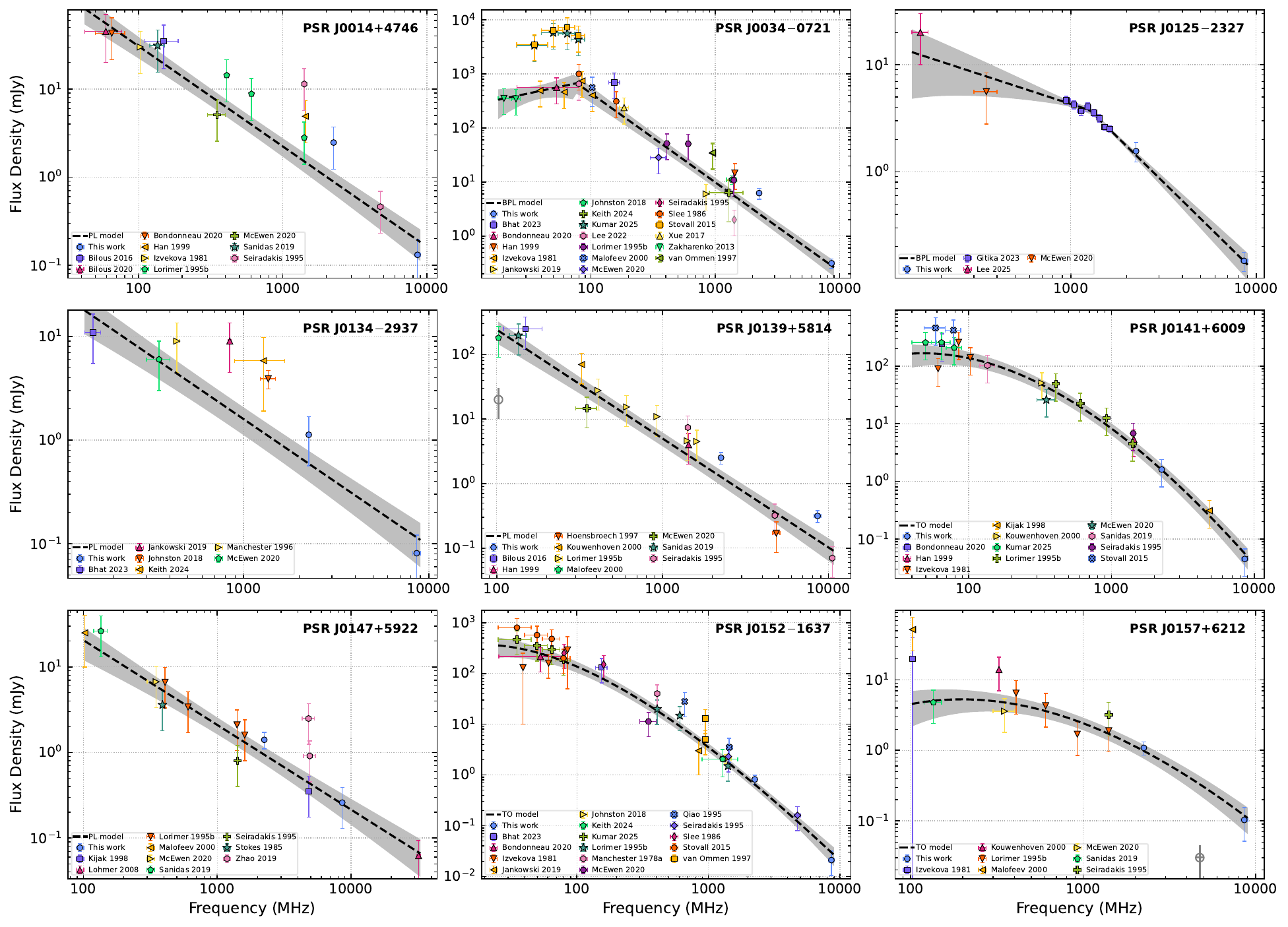}
\figsetgrpnote{Best-fitting radio spectra for a subset of pulsars.}
\figsetgrpend

\figsetgrpstart
\figsetgrpnum{11.2}
\figsetgrptitle{Radio spectra (PSRs~J0212+5222--J0502+4654)}
\figsetplot{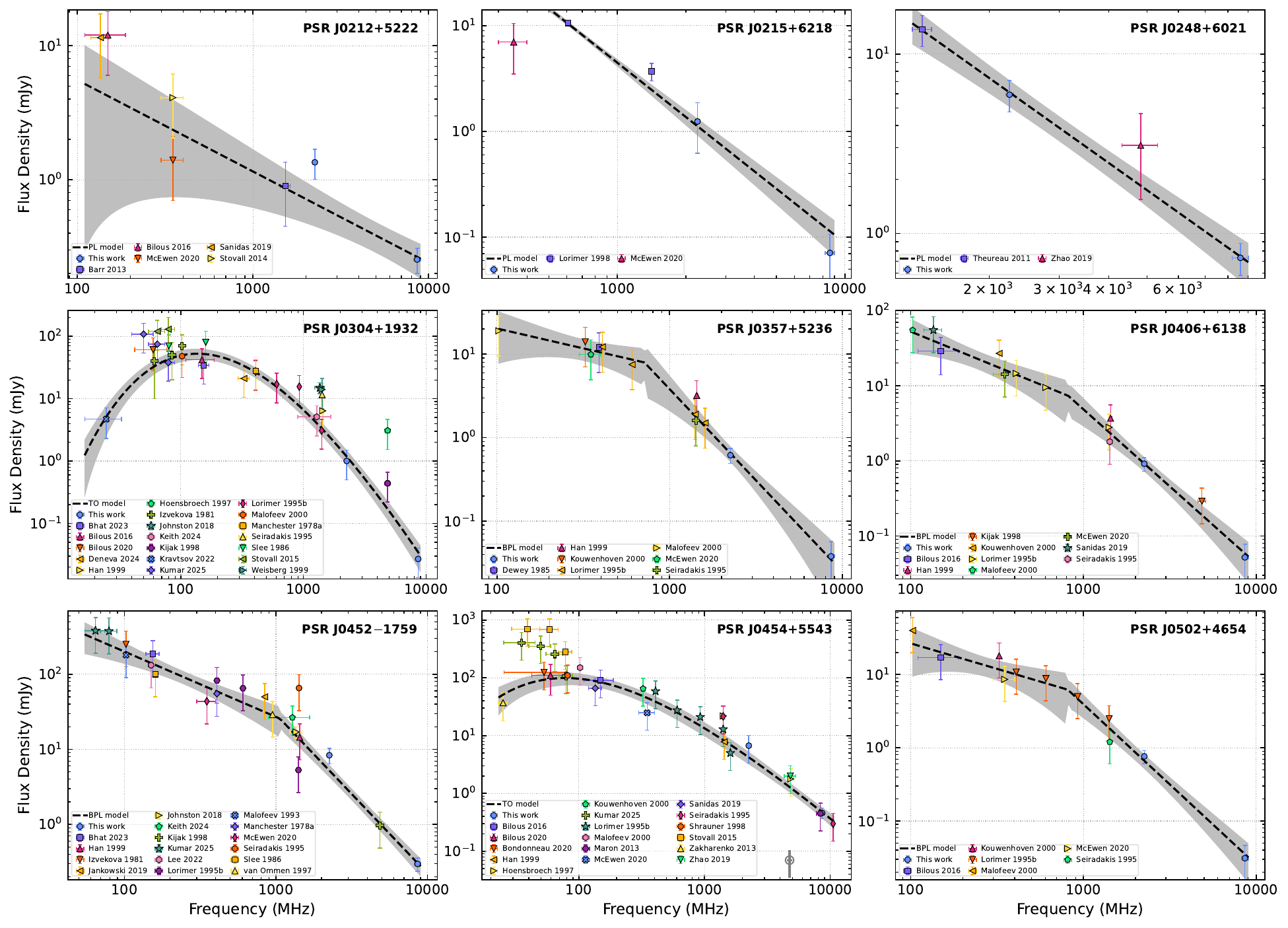}
\figsetgrpnote{Best-fitting radio spectra for a subset of pulsars.}
\figsetgrpend

\figsetgrpstart
\figsetgrpnum{11.3}
\figsetgrptitle{Radio spectra (PSRs~J0525+1115--J0627+0706)}
\figsetplot{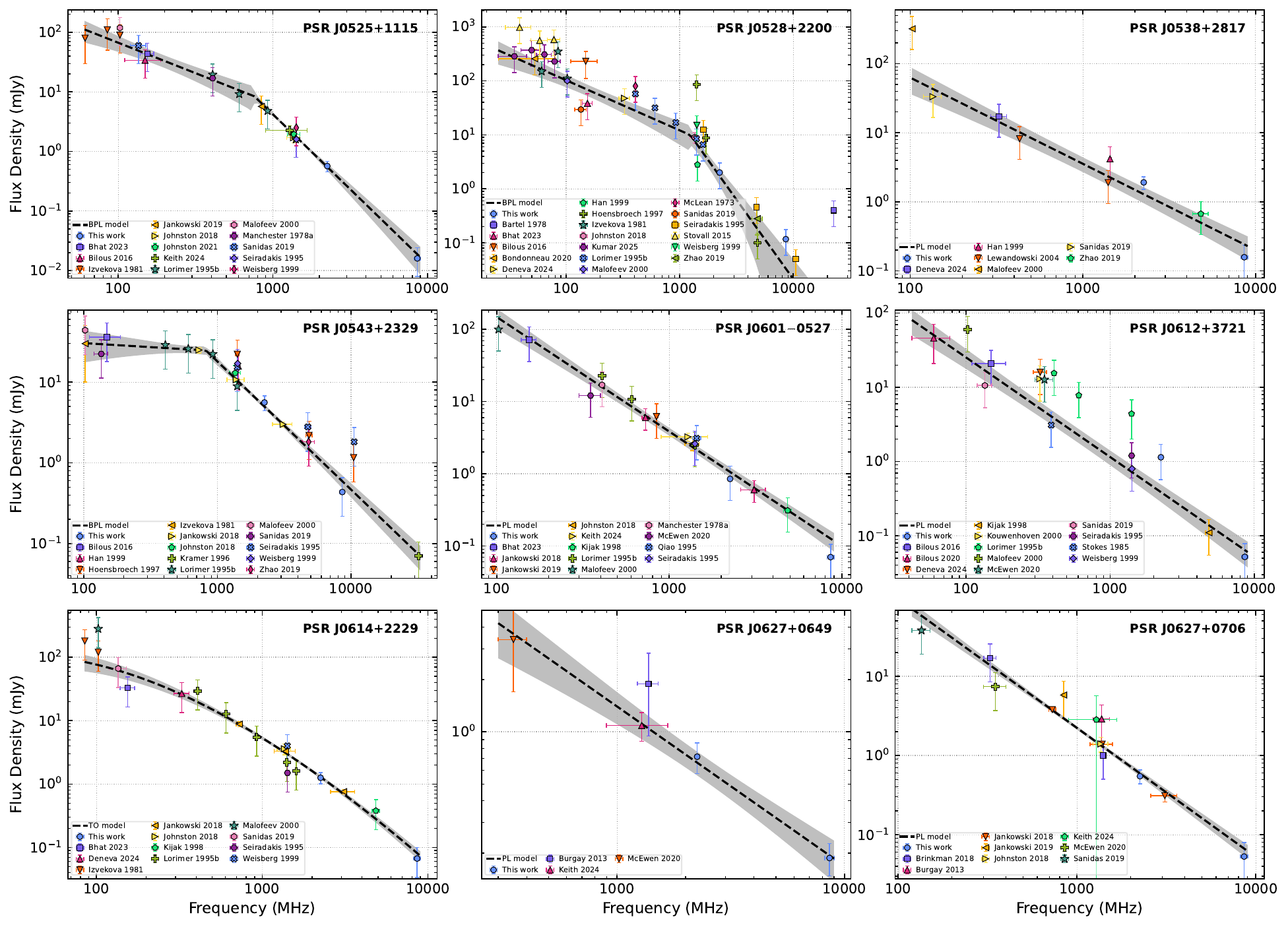}
\figsetgrpnote{Best-fitting radio spectra for a subset of pulsars.}
\figsetgrpend

\figsetgrpstart
\figsetgrpnum{11.4}
\figsetgrptitle{Radio spectra (PSRs~J0629+2415--J0742$-$2822)}
\figsetplot{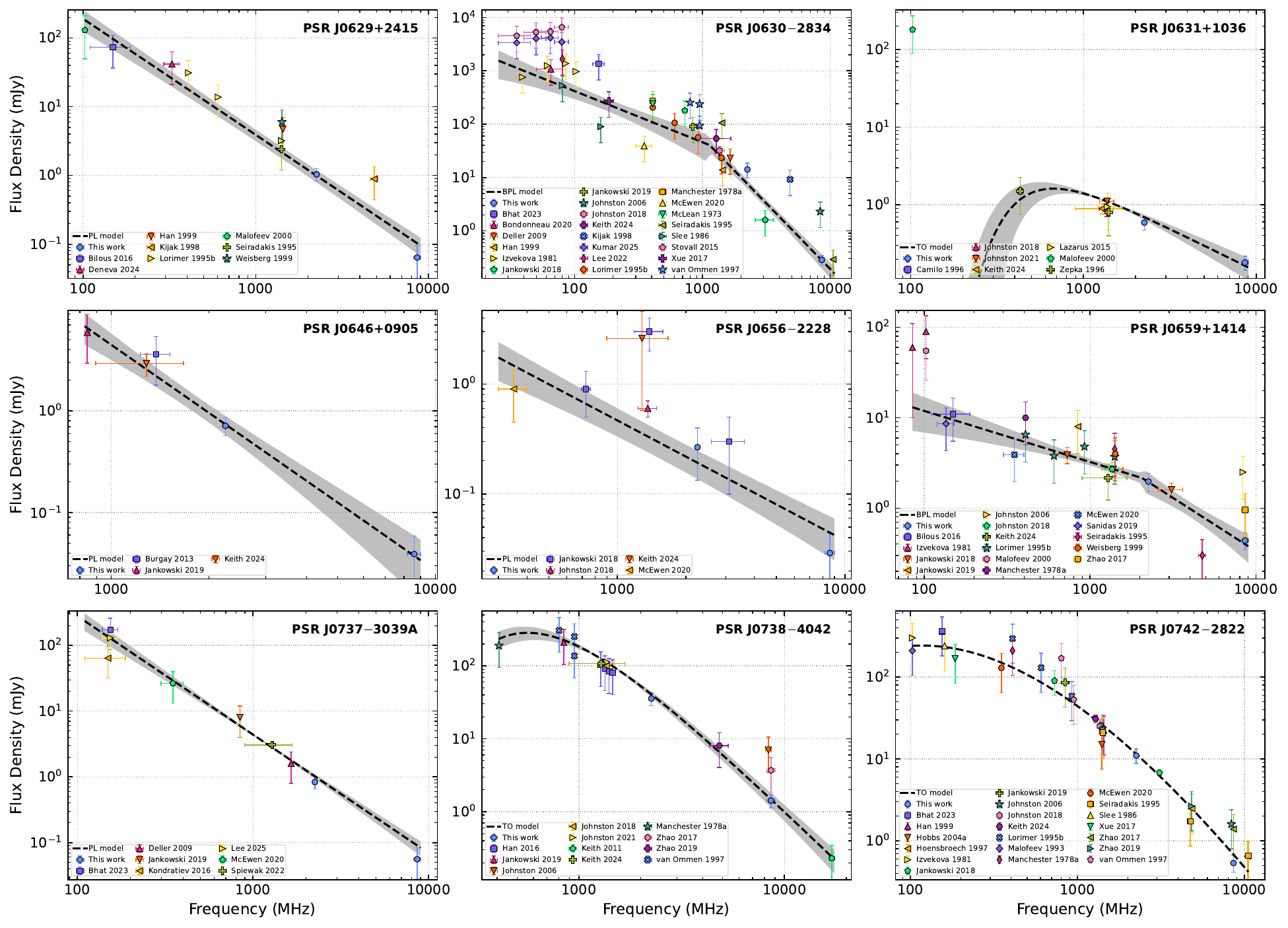}
\figsetgrpnote{Best-fitting radio spectra for a subset of pulsars.}
\figsetgrpend

\figsetgrpstart
\figsetgrpnum{11.5}
\figsetgrptitle{Radio spectra (PSRs~J0758$-$1528--J1041$-$1942)}
\figsetplot{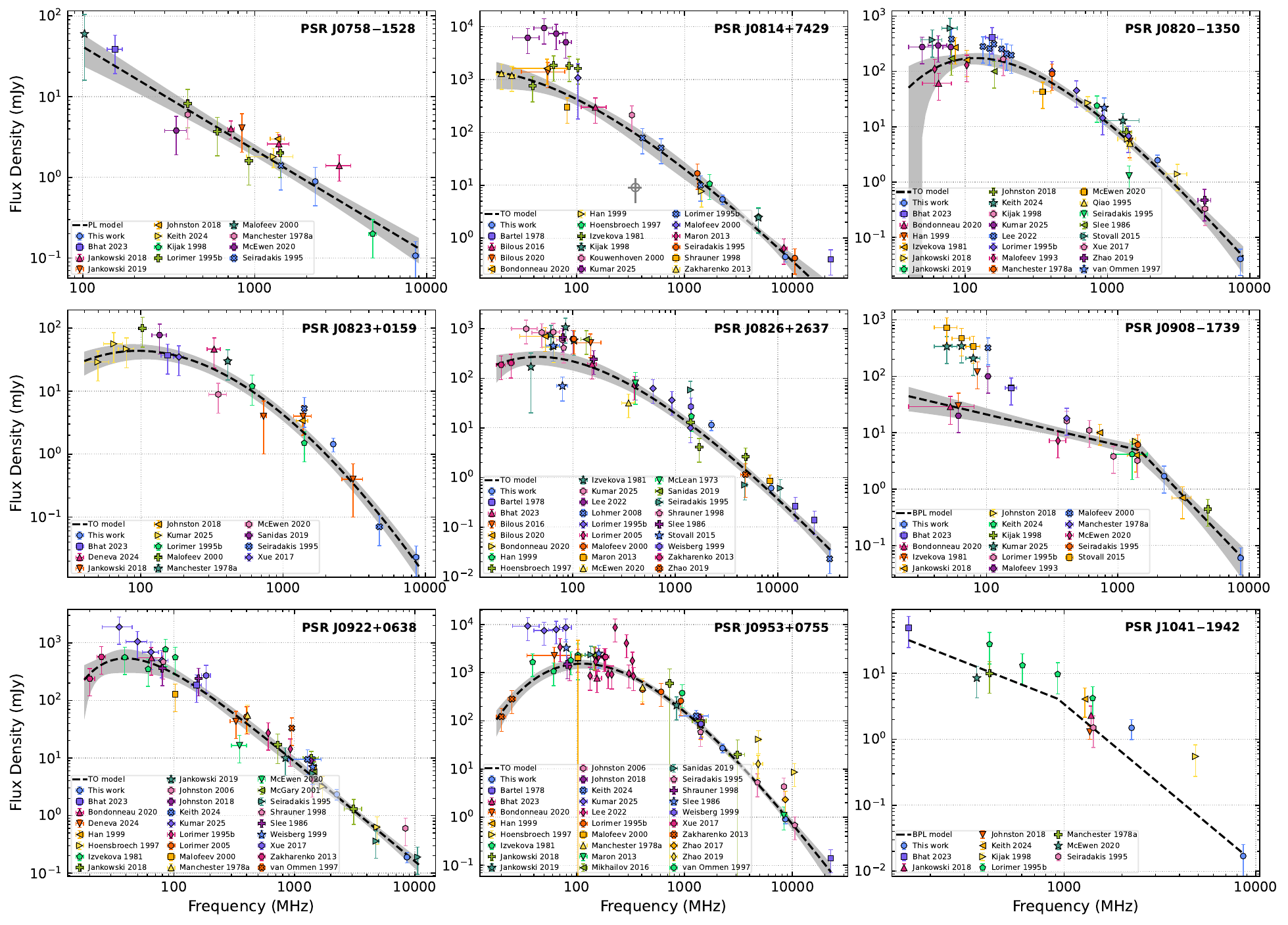}
\figsetgrpnote{Best-fitting radio spectra for a subset of pulsars.}
\figsetgrpend

\figsetgrpstart
\figsetgrpnum{11.6}
\figsetgrptitle{Radio spectra (PSRs~J1115+5030--J1532+2745)}
\figsetplot{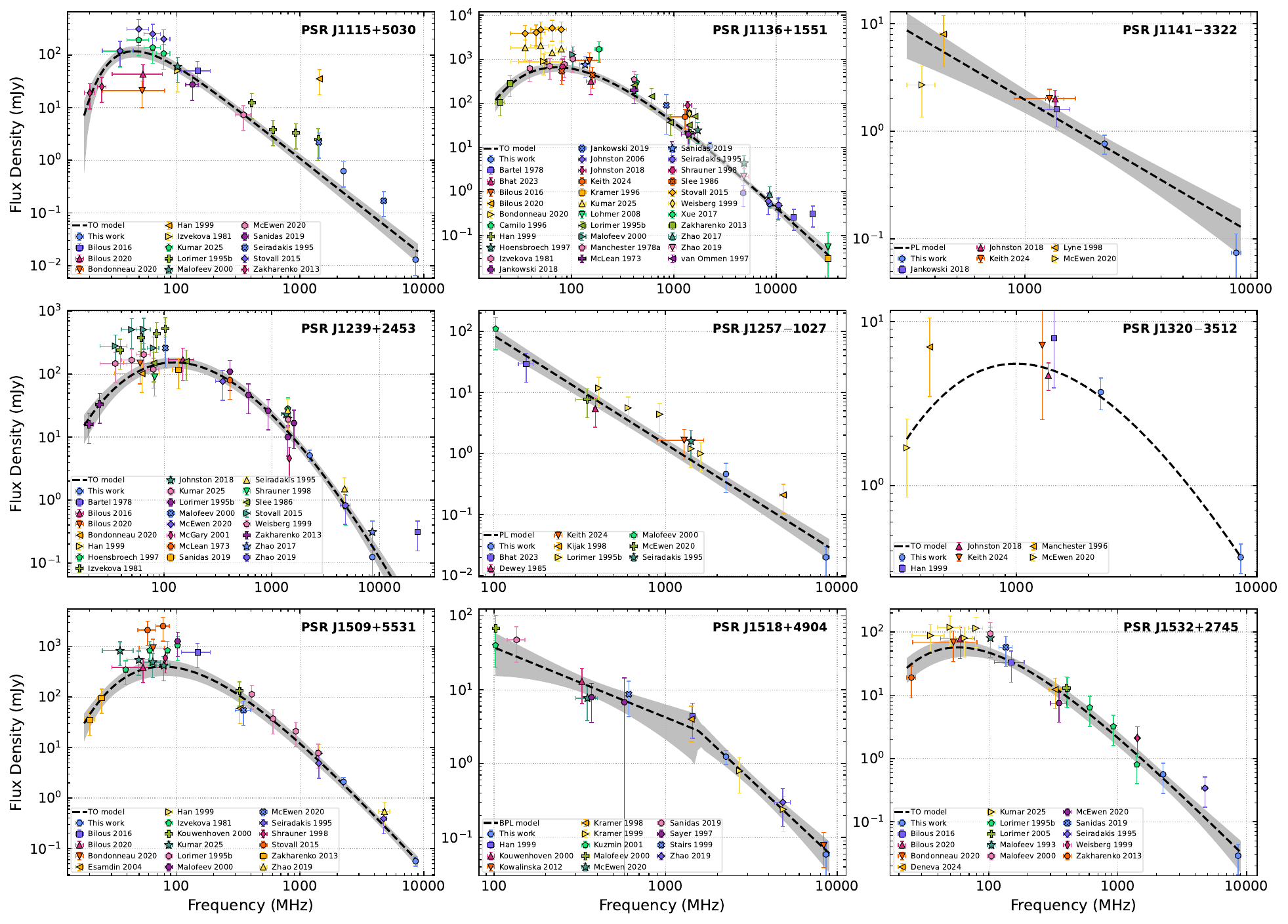}
\figsetgrpnote{Best-fitting radio spectra for a subset of pulsars.}
\figsetgrpend

\figsetgrpstart
\figsetgrpnum{11.7}
\figsetgrptitle{Radio spectra (PSRs~J1543+0929--J1705$-$3950)}
\figsetplot{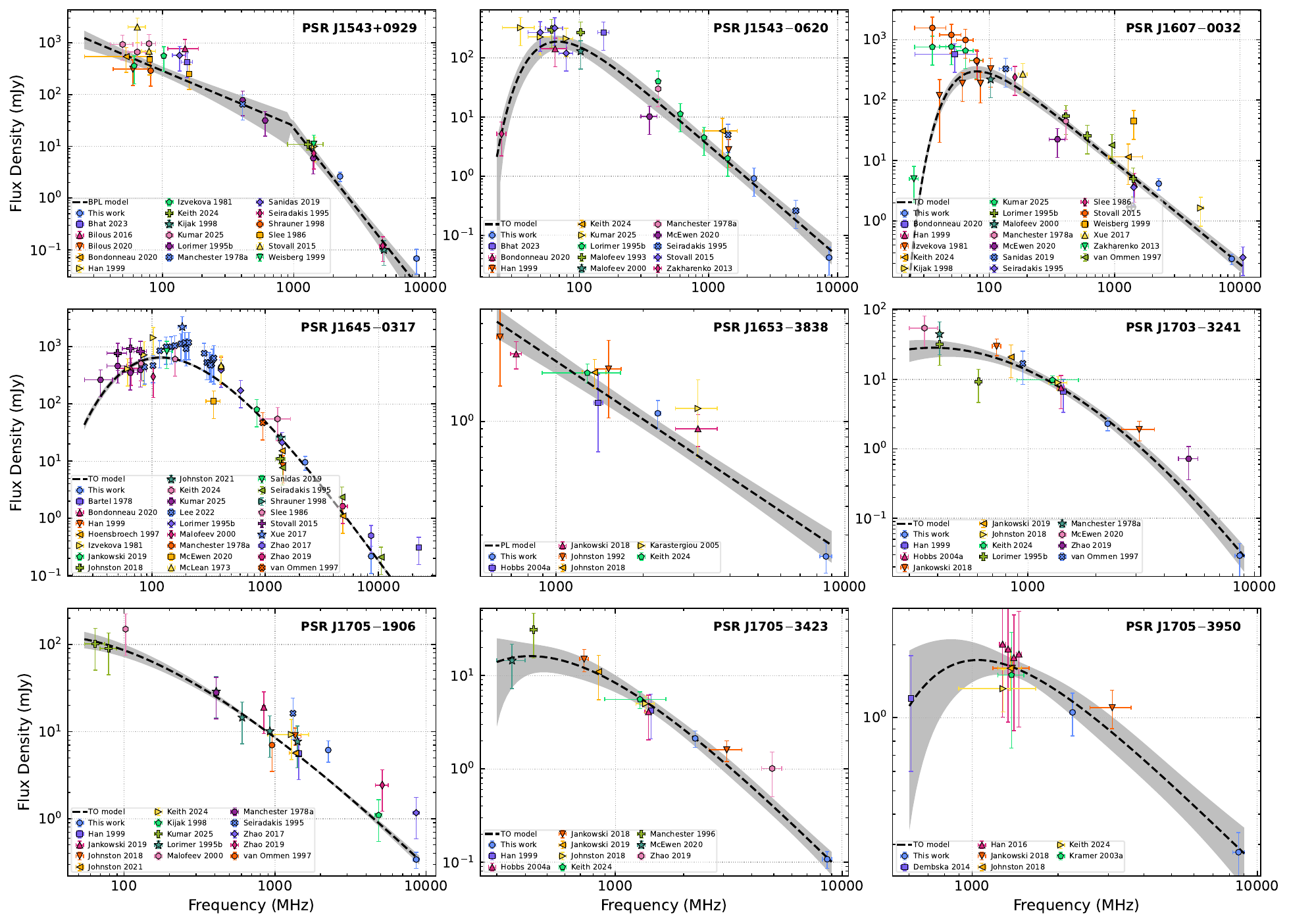}
\figsetgrpnote{Best-fitting radio spectra for a subset of pulsars.}
\figsetgrpend

\figsetgrpstart
\figsetgrpnum{11.8}
\figsetgrptitle{Radio spectra (PSRs~J1709$-$1640--J1735$-$0724)}
\figsetplot{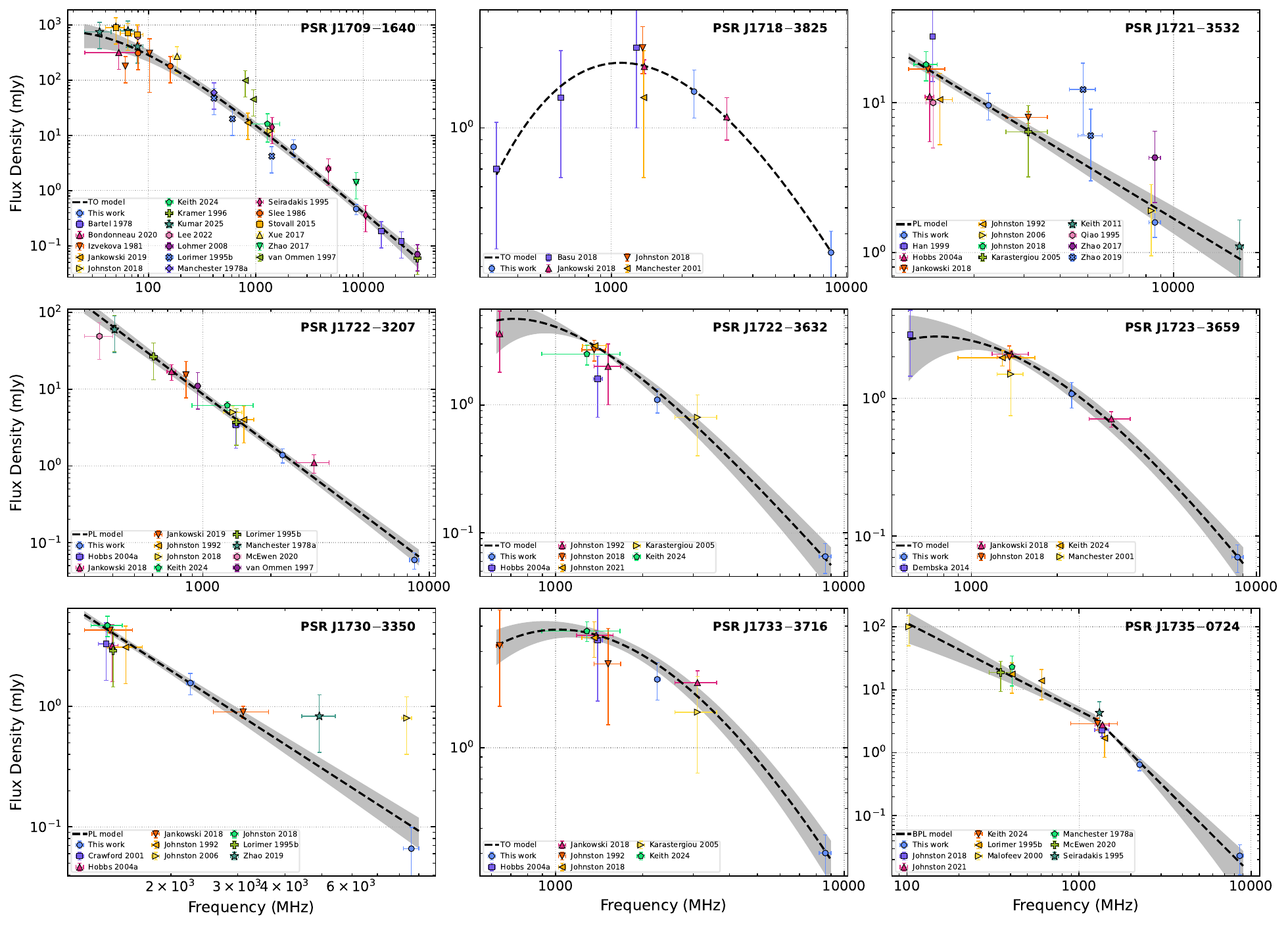}
\figsetgrpnote{Best-fitting radio spectra for a subset of pulsars.}
\figsetgrpend

\figsetgrpstart
\figsetgrpnum{11.9}
\figsetgrptitle{Radio spectra (PSRs~J1739$-$2903--J1751$-$3323)}
\figsetplot{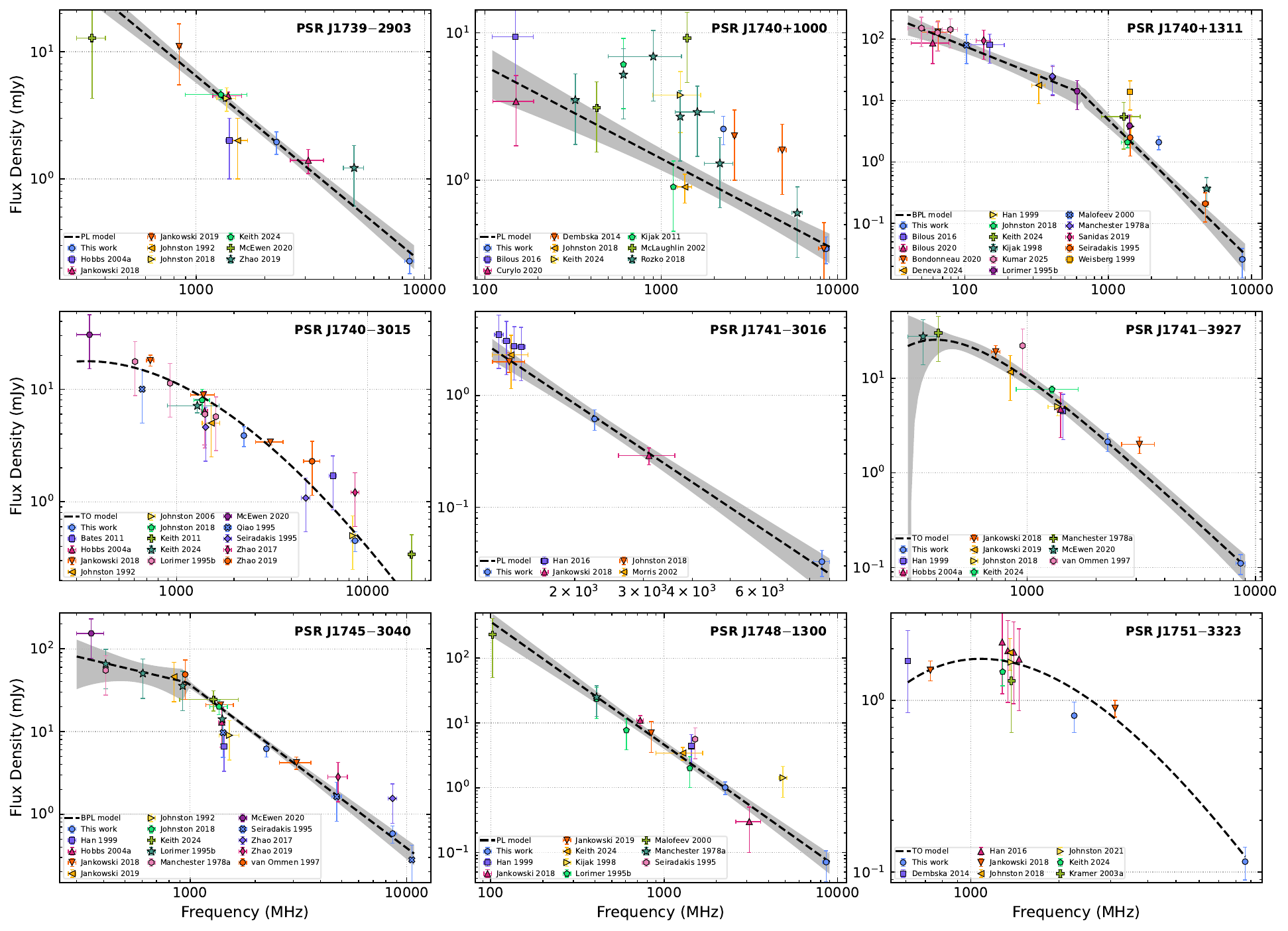}
\figsetgrpnote{Best-fitting radio spectra for a subset of pulsars.}
\figsetgrpend

\figsetgrpstart
\figsetgrpnum{11.10}
\figsetgrptitle{Radio spectra (PSRs~J1752$-$2806--J1809$-$1917)}
\figsetplot{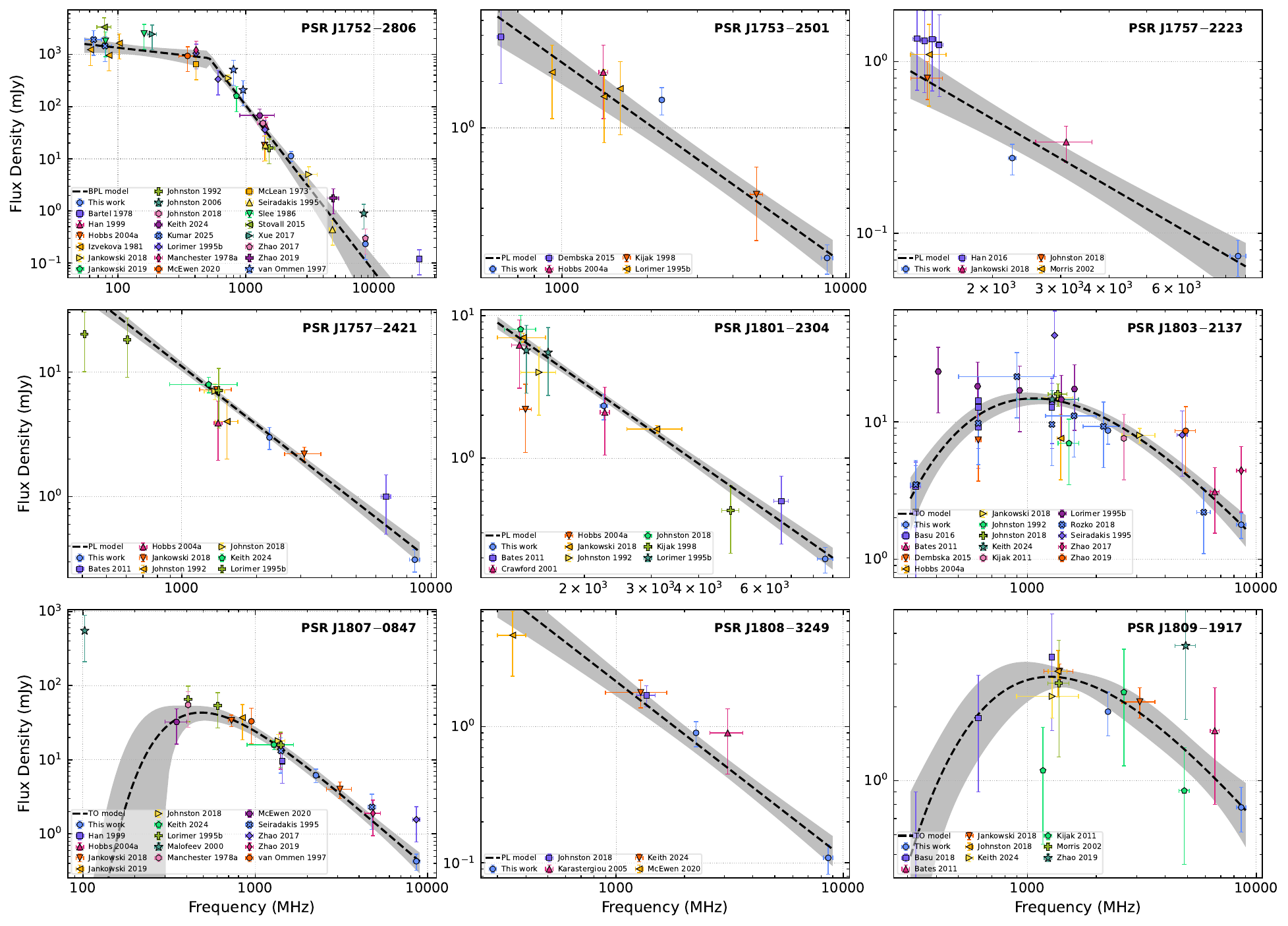}
\figsetgrpnote{Best-fitting radio spectra for a subset of pulsars.}
\figsetgrpend

\figsetgrpstart
\figsetgrpnum{11.11}
\figsetgrptitle{Radio spectra (PSRs~J1817$-$3618--J1828$-$0611)}
\figsetplot{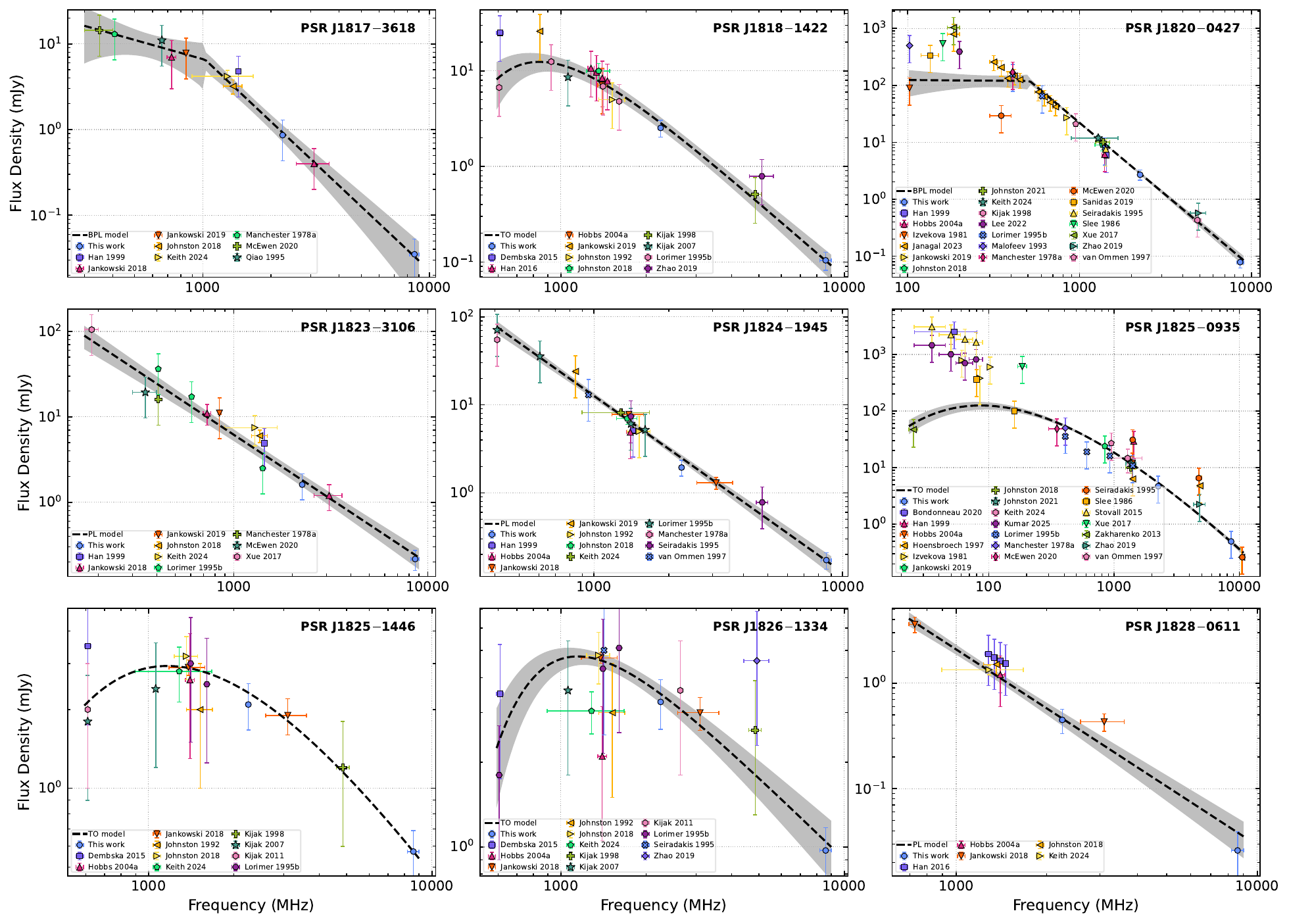}
\figsetgrpnote{Best-fitting radio spectra for a subset of pulsars.}
\figsetgrpend

\figsetgrpstart
\figsetgrpnum{11.12}
\figsetgrptitle{Radio spectra (PSRs~J1828$-$1101--J1835$-$1106)}
\figsetplot{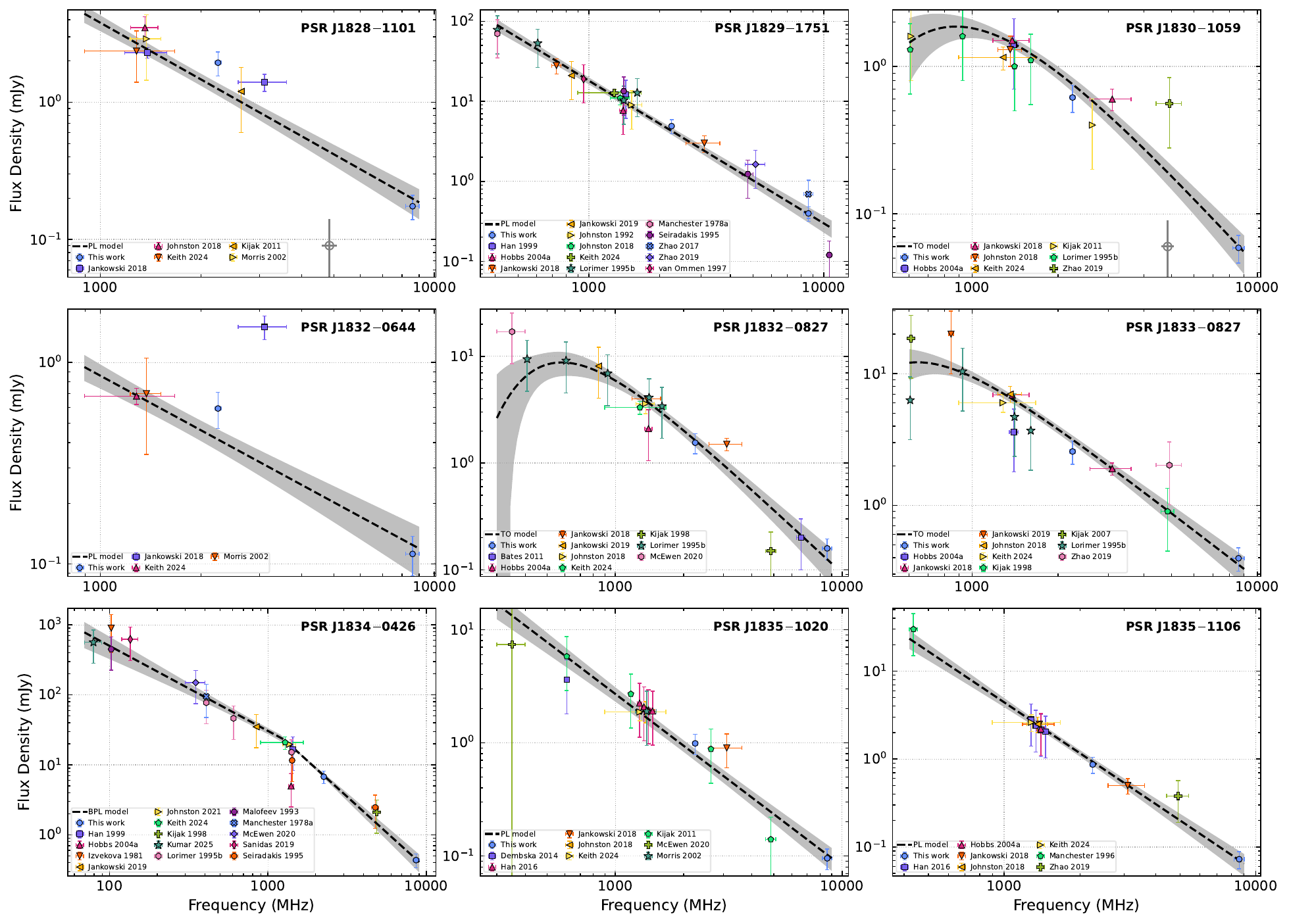}
\figsetgrpnote{Best-fitting radio spectra for a subset of pulsars.}
\figsetgrpend

\figsetgrpstart
\figsetgrpnum{11.13}
\figsetgrptitle{Radio spectra (PSRs~J1836$-$0436--J1844$-$0538)}
\figsetplot{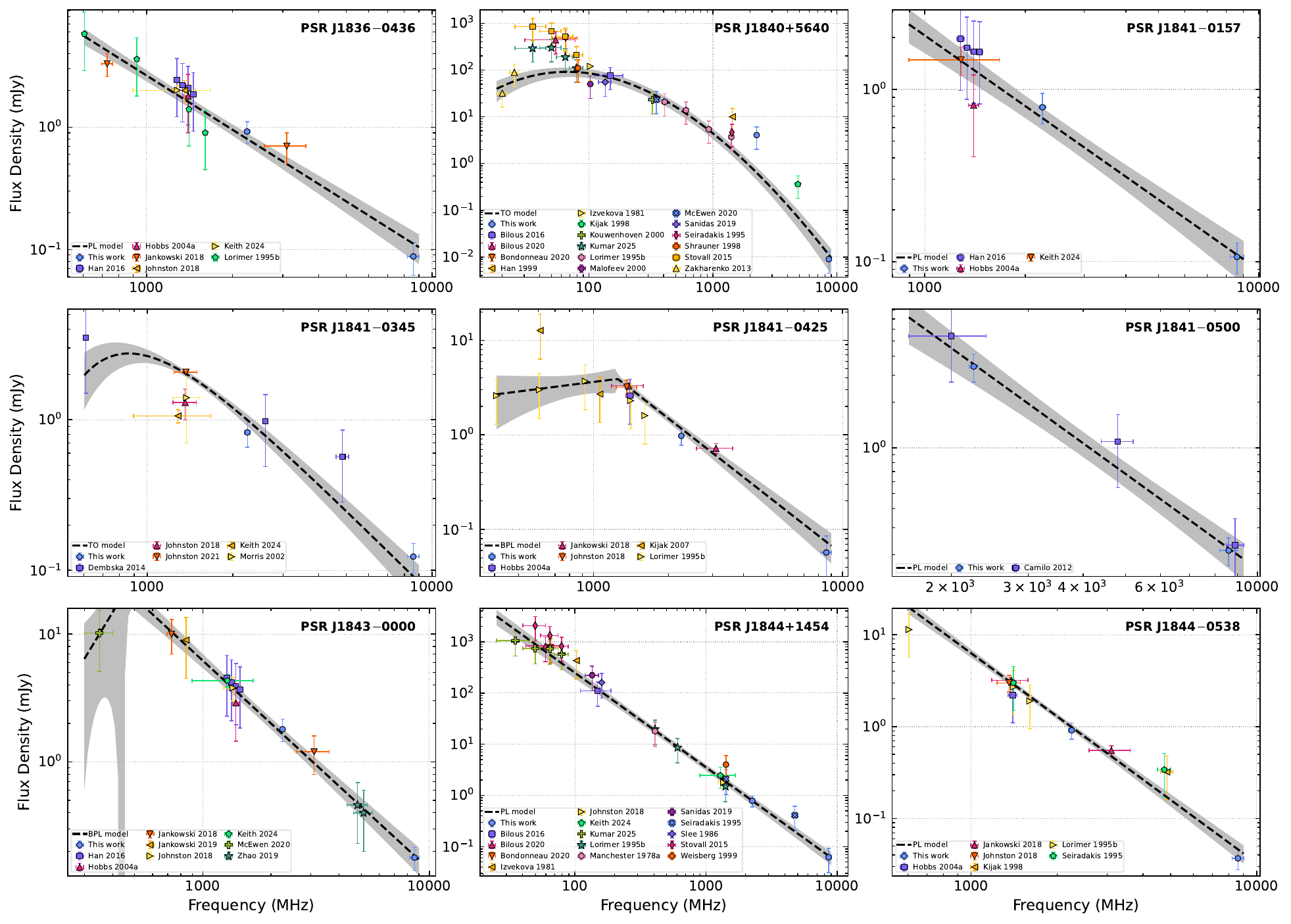}
\figsetgrpnote{Best-fitting radio spectra for a subset of pulsars.}
\figsetgrpend

\figsetgrpstart
\figsetgrpnum{11.14}
\figsetgrptitle{Radio spectra (PSRs~J1845$-$0434--J1901+0331)}
\figsetplot{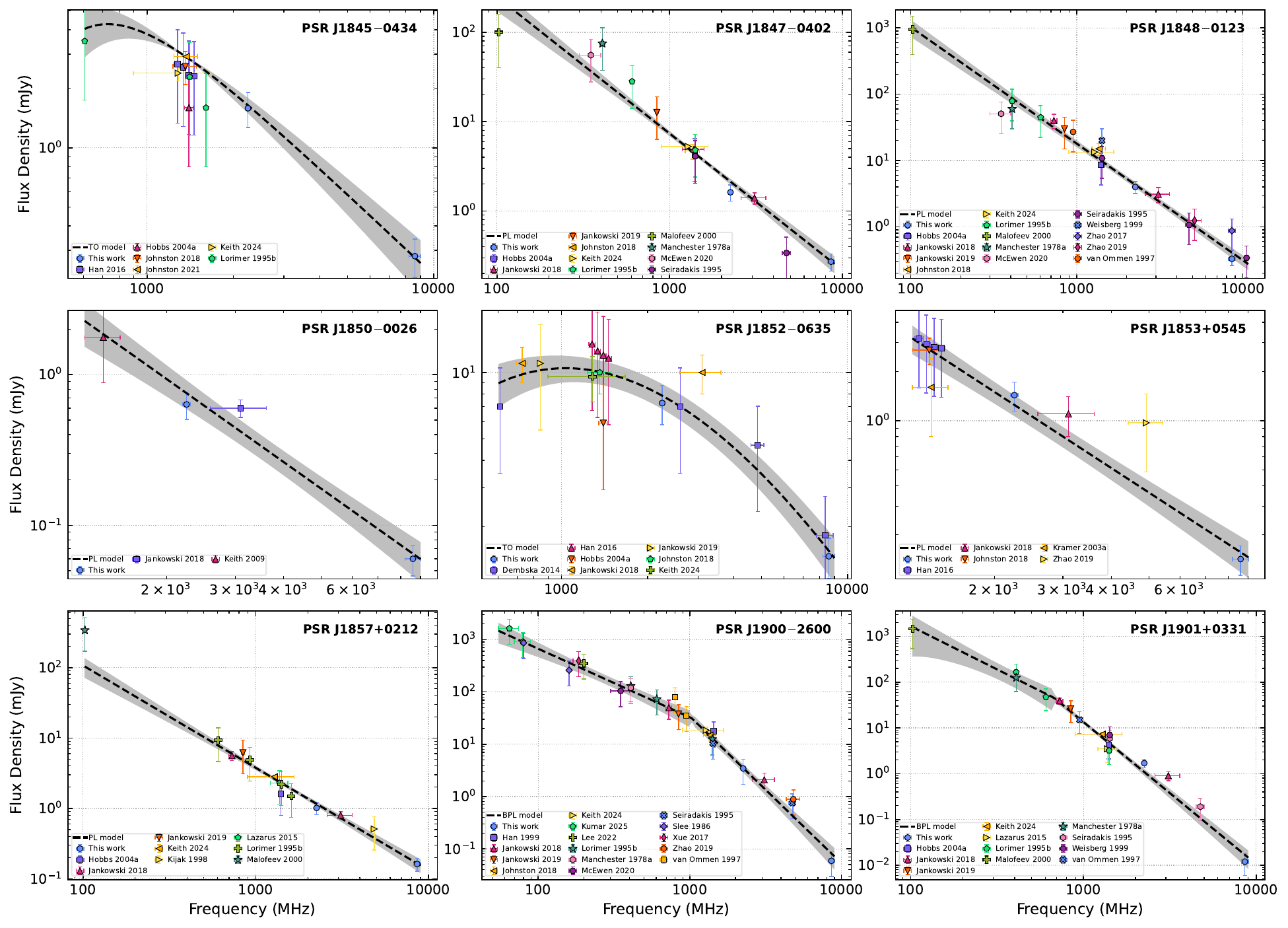}
\figsetgrpnote{Best-fitting radio spectra for a subset of pulsars.}
\figsetgrpend

\figsetgrpstart
\figsetgrpnum{11.15}
\figsetgrptitle{Radio spectra (PSRs~J1901+0435--J1914+0219)}
\figsetplot{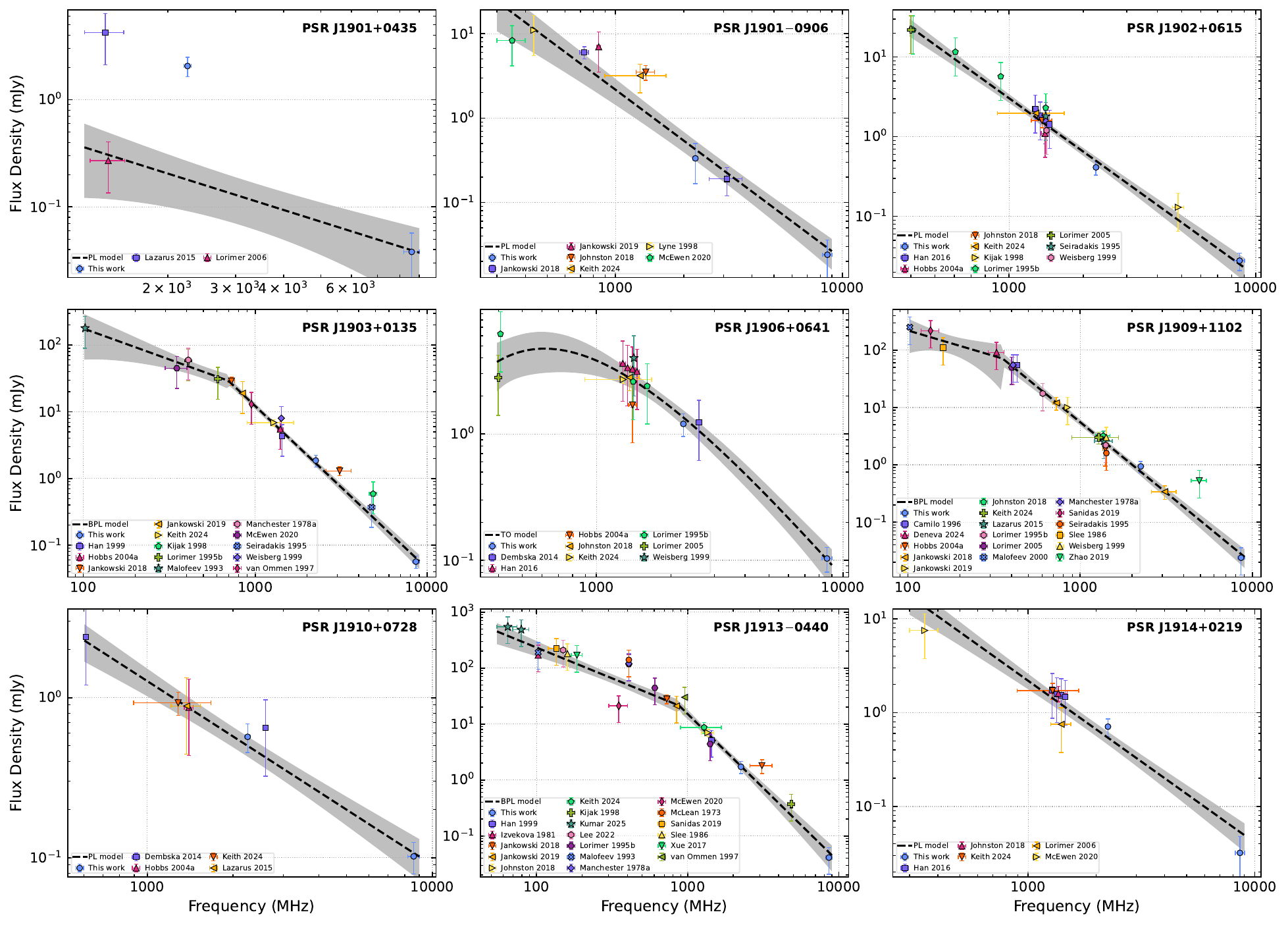}
\figsetgrpnote{Best-fitting radio spectra for a subset of pulsars.}
\figsetgrpend

\figsetgrpstart
\figsetgrpnum{11.16}
\figsetgrptitle{Radio spectra (PSRs~J1915+1009--J1948+3540)}
\figsetplot{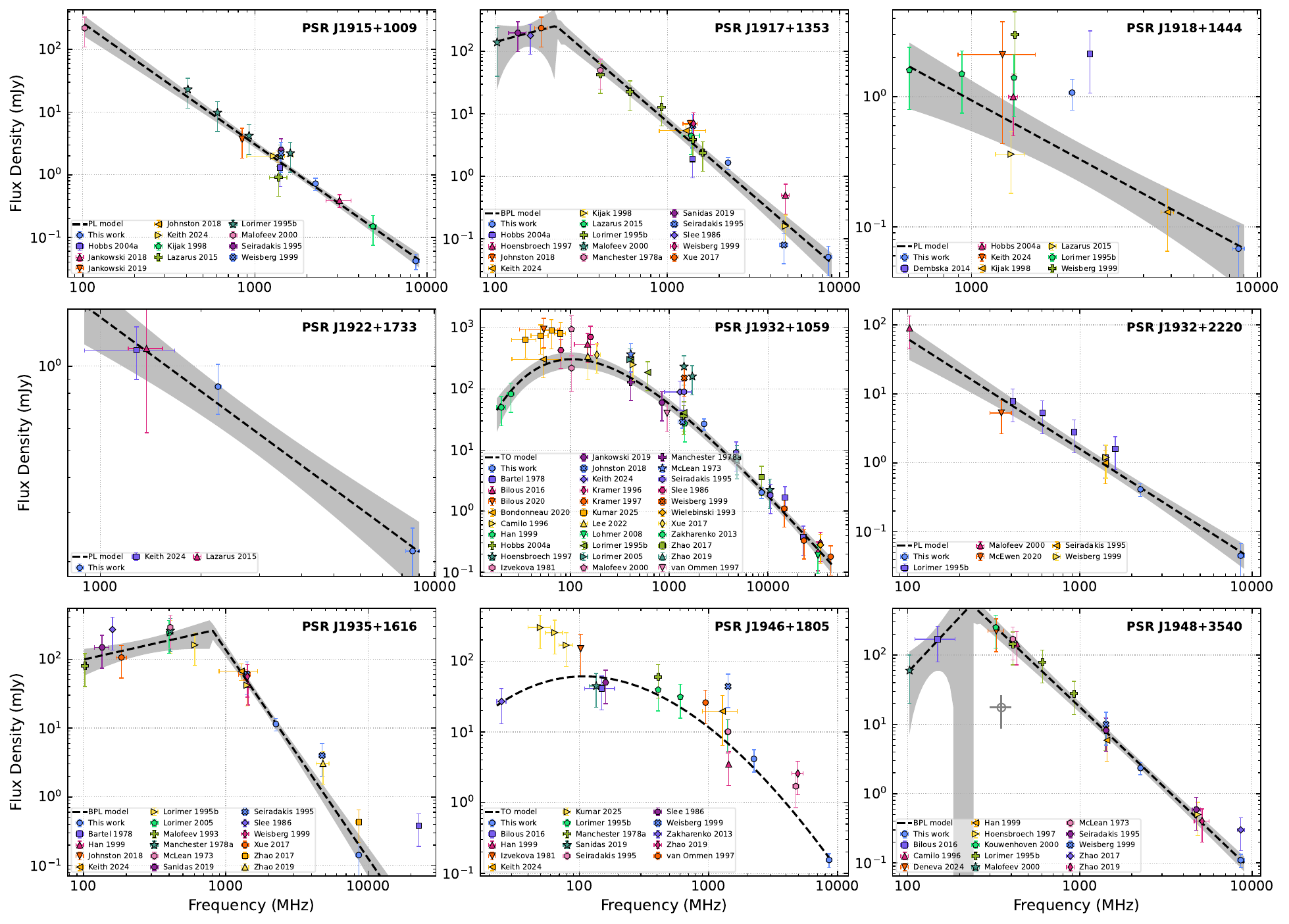}
\figsetgrpnote{Best-fitting radio spectra for a subset of pulsars.}
\figsetgrpend

\figsetgrpstart
\figsetgrpnum{11.17}
\figsetgrptitle{Radio spectra (PSRs~J1954+2923--J2023+5037)}
\figsetplot{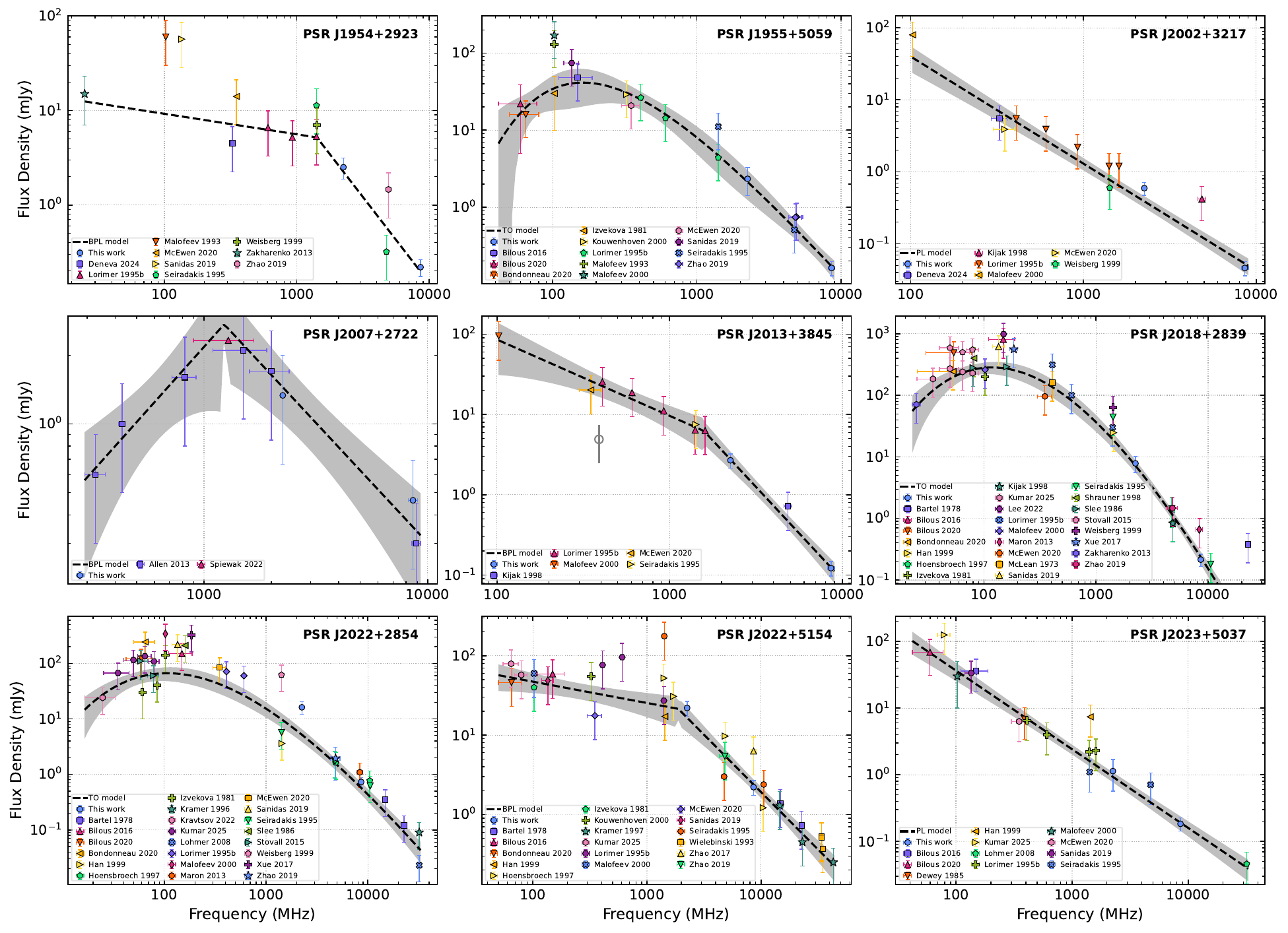}
\figsetgrpnote{Best-fitting radio spectra for a subset of pulsars.}
\figsetgrpend

\figsetgrpstart
\figsetgrpnum{11.18}
\figsetgrptitle{Radio spectra (PSRs~J2037+3621--J2206+6151)}
\figsetplot{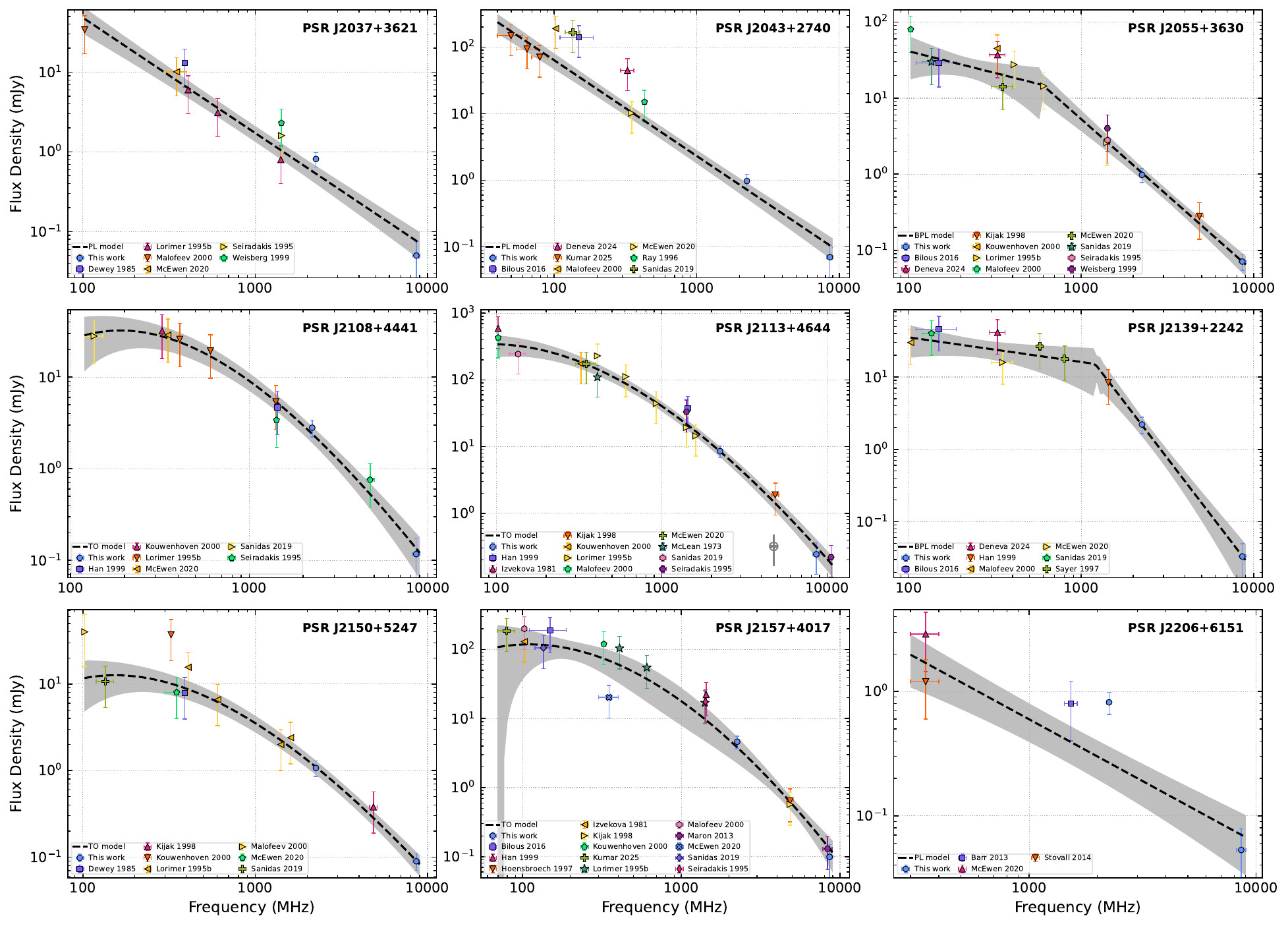}
\figsetgrpnote{Best-fitting radio spectra for a subset of pulsars.}
\figsetgrpend

\figsetgrpstart
\figsetgrpnum{11.19}
\figsetgrptitle{Radio spectra (PSRs~J2215+1538--J2346$-$0609)}
\figsetplot{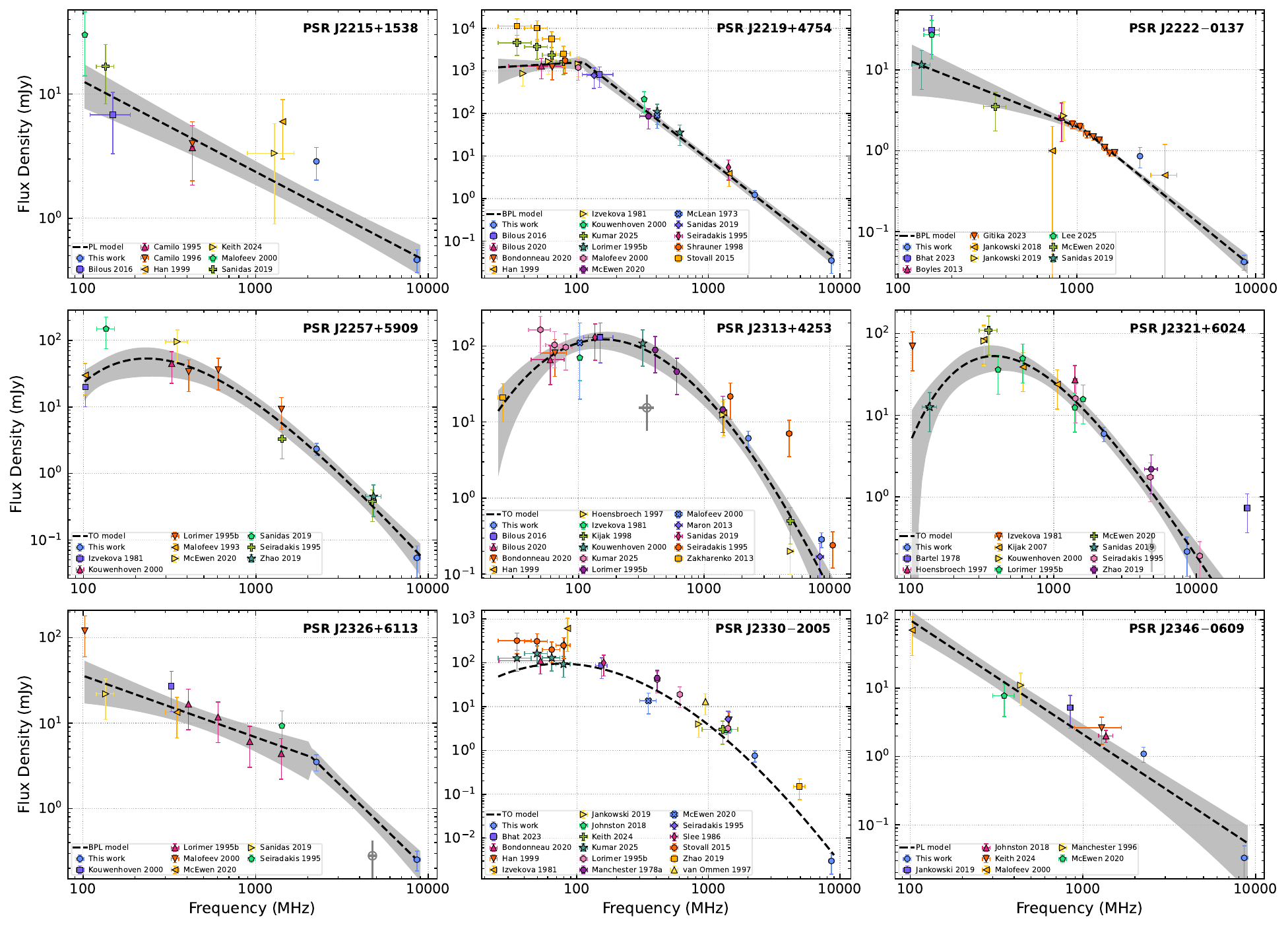}
\figsetgrpnote{Best-fitting radio spectra for a subset of pulsars.}
\figsetgrpend

\figsetgrpstart
\figsetgrpnum{11.20}
\figsetgrptitle{Radio spectrum (PSR~J2354+6155)}
\figsetplot{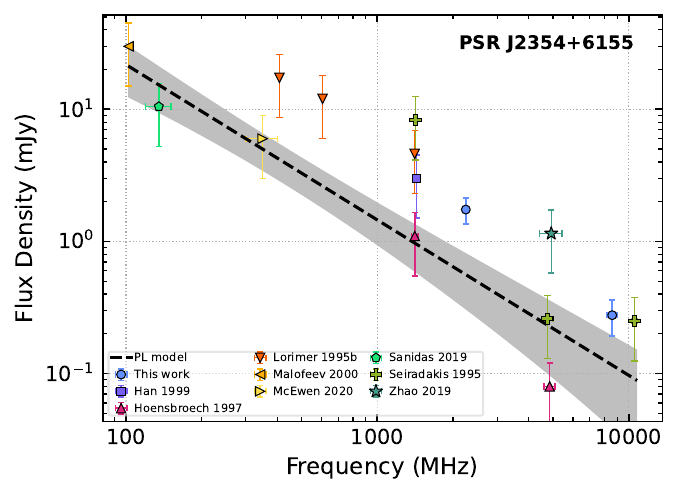}
\figsetgrpnote{Best-fitting radio spectra for a subset of pulsars.}
\figsetgrpend
\figsetend

\subsubsection{Comparison with Published Spectral Indices}

Of the 172 pulsars with fitted spectra, 13 lack published spectral indices in the ATNF Pulsar Catalogue (see Table~\ref{table:spectra_results}). With the exception of PSR~J1826$-$1334, these pulsars generally have sparse published flux density measurements above 2~GHz. We find that 11 of these are best described by a simple PL model. However, the relatively small number of available flux density measurements, with a median of $N_{\mathrm{fit}}=5$, may limit the robustness of the model selection. For seven of these 11 pulsars, i.e., PSRs~J0134$-$2937, J0627+0649, J0646+0905, J1808$-$3249, J1850$-$0026, J1922+1733, and J2346$-$0609, \citet{pkj23} reported spectral indices derived from single-epoch MeerKAT L-band observations centered at 1284~MHz with a bandwidth of 775~MHz. Our fitted spectral indices are generally consistent with their measurements, except for PSR~J2346$-$0609. For this pulsar, we derive a spectral index of $\alpha_{\mathrm{s}}=-1.67\pm0.22$ over 0.1--8.6~GHz, in contrast to the positive value of $\alpha_{\mathrm{s}}=0.33\pm0.30$ reported by \citet{pkj23}. We note that the latter is inconsistent with the broadband spectral behavior shown in Figure~\ref{fig:spectra}. This discrepancy may arise from interstellar scintillation, as their relatively short observation duration, covering only $\sim$1000 pulse periods, may not adequately average out the scintillation-induced flux density variations.

For PSR~J1901+0435, only four flux density measurements are available, restricting the fitting to a simple PL model with $\alpha_{\mathrm{s}}=-1.13\pm0.49$ between 1.4 and 8.6~GHz. However, its spectrum remains poorly constrained because the two published measurements near 1.4~GHz differ by approximately an order of magnitude \citep{Lorimer06, Lazarus15}. This pulsar has a DM of 920~pc~cm$^{-3}$ \citep{hww21}, and its pulse profile at 1.4~GHz is strongly broadened by interstellar scattering over nearly the entire rotation period \citep{Lorimer06}. This broadening may complicate baseline estimation and result in an underestimated flux density at this frequency. Using only our 2.25 and 8.60~GHz measurements yields a substantially steeper two-point spectral index of $\alpha_{\mathrm{s}}=-2.94\pm0.40$.

The remaining two of the 13 pulsars without published spectral indices in the ATNF Pulsar Catalogue, namely PSRs~J1320$-$3512 and J1826$-$1334, are best fitted by the TO model, both showing relatively high turnover frequencies of $\nu_{\mathrm{p}}=1000\pm590$ and $1147\pm128~$MHz, respectively, compared with a median peak frequency of $\sim$150~MHz for pulsars best fitted by the TO model. PSR~J1826$-$1334 was previously classified as a gigahertz-peaked spectrum (GPS) pulsar \citep{Kijak17}, and PSR~J1320$-$3512 may also belong to this class, although its spectrum is more sparsely sampled than that of PSR~J1826$-$1334, making this classification tentative.

\begin{figure}[htp!]
    \centering
    \includegraphics[width=0.5\linewidth]{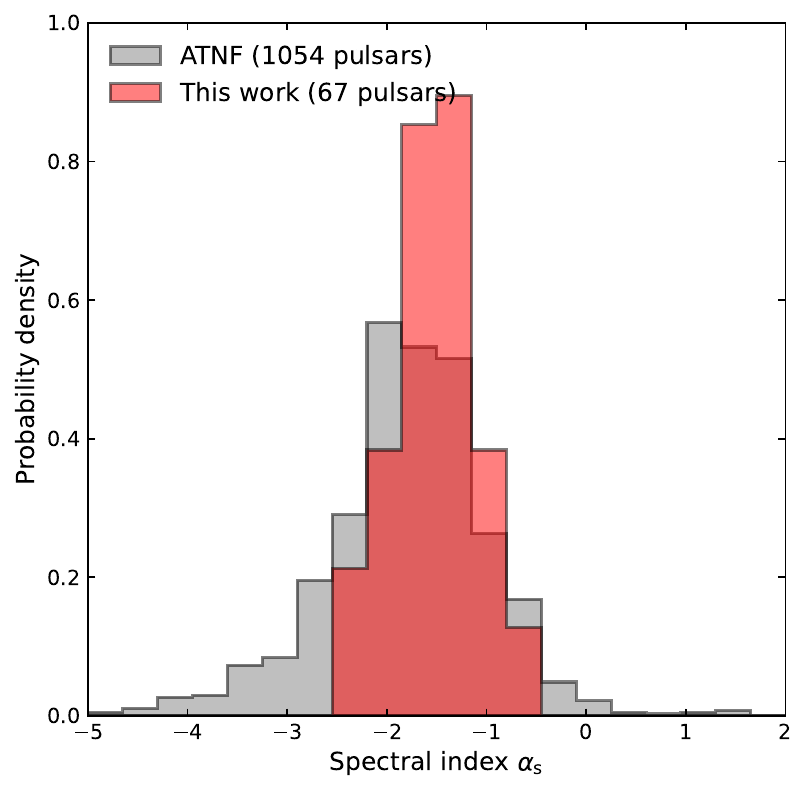}
    \caption{Distribution of spectral indices for pulsars best fitted by a simple PL model. The red histogram shows the distribution for the 67 pulsars in our sample, while the gray histogram shows that for the 1054 pulsars with listed spectral indices in the ATNF Pulsar Catalogue.}
    \label{fig:spectral_distribution}
\end{figure}

Figure~\ref{fig:spectral_distribution} shows the distribution of spectral indices for the 67 pulsars best described by a simple PL model. We obtain a weighted mean spectral index of $-1.51$ with a standard deviation of 0.40. This is flatter than both the mean value of $-1.82$ (standard deviation 0.84) obtained for the 1054 pulsars with spectral indices listed in the ATNF Pulsar Catalogue and those reported for different pulsar samples in previous studies (e.g., \citealt{Maron00, Jankowski18, pkj23}). We caution, however, that the relatively flat mean is likely affected by selection bias, as our effort to expand the sample of pulsars detected above 8~GHz would preferentially favor sources with flatter radio spectra. Nevertheless, none of the 67 pulsars in our simple-PL sample exhibits an inverted spectrum ($\alpha_{\mathrm{s}}>0$), in comparison with that of $\sim$1\% in the ATNF Pulsar Catalogue.

\begin{figure}[htp!]
    \centering
    \includegraphics[width=0.5\linewidth]{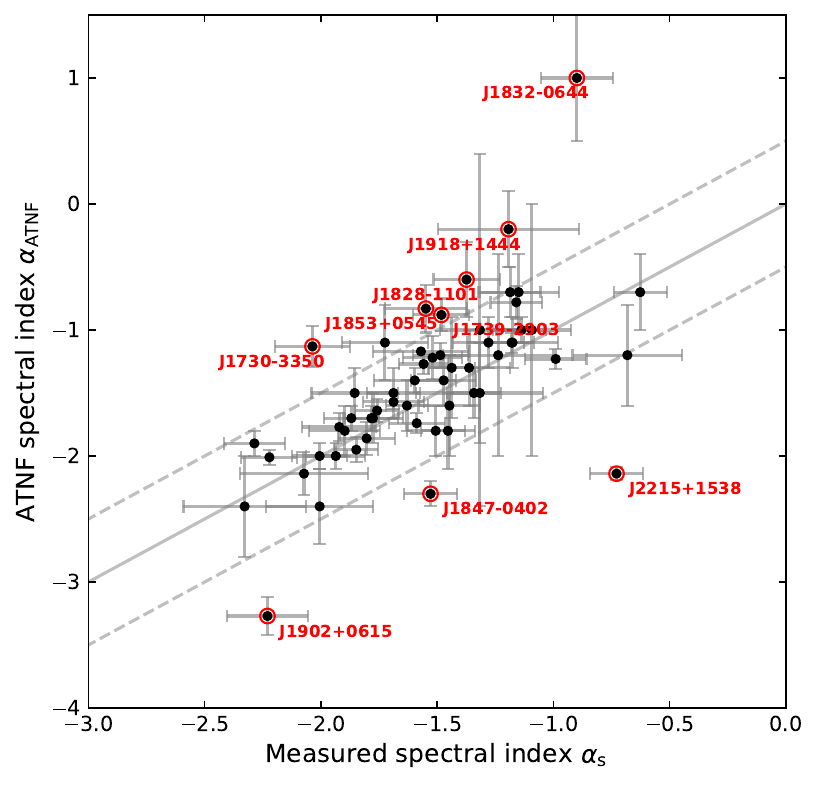}
    \caption{Comparison of spectral indices derived in this work ($\alpha_{\mathrm{s}}$) with those from the ATNF Pulsar Catalogue ($\alpha_{\mathrm{ATNF}}$) for pulsars best described by a simple PL model in our sample. The solid line indicates equality, and the dashed lines delimit the range where $|\alpha_{\mathrm{s}} - \alpha_{\mathrm{ATNF}}| \leq 0.5$. Red circles highlight the nine pulsars showing significant discrepancies, defined as satisfying both $|\alpha_{\mathrm{s}}-\alpha_{\mathrm{ATNF}}| > 0.5$ and a difference exceeding the $2\sigma$ level.}
    \label{fig:spectral_compare}
\end{figure}

Figure~\ref{fig:spectral_compare} provides a direct comparison between our measured spectral indices and those listed in the ATNF Pulsar Catalogue (denoted by $\alpha_{\mathrm{ATNF}}$). While most pulsars show good agreement between the two estimates, we find that nine sources satisfy both $|\alpha_{\mathrm{ATNF}} - \alpha_{\mathrm{s}}|>0.5$ and a discrepancy exceeding the 2$\sigma$ level. These discrepancies may be attributed to multiple reasons, such as differences in frequency coverage of flux density measurements and the influence of scintillation effects.

\subsection{Correlations of Scaled Pseudo-luminosities with Pulsar Parameters}

Following \citet{kjp24}, we used the scaled pseudo-luminosity $L_{\delta \rho, \nu} \equiv L_\nu (1/\delta)(\delta^2)=\delta L_\nu$, where $L_\nu = S_\nu d^2$ and $\delta= W_{10} / 360^\circ$, to investigate correlations with pulsar parameters. This scaling approximately accounts for the pulse duty cycle and the angular size of the radio emission beam, assuming that the radio emission beam is fully illuminated and that its solid angle scales with $\delta^2$.

The analysis was restricted to pulsars (including recycled pulsars) with measured $W_{10}$ at each observing frequency. At 2.25~GHz, we additionally excluded width measurements affected by scattering (see Section~\ref{sec:width}). The resulting samples contain 159 and 126 pulsars at 2.25 and 8.60~GHz, respectively. We adopted ATNF Pulsar Catalogue distances, using DM-based estimates from the YMW16 electron density model \citep{YMW16} when independent distance measurements were unavailable. As discussed in \citet{kjp24}, limited survey sensitivity would preferentially exclude intrinsically faint pulsars at larger distances, while the nearby population can be sampled more completely. In addition, detection at 8.60~GHz is the priority for pulsars in our sample, which potentially favors those with higher flux densities at this frequency and/or with flatter radio spectra.

\begin{figure}[htp!]
    \centering
    \includegraphics[width=0.8\linewidth]{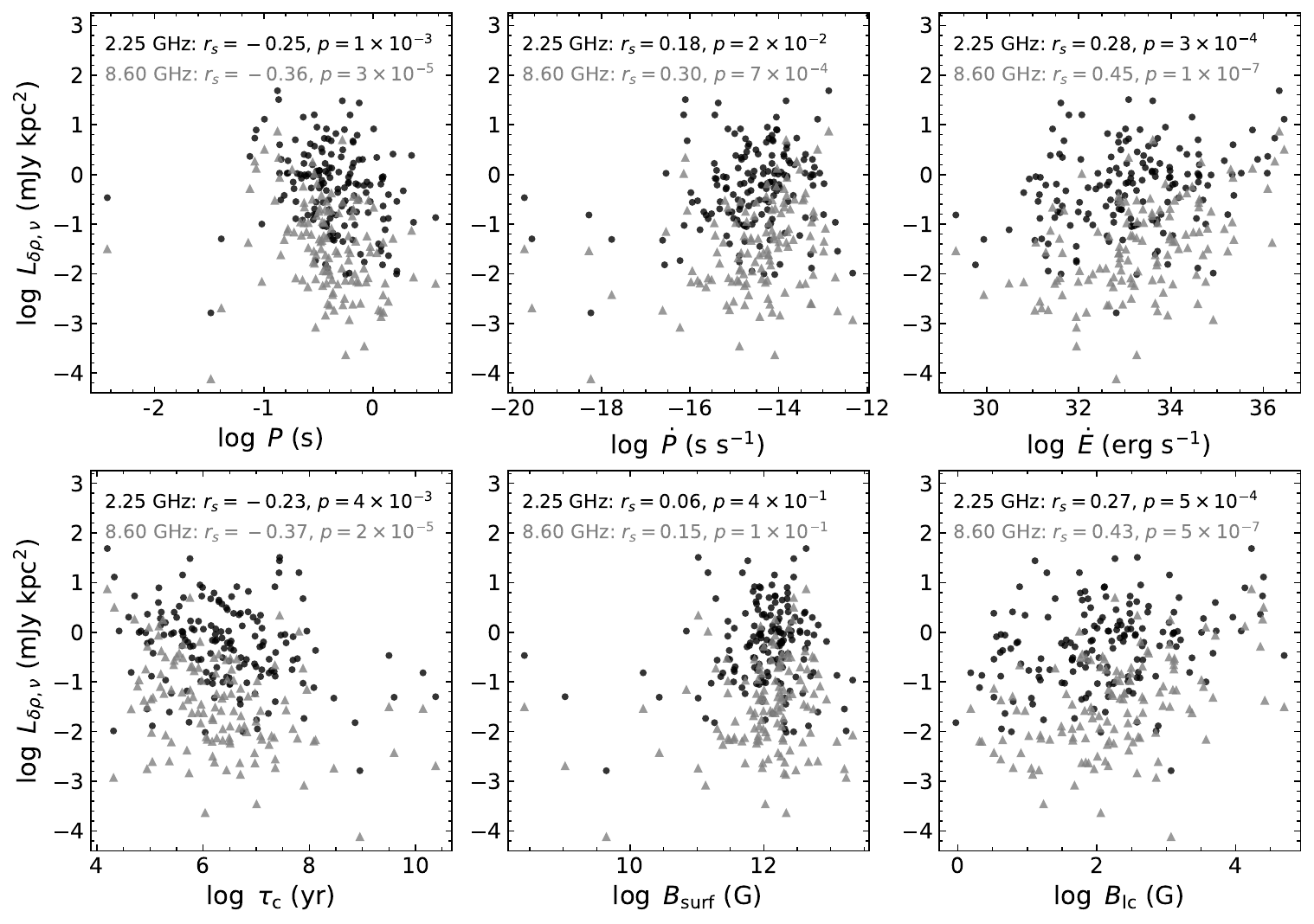}
    \caption{Scaled pseudo-luminosity at 2.25~GHz (black) and 8.60~GHz (gray) as functions of the spin period ($P$), period derivative ($\dot{P}$), spin-down luminosity ($\dot{E}$), characteristic age ($\tau_{\mathrm{c}}$), surface magnetic field strength ($B_{\mathrm{surf}}$), and light-cylinder magnetic field strength ($B_{\mathrm{lc}}$) for 159 pulsars at 2.25~GHz and 126 at 8.60~GHz. The Spearman rank correlation coefficient ($r_s$) and corresponding $p$-value are given in each panel.}
    \label{fig:lum_vs_params}
\end{figure}

Figure~\ref{fig:lum_vs_params} shows the scaled pseudo-luminosities ($L_{\delta\rho,2.25}$ and $L_{\delta\rho,8.60}$) as functions of pulsar parameters including the spin period ($P$), period derivative ($\dot{P}$), spin-down luminosity ($\dot{E}$), characteristic age ($\tau_{\mathrm{c}}$), surface magnetic field strength ($B_{\mathrm{surf}}$), and light-cylinder magnetic field strength ($B_{\mathrm{lc}}$), with Spearman coefficients $r_s$ and corresponding $p$-values in each panel. Among these parameters, $\dot{E}$ shows the strongest correlation at both observing frequencies, with $r_s=0.28$ ($p=3\times10^{-4}$) at 2.25~GHz and $r_s=0.45$ ($p=1\times10^{-7}$) at 8.60~GHz. This finding qualitatively holds for the common sample of 120 pulsars with scaled pseudo-luminosities available at both frequencies. Similar results have been reported previously (e.g., \citealt{pkj23}).

Following \citet{pkj23}, we performed OLS fits in logarithmic space, yielding $L_{\delta \rho, 2.25} \propto \dot{E}^{0.18\pm0.05}$ and $L_{\delta \rho, 8.60} \propto \dot{E}^{0.32\pm0.06}$. The fitted slope at 2.25~GHz is comparable to the value of $0.15\pm0.04$ reported by \citet{pkj23} from a sample of 1170 pulsars observed with MeerKAT at L-band ($\sim$1.3~GHz), while the 8.60~GHz fit yielded a steeper slope. Note that \citet{pkj23} adopted a constant scaling factor (see their paper and also \citealt{lorimer04} for more details) for the pseudo-luminosity across their sample, whereas our scaling factor $\delta$ can vary between pulsars, which would introduce additional dependence through the period--width relation (as discussed in \citealt{kjp24}; also see Section~\ref{sec:Period-width}) and may consequently affect correlations with $P$ and derived parameters, including $\dot{E}$.

Across the parameters considered, the absolute correlation coefficients are generally larger at 8.60~GHz than at 2.25~GHz. This trend may partly reflect previously reported correlations between spectral index and pulsar parameters (e.g., \citealt{Jankowski18, pkj23}). Frequency-dependent duty cycles (e.g., see Section~\ref{sec:width_evolution}) and the selection effects discussed above may also contribute. The observed difference therefore does not necessarily imply that the pseudo-luminosity depends more strongly on pulsar parameters at higher frequencies.

\section{Summary}
\label{sec:5}

We present simultaneous 2.25 and 8.60~GHz observations of 174 pulsars obtained with the TMRT. Updated timing ephemerides derived from the 2.25~GHz data enabled us to phase-align and co-add multi-epoch 8.60~GHz data to increase the effective integration time. As a result, all these pulsars were detected at both frequencies. We provide integrated pulse profiles and flux density measurements at both frequencies, as well as $W_{50}$ and $W_{10}$ for pulsars with sufficiently high-quality profiles. Multi-frequency profiles are also presented for the full sample by combining our new observations with archival profiles from the EPN database and the literature.

For non-recycled pulsars, OLS fits yield period--width relations of $W_{10}\propto P^{-0.26\pm0.07}$ at 2.25~GHz and $W_{10}\propto P^{-0.27\pm0.10}$ at 8.60~GHz, broadly consistent with previous measurements at other frequencies. Between the two frequencies, seven pulsars show clear width broadening at 8.60~GHz; eight exhibit fractional changes in $W_{10}$ exceeding 50\% in magnitude, with equal numbers in narrowing and broadening. For pulsars with published geometric parameters derived from RVM fits, the emission heights inferred using the geometric method are typically $\lesssim500$~km at both frequencies.

We measure the modulation indices of the multi-epoch flux density time series for 142 and 87 pulsars at 2.25 and 8.60~GHz, respectively. At both frequencies, the modulation index exhibits a non-monotonic dependence on DM, with the DM range of strongest modulation shifting from $\sim30~\mathrm{pc~cm^{-3}}$ at 2.25~GHz to $\sim80~\mathrm{pc~cm^{-3}}$ at 8.60~GHz.

We model the broadband radio spectra of 172 pulsars using the \textsc{pulsar\_spectra} package. While 67 pulsars have been classified as having simple PL spectra, deviations are found for the remaining sources. Spectral steepening at higher frequencies is observed for pulsars classified as having BPL spectra in our sample, with a median break frequency of approximately 1.0~GHz. The simple-PL sample has a weighted mean spectral index of $-1.51$ with a standard deviation of 0.40, and none of these pulsars exhibits an inverted spectrum. For nine PL pulsars, our fitted spectral indices differ from the values listed in the ATNF Pulsar Catalogue by more than $2\sigma$, with $|\alpha_{\mathrm{s}}-\alpha_{\mathrm{ATNF}}|>0.5$.

Among the pulsar parameters considered, $\dot{E}$ shows the strongest correlation with the scaled pseudo-luminosity at both frequencies, with $r_s=0.28$ at 2.25~GHz and $r_s=0.45$ at 8.60~GHz. The corresponding OLS fits yield $L_{\delta\rho,2.25}\propto\dot{E}^{0.18\pm0.05}$ and $L_{\delta\rho,8.60}\propto\dot{E}^{0.32\pm0.06}$. The absolute correlation coefficients are generally larger at 8.60~GHz than at 2.25~GHz.

\section*{acknowledgments}
This work is supported in part by the National Key R\&D Program of China (grant No. 2022YFA1603104), the National SKA Program of China (grant No. 2020SKA0120104), the National Natural Science Foundation of China (grant Nos. 12041301, U2031119), and the Natural Science Foundation of Shanghai (grant No. 20ZR1467600). This work is also supported by the Specialized Research Fund for State Key Laboratory of Radio Astronomy and Technology.

\section*{Data Availability}
The 2.25 and 8.60~GHz TMRT profiles presented in this work are available via the China-VO PaperData repository at \url{https://nadc.china-vo.org/res/r101875/}. Other data underlying this work will be shared on reasonable request to the corresponding author.





\restartappendixnumbering
\appendix
\section{Tables and Figures}
\label{sec: A}

Figure~\ref{fig:sband_profile} shows the integrated pulse profiles at 2.25~GHz for the 174 pulsars obtained with the TMRT. Table~\ref{table:flux_references} lists the references for literature flux density measurements used in the spectral fitting in Section~\ref{sec:spectral}.
\begin{figure}
    \centering
    \includegraphics[width=0.95\linewidth]{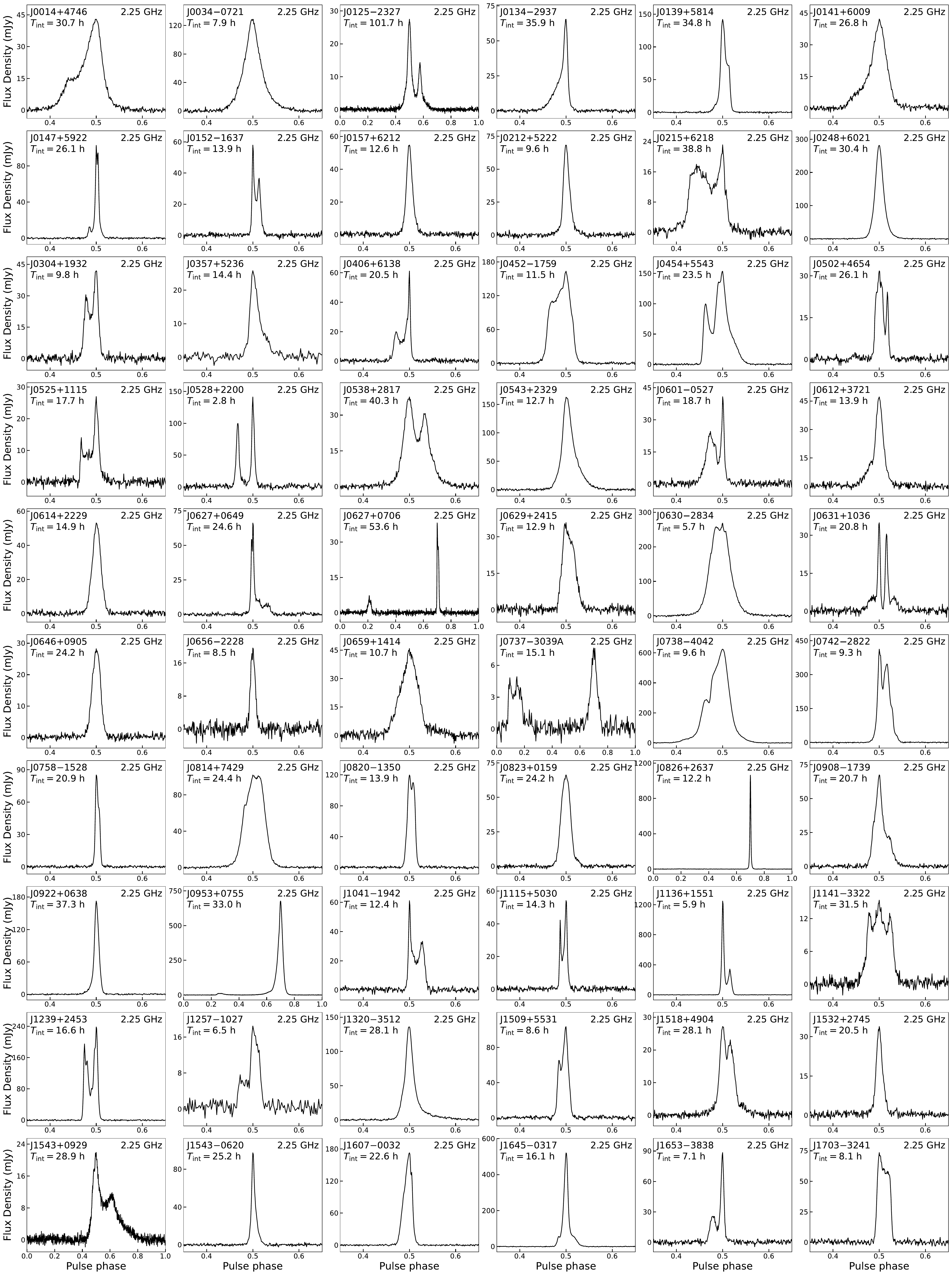}
    \caption{Integrated pulse profiles for 174 pulsars at 2.25~GHz. The peak of each profile is aligned at pulse phase 0.5. For profiles with an interpulse, the peak of the main pulse is instead aligned at phase 0.7. In some cases, profiles are downsampled by factors of 2 or 4 to improve the S/N.}
    \label{fig:sband_profile}
\end{figure}
\addtocounter{figure}{-1}
\begin{figure}
    \centering
    \includegraphics[width=0.95\linewidth]{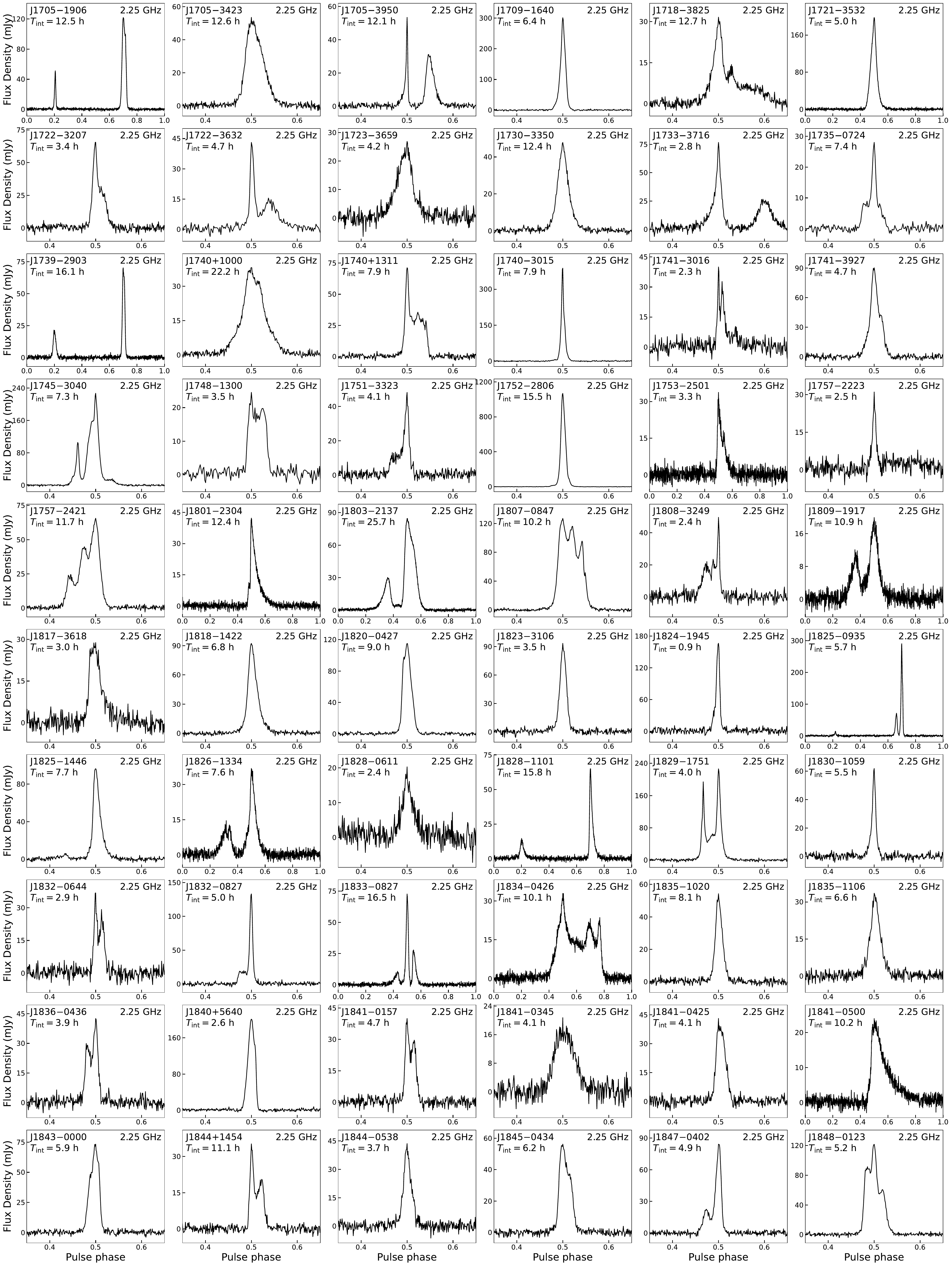}
    \caption{continued.}
\end{figure}
\addtocounter{figure}{-1}
\begin{figure}
    \centering
    \includegraphics[width=0.95\linewidth]{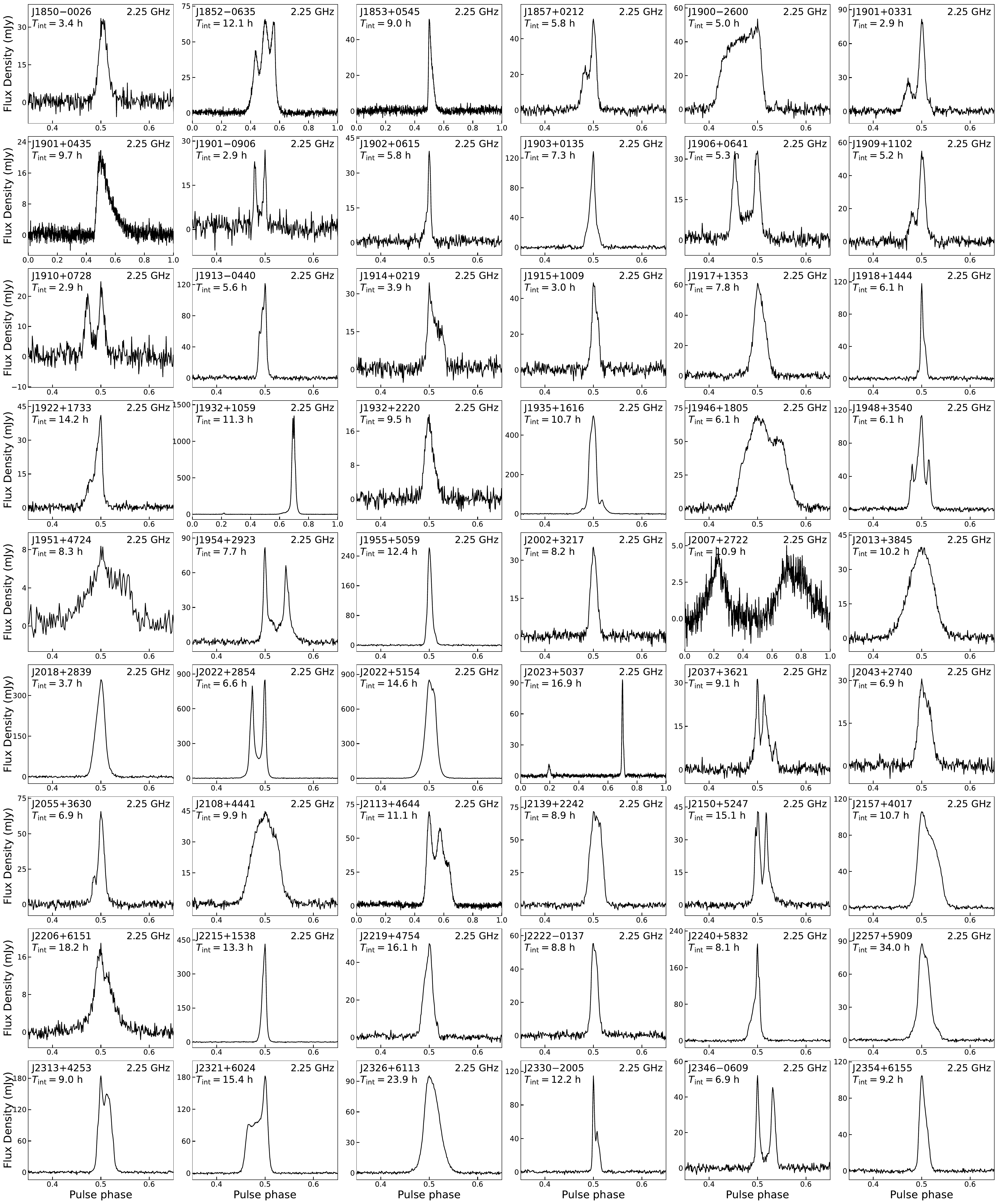}
    \caption{continued.}
\end{figure}

\clearpage
\startlongtable
\begin{deluxetable}{lcl}
\tablecaption{Literature flux density measurements used in our spectral fitting. Data that are not compiled in the \textsc{pulsar\_spectra} repository (v2.1.0; \citealt{Swainston22}) are marked with the symbol ``$^{\dagger}$''.}
\label{table:flux_references}

\tablehead{\multicolumn{1}{l}{Reference} & \colhead{$N_{\mathrm{psr}}$} & \multicolumn{1}{l}{Freq. range} \\
\colhead{} & \colhead{} & \colhead{(MHz)}}

\startdata
\citet{McLean73} & 14 & 408$-$408 \\
\citet{Bartel78} & 15 & 14800$-$22700 \\
\citet{Manchester78} & 52 & 408$-$408 \\
\citet{Izvekova81} & 49 & 39$-$102 \\
\citet{Dewey85} & 5 & 390$-$390 \\
\citet{Stokes85} & 3 & 390$-$390 \\
\citet{Slee86} & 30 & 80$-$160 \\
\citet{Johnston92} & 18 & 640$-$1520 \\
\citet{Malofeev93} & 14 & 61$-$102 \\
\citet{wjk93} & 2 & 33900$-$34800 \\
\citet{cn95} & 1 & 430$-$430 \\
\citet{lorimer95} & 115 & 408$-$1606 \\
\citet{Qiao95} & 6 & 660$-$1440 \\
\citet{sgg95} & 94 & 1315$-$10550 \\
\citet{Camilo96} & 6 & 430$-$430 \\
\citet{Kramer96}$^{\dagger}$ & 5 & 32000$-$33900 \\
\citet{Manchester96} & 5 & 436$-$436 \\
\citet{Ray96}$^{\dagger}$ & 1 & 430$-$430 \\
\citet{Zepka96} & 1 & 430$-$1400 \\
\citet{hx97b} & 24 & 1410$-$10450 \\
\citet{kjdw97} & 2 & 14600$-$43000 \\
\citet{Sayer97} & 2 & 370$-$800 \\
\citet{van_ommen97} & 32 & 800$-$955 \\
\citet{kkwj98} & 47 & 4850$-$4850 \\
\citet{kxl98} & 1 & 1410$-$1410 \\
\citet{llc98}$^{\dagger}$ & 1 & 606$-$1412 \\
\citet{Lyne98}$^{\dagger}$ & 2 & 436$-$436 \\
\citet{Shrauner98} & 13 & 81$-$81 \\
\citet{Han99} & 68 & 1435$-$1435 \\
\citet{Kramer99} & 1 & 2695$-$4850 \\
\citet{Stairs99} & 1 & 610$-$610 \\
\citet{wcl99} & 38 & 1418$-$1418 \\
\citet{Kouwenhoven00} & 25 & 325$-$325 \\
\citet{Malofeev00} & 72 & 102$-$102 \\
\citet{Crawford01} & 2 & 1350$-$2264 \\
\citet{Kuzmin01} & 1 & 102$-$102 \\
\citet{Manchester01} & 2 & 1374$-$1374 \\
\citet{McGary01} & 2 & 1452$-$1452 \\
\citet{McLaughlin02}$^{\dagger}$ & 1 & 430$-$1400 \\
\citet{Morris02} & 7 & 1374$-$1374 \\
\citet{Kramer03} & 3 & 1374$-$1374 \\
\citet{Esamdin04} & 1 & 327$-$327 \\
\citet{Hobbs04} & 52 & 1400$-$1400 \\
\citet{Lewandowski04} & 1 & 430$-$1400 \\
\citet{Karastergiou05} & 5 & 3100$-$3100 \\
\citet{Lorimer05} & 8 & 400$-$400 \\
\citet{Johnston06} & 11 & 8356$-$8356 \\
\citet{Lorimer06} & 2 & 1400$-$1400 \\
\citet{Kijak07} & 6 & 325$-$1060 \\
\citet{Lohmer08}$^{\dagger}$ & 7 & 32000$-$32000 \\
\citet{Deller09} & 2 & 1650$-$1650 \\
\citet{Keith09}$^{\dagger}$ & 1 & 1374$-$1374 \\
\citet{Bates11} & 6 & 6591$-$6591 \\
\citet{Keith11} & 3 & 17000$-$17000 \\
\citet{Kijak11} & 8 & 610$-$4850 \\
\citet{Theureau11}$^{\dagger}$ & 1 & 1355$-$1355 \\
\citet{Camilo12} & 1 & 2000$-$8900 \\
\citet{kkm12} & 1 & 8350$-$8350 \\
\citet{Allen2013} & 1 & 327$-$8900 \\
\citet{Barr13}$^{\dagger}$ & 2 & 1530$-$1530 \\
\citet{Boyles13} & 1 & 820$-$820 \\
\citet{Burgay13}$^{\dagger}$ & 3 & 1374$-$1374 \\
\citet{Maron13}$^{\dagger}$ & 8 & 8350$-$8350 \\
\citet{Zakharenko13} & 20 & 20$-$25 \\
\citet{Dembska14} & 10 & 610$-$8350 \\
\citet{Stovall14} & 2 & 350$-$350 \\
\citet{Dembska15} & 5 & 610$-$610 \\
\citet{Lazarus15} & 10 & 1375$-$1375 \\
\citet{Stovall15} & 27 & 35$-$79 \\
\citet{Basu16} & 1 & 325$-$1280 \\
\citet{bkk16} & 40 & 149$-$149 \\
\citet{Han16} & 18 & 1276$-$1460 \\
\citet{Kondratiev16} & 1 & 149$-$149 \\
\citet{Mikhailov16} & 1 & 146$-$146 \\
\citet{Xue17} & 22 & 185$-$185 \\
\citet{Zhao17} & 21 & 8600$-$8600 \\
\citet{Basu18} & 2 & 325$-$1280 \\
\citet{Brinkman18} & 1 & 327$-$1400 \\
\citet{Jankowski18} & 73 & 728$-$3100 \\
\citet{jk17} & 100 & 1360$-$1360 \\
\citet{Rozko18} & 2 & 325$-$5900 \\
\citet{Jankowski19} & 56 & 843$-$843 \\
\citet{Sanidas19} & 58 & 135$-$135 \\
\citet{Zhao19} & 54 & 4820$-$5124 \\
\citet{Bilous20} & 22 & 53$-$59 \\
\citet{Bondonneau20} & 35 & 53$-$65 \\
\citet{Curylo20} & 1 & 150$-$150 \\
\citet{McEwen20} & 99 & 350$-$350 \\
\citet{Johnston21} & 13 & 1369$-$1369 \\
\citet{Kravtsov22} & 2 & 24$-$24 \\
\citet{Lee22} & 13 & 70$-$352 \\
\citet{Spiewak22} & 2 & 1284$-$1284 \\
\citet{bsm+23} & 26 & 154$-$154 \\
\citet{Gitika23} & 2 & 944$-$1625 \\
\citet{Janagal23}$^{\dagger}$ & 1 & 185$-$725 \\
\citet{Deneva24} & 17 & 327$-$327 \\
\citet{Keith24} & 102 & 1283$-$1283 \\
\citet{kts25} & 45 & 35$-$79 \\
\citet{lbm25} & 3 & 154$-$154 \\
\enddata
\end{deluxetable}

\section{Qualitative descriptions of multi-frequency profiles}
\label{sec:profile_description}

We provide qualitative descriptions of the multi-frequency pulse profiles of 130 pulsars: 125 detected for the first time at frequencies above 8~GHz, and five (PSRs~J0139+5814, J0528+2200, J1518+4904, J1607$-$0032, and J2157+4017) that had previously been detected above 8~GHz but lacked published integrated profiles \citep{sgg95, Maron13, Lewandowski13}.

\textbf{PSR~J0014+4746 (B0011+47):} Following \citet{phs15}, the single prominent component at 129~MHz aligns with the trailing component at 610~MHz, which remains dominant across all observed frequencies. A distinct leading component is resolved between 610~MHz and 2.25~GHz, but it gradually weakens and merges into the trailing component at higher frequencies. The profile at 8.60~GHz closely resembles that at 4.75~GHz.

\textbf{PSR~J0125$-$2327:} This fully recycled pulsar exhibits a relatively complex profile at 1.284~GHz, with the leading and trailing components each exhibiting a shoulder-like structure on its trailing edge. The leading component remains dominant from 154~MHz to 8.60~GHz.

\textbf{PSR~J0134$-$2937:} The profile consists of at least two blended components. At 435~MHz, the leading component dominates, but it gradually weakens at higher frequencies and evolves into a slowly rising, tail-like feature on the leading side of the profile. Above 661~MHz, the trailing component becomes the only prominent feature.

\textbf{PSR~J0139+5814 (B0136+57):} The profile evolves only modestly with frequency, except for a pronounced scattering tail seen at 143~MHz. It appears to consist of two blended components, with the leading component remaining dominant up to 8.60~GHz.

\textbf{PSR~J0141+6009 (B0138+59):} The profile comprises a weak precursor resolved below 149~MHz and a main pulse feature consisting of several blended components. A shoulder-like component appears on the trailing edge of the main pulse at 4.85~GHz and becomes partially resolved at 8.60~GHz.

\textbf{PSR~J0152$-$1637 (B0149$-$16):} This double-peaked pulsar is dominated by the leading component across all frequencies. While the amplitude ratio of the two components changes little between 408~MHz and 8.60~GHz, their separation decreases considerably toward higher frequencies. The bridge emission weakens steadily, resulting in two more clearly resolved components at 8.60~GHz.

\textbf{PSR~J0157+6212 (B0154+61):} The profile is nearly Gaussian and exhibits little evolution between 103~MHz and 8.60~GHz.

\textbf{PSR~J0212+5222:} Between 2.25 and 8.60~GHz, the profile remains Gaussian-like. At 149~MHz, however, it is broader and may consist of two partially resolved components of comparable strength.

\textbf{PSR~J0215+6218:} The double-peaked profile is dominated by the trailing component at all frequencies. The broader leading component likely consists of two blended features, with its leading edge becoming more pronounced at higher frequencies.

\textbf{PSR~J0248+6021:} As reported by \citet{Theureau11}, the profile is strongly broadened by scattering at 1.4~GHz. At higher frequencies, it becomes smooth and approximately Gaussian, with little evolution between 2.25 and 8.60~GHz apart from a slightly steeper trailing edge at 8.60~GHz.

\textbf{PSR~J0304+1932 (B0301+19):} This pulsar shows a double-peaked profile below 4.85~GHz, with the component separation decreasing toward higher frequencies. Unlike other typical double-peaked pulsars in our sample (e.g., PSRs~J0528+2200 and J1136+1551), its bridge emission strengthens with increasing frequency and evolves into a distinct, dominant component at 8.60~GHz.

\textbf{PSR~J0357+5236 (B0353+52):} The profile consists of a single component with a sharp leading edge and a more gradual trailing edge. Little profile evolution is observed between 610~MHz and 8.60~GHz.

\textbf{PSR~J0406+6138 (B0402+61):} The profile contains at least four components and exhibits notable frequency evolution. The leading components dominate between 168 and 610~MHz, whereas the trailing components dominate from 925~MHz to 8.60~GHz. At 8.60~GHz, three distinct components are resolved.

\textbf{PSR~J0452$-$1759 (B0450$-$18):} This pulsar shows a complex profile with at least five components and strong frequency evolution. Below 1.369~GHz, three peaks are observed, with the dominant component shifting from the leading to the central and then to the trailing peak as frequency increases. Two additional components are suggested by the structure on the trailing edge of the 2.25~GHz profile and become clearly resolved at 4.85 and 8.60~GHz.

\textbf{PSR~J0502+4654 (B0458+46):} At low frequencies, the profile is heavily scattered \citep{bkk16}, with no discernible feature at 408~MHz. Between 925~MHz and 2.25~GHz, the profile is double-peaked, with the leading peak consisting of multiple blended components. At 4.85 and 8.60~GHz, three distinct peaks are visible, with the central component being the strongest.

\textbf{PSR~J0525+1115 (B0523+11):} This pulsar exhibits a double-peaked profile with moderate frequency evolution. The leading component dominates below 326~MHz, while the trailing component becomes dominant above 610~MHz. Despite the relatively low S/N at 8.60~GHz, the profile appears similar to that at 4.555~GHz.

\textbf{PSR~J0528+2200 (B0525+21):} This pulsar has a canonical double-peaked profile, with two peaks connected by weak bridge emission. Both the component separation and amplitude ratio vary with frequency, most noticeably below $\sim$1~GHz. The leading component dominates below 326~MHz, whereas the trailing component is stronger at higher frequencies.

\begin{figure}
    \centering
    \includegraphics[width=\linewidth]{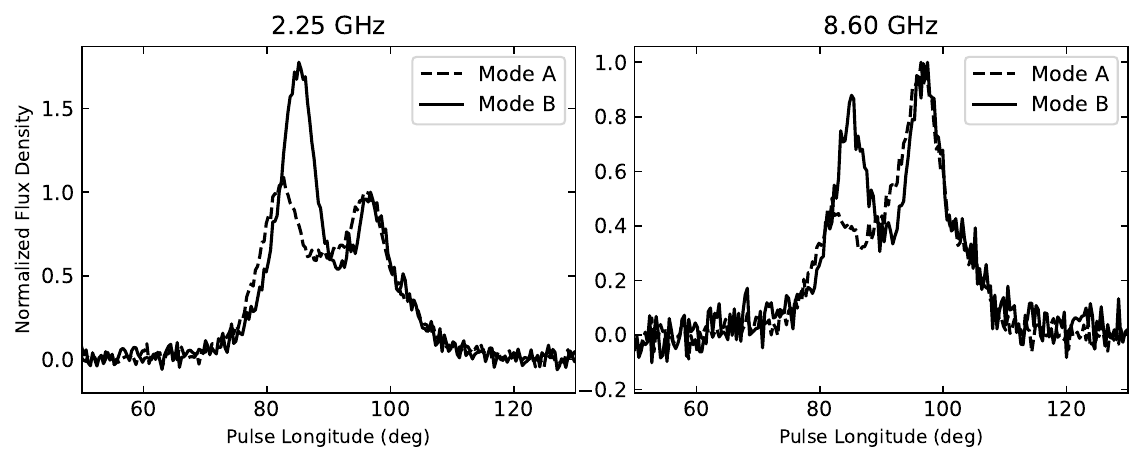}
    \caption{Integrated pulse profiles of PSR~J0538+2817 observed at 2.25 and 8.60~GHz with the TMRT. Each profile is normalized to the peak intensity of its trailing component. Modes A and B are shown by the dashed and solid lines, respectively.}
    \label{fig:J0538+2817_mode}
\end{figure}

\textbf{PSR~J0538+2817:} This pulsar switches between two quasi-stable emission states, referred to as modes A and B \citep{acj96, Zhao19}. Because the integrated profiles in Figures~\ref{fig:xband_profile} and \ref{fig:multifreq_profile} were formed by combining multi-epoch observations that include both modes, we present separate profiles for each mode at 2.25 and 8.60~GHz in Figure~\ref{fig:J0538+2817_mode}. At 2.25 and 8.60~GHz, the mode-B profiles exhibit a weaker trailing component relative to the leading component and a larger component separation than the mode-A profiles. In both modes, the leading component dominates at 2.25~GHz, whereas the trailing component dominates at 8.60~GHz.

\textbf{PSR~J0601$-$0527 (B0559$-$05):} The profile shows moderate frequency evolution. The leading feature, composed of two blended components, dominates below 925~MHz but weakens at higher frequencies, allowing the sharp trailing components to dominate between 1.369 and 8.60~GHz.

\textbf{PSR~J0612+3721 (B0609+37):} A slowly rising leading edge is prominent at low frequencies and gradually fades with increasing frequency. The dominant feature appears to consist of two overlapping components.

\textbf{PSR~J0614+2229 (B0611+22):} While the profile exhibits a clear scattering tail at 149~MHz, it becomes approximately Gaussian and shows little evolution between 326~MHz and 8.60~GHz.

\textbf{PSR~J0627+0649:} This pulsar exhibits a complex profile with four components and clear frequency evolution. The dominant feature at 326~MHz is resolved into two peaks at 1.52, 2.25, and 4.555~GHz; these merge again at 8.60~GHz. The two trailing components weaken steadily and become faint at 8.60~GHz.

\textbf{PSR~J0627+0706:} Both the main pulse and interpulse consist of two blended components. In the main pulse, the leading component dominates at all frequencies, while the trailing component strengthens toward higher frequencies and reaches an intensity comparable to that of the leading component at 8.60~GHz. The interpulse weakens monotonically with increasing frequency.

\textbf{PSR~J0629+2415 (B0626+24):} The profile undergoes pronounced frequency evolution, changing from a relatively simple shape below 2.25~GHz to a clearly double-peaked structure at 4.555 and 8.60~GHz.

\textbf{PSR~J0631+1036:} The profile is relatively symmetric and comprises four distinct components, with the central pair being more prominent. The leading component of the central pair dominates across all observed frequencies and appears to have the flattest spectrum.

\textbf{PSR~J0646+0905:} This pulsar has a simple profile and shows little evolution between 1.284 and 8.60~GHz.

\textbf{PSR~J0656$-$2228:} The profile seems to comprise two blended components that become partially resolved above 2.25~GHz.

\textbf{PSR~J0737$-$3039A:} As part of the double-pulsar system J0737$-$3039A/B \citep{bdp03, lbk04}, this mildly recycled pulsar exhibits pronounced frequency-dependent profile evolution. Both the main pulse and interpulse consist of multiple blended components. Using the profile alignment adopted by \citet{lbm25}, the main pulse dominates at 1.284 and 2.25~GHz but becomes much weaker at 154~MHz. In contrast, the leading edge of the interpulse strengthens with frequency and emerges as a sharp, dominant feature at 8.60~GHz, despite the relatively low S/N of the observation.

\textbf{PSR~J0758$-$1528 (B0756$-$15):} The pulse profile appears to comprise two blended components, with the leading component dominating across all observed frequencies.

\textbf{PSR~J0820$-$1350 (B0818$-$13):} As the observing frequency increases, the profile evolves from a relatively simple morphology at 149~MHz to a clearly double-peaked structure at 8.60~GHz.

\textbf{PSR~J0823+0159 (B0820+02):} Two resolved components are visible at 135.3~MHz but merge by 408~MHz. From 408~MHz to 8.60~GHz, the profile maintains a simple morphology with little evolution.

\textbf{PSR~J0908$-$1739 (B0906$-$17):} Pronounced frequency evolution is observed, particularly above 2.25~GHz. Below 4.85~GHz, the profile is dominated by a strong central component that likely has the steepest spectrum, while the leading and trailing components become progressively stronger at higher frequencies. At 8.60~GHz, the leading component reaches an amplitude comparable to that of the central component.

\textbf{PSR~J1041$-$1942 (B1039$-$19):} The profile likely consists of three components. At 400~MHz, the trailing component dominates, whereas above 925~MHz the sharp leading component becomes the most prominent feature.

\textbf{PSR~J1115+5030 (B1112+50):} The profile exhibits clear frequency evolution. Below 408~MHz, it has an asymmetric single-peaked shape. A new component emerges on the leading edge at 925~MHz and grows with frequency, reaching nearly the same amplitude as the trailing component at 8.60~GHz.

\textbf{PSR~J1141$-$3322:} The profile consists of three components and undergoes evident frequency evolution. The central component, which dominates at 408~MHz, steadily weakens with increasing frequency and becomes indiscernible at 8.60~GHz. In contrast, the outrider components strengthen toward higher frequencies, resulting in a clearly double-peaked profile at 8.60~GHz with a dominant leading component.

\textbf{PSR~J1257$-$1027 (B1254$-$10):} Moderate frequency evolution is observed. Below 1.284~GHz, the profile shows a double-peaked structure dominated by the trailing component. At 2.25~GHz, an unresolved component appears at the trailing edge, strengthens with frequency, and becomes the dominant feature at 8.60~GHz.

\textbf{PSR~J1320$-$3512:} This pulsar exhibits notable profile evolution. At 8.60~GHz, a blended component trailing the dominant feature at 1.284 and 2.25~GHz becomes partially resolved. In addition, a new component emerges approximately $30^{\circ}$ behind the leading component and is connected to it by weak bridge emission. This component is also hinted at in the 4.82~GHz profile.

\textbf{PSR~J1518+4904:} The profile shows a tail-like feature, which weakens at intermediate frequencies but reappears at 8.60~GHz. The trailing component, which weakens between 370 and 575~MHz, becomes resolved above 1.41~GHz, subsequently strengthens toward higher frequencies and dominates at 8.60~GHz.

\textbf{PSR~J1532+2745 (B1530+27):} Below 326~MHz, two distinct components are observed, with the leading one dominant. With increasing frequency, the trailing component weakens and merges into the leading component, resulting in a simple, Gaussian-like profile above 2.25~GHz.

\textbf{PSR~J1543+0929 (B1541+09):} Clear profile evolution is observed between 65~MHz and 8.60~GHz. At frequencies below 800~MHz, the profile is dominated by a central component, while the outrider components strengthen at higher frequencies. Above 1.418~GHz, the leading feature, which comprises two overlapping components, becomes dominant and remains the only prominent feature at 8.60~GHz. An exponential tail-like feature is visible at 2.25~GHz but diminishes toward higher frequencies.

\textbf{PSR~J1543$-$0620 (B1540$-$06):} This pulsar has a relatively simple profile. Below 2.25~GHz, the trailing edge is shallower than the leading edge; at 8.60~GHz, the opposite is observed.

\textbf{PSR~J1607$-$0032 (B1604$-$00):} At very low frequencies, the profile exhibits two distinct peaks, with the leading component dominant below $\sim$80~MHz (e.g., \citealt{kts25}). Between 102.8 and 410~MHz, the trailing component becomes the most prominent feature. Above 925~MHz, the profile appears asymmetric with few discernible features. Our 8.60~GHz profile closely resembles that at 4.82~GHz, with a possible additional component emerging on the leading edge.

\textbf{PSR~J1653$-$3838 (B1650$-$38):} The profile is double-peaked and dominated by a sharp trailing component, with little evolution between 1.369 and 8.60~GHz.

\textbf{PSR~J1703$-$3241 (B1700$-$32):} Despite the low S/N of the 8.60~GHz detection, the profile appears to retain a flat-topped shape from 410~MHz to 8.60~GHz.

\textbf{PSR~J1705$-$3423:} At 436~MHz, the profile exhibits a pronounced scattering tail. Between 1.369 and 8.60~GHz, however, it retains a relatively simple shape with minimal frequency evolution.

\textbf{PSR~J1705$-$3950:} The profile comprises two distinct components. The trailing component, which is broader and appears to have a steeper spectrum, dominates at 1.369~GHz but weakens at higher frequencies, allowing the sharp leading component to become dominant above 2.25~GHz.

\textbf{PSR~J1718$-$3825:} At 1.369 and 2.25~GHz, the profile shows three peaks with the leading one dominant. At 8.60~GHz, the leading component remains strongest, while a shoulder appears on its trailing side and the central and trailing components evolve into a tail-like feature.

\textbf{PSR~J1722$-$3207 (B1718$-$32):} The profile consists of two overlapping components, with the leading component dominating between 410~MHz and 8.60~GHz. The trailing component progressively weakens and is barely detectable at 8.60~GHz.

\textbf{PSR~J1722$-$3632 (B1718$-$36):} The double-peaked profile of this pulsar is dominated by a narrow leading component between 1.36 and 8.60~GHz, while the trailing component steadily weakens toward higher frequencies.

\textbf{PSR~J1723$-$3659:} Despite the low S/N at 8.60~GHz, the profile remains relatively simple and shows little evolution between 1.369 and 8.60~GHz.

\textbf{PSR~J1733$-$3716 (B1730$-$37):} The profile resembles that of PSR~J1705$-$3950 but is broader and exhibits shallower frequency evolution. The sharp leading component dominates between 1.369 and 8.60~GHz.

\textbf{PSR~J1735$-$0724 (B1732$-$07):} This pulsar is weak at 8.60~GHz, resulting in a low-S/N profile. Below 2.25~GHz, the profile likely consists of three components, with the central component dominant.

\textbf{PSR~J1739$-$2903 (B1736$-$29):} Both the main pulse and interpulse display relatively simple morphologies. The interpulse gradually weakens with increasing frequency between 658~MHz and 8.60~GHz.

\textbf{PSR~J1740+1311 (B1737+13):} The profile consists of at least five components and retains an asymmetric shape dominated by the leading component, with little evolution between 1.418 and 8.60~GHz. At lower frequencies, however, pronounced evolution is observed, as the most prominent component at 129 and 326~MHz rapidly weakens with increasing frequency and becomes fainter than the leading component by 610~MHz.

\textbf{PSR~J1741$-$3016:} The profile is asymmetric and triple-peaked. The trailing component is the weakest and is not detected at 8.60~GHz at the available S/N. The central component dominates at 1.369~GHz, whereas the leading component becomes the strongest above 2.25~GHz.

\textbf{PSR~J1741$-$3927 (B1737$-$39):} The profile appears to consist of three components. The central component dominates at all frequencies, while the two outer components strengthen toward higher frequencies and become resolved at 8.60~GHz.

\textbf{PSR~J1748$-$1300 (B1745$-$12):} This pulsar exhibits moderate profile evolution with frequency. At 925~MHz and 1.284~GHz, the profile shows three peaks and is dominated by the leading component. Above 4.85~GHz, it evolves into a clear double-peaked structure, with the trailing component becoming the most prominent feature.

\textbf{PSR~J1751$-$3323:} Between 1.369 and 8.60~GHz, the profile is dominated by the trailing component, while the broader leading component observed at low frequencies evolves into a distinct, sharp feature at 8.60~GHz.

\textbf{PSR~J1753$-$2501 (B1750$-$24):} Although scattering broadening remains evident at 2.25~GHz, two distinct peaks are visible above this frequency, with the leading component dominating the profile.

\textbf{PSR~J1757$-$2223:} The profile consists of a sharp, prominent leading component followed by a weak, broader trailing component and exhibits little evolution between 1.369 and 8.60~GHz.

\textbf{PSR~J1757$-$2421 (B1754$-$24):} While the 408~MHz profile is likely affected by scattering, a triple-peaked structure is evident above 1.369~GHz. The trailing component dominates at 1.369 and 2.25~GHz, whereas the leading component rapidly strengthens with increasing frequency and becomes dominant at 8.60~GHz.

\textbf{PSR~J1801$-$2304 (B1758$-$23):} Strong scattering broadening is present at 1.284 and 2.25~GHz. At 8.60~GHz, two narrow components are resolved, with the trailing one being the strongest. The leading component, also discernible at 2.25 and 4.85~GHz, gradually weakens toward higher frequencies.

\textbf{PSR~J1808$-$3249:} The profile appears to consist of three components and shows little evolution between 1.369 and 8.60~GHz, with the sharp trailing component remaining the most prominent feature.

\textbf{PSR~J1809$-$1917:} This pulsar exhibits two Gaussian-like components, with the trailing one dominating the profile between 1.369 and 8.60~GHz. Although the amplitude ratio of the two components remains nearly constant with frequency, their separation steadily decreases, leaving them only marginally resolved at 8.60~GHz.

\textbf{PSR~J1817$-$3618 (B1813$-$36):} The profile is asymmetric, with a tail-like feature visible between 925~MHz and 2.25~GHz. With increasing frequency, the leading edge strengthens, reaching an amplitude comparable to that of the central component at 2.25~GHz and evolving into a distinct component that dominates the profile at 8.60~GHz.

\textbf{PSR~J1818$-$1422 (B1815$-$14):} An evident scattering tail is present at 1.369~GHz, while the profile becomes simpler and more symmetric at 2.25~GHz. A new component emerges from the trailing edge at 4.85~GHz and nearly reaches the amplitude of the main peak at 8.60~GHz.

\textbf{PSR~J1820$-$0427 (B1818$-$04):} Below 925~MHz, the profile is relatively simple. Above 1.369~GHz, the leading edge strengthens with increasing frequency and evolves into a distinct component that dominates the profile at 4.85 and 8.60~GHz.

\textbf{PSR~J1823$-$3106 (B1820$-$31):} The profile remains simple and shows little frequency evolution between 410~MHz and 8.60~GHz.

\textbf{PSR~J1824$-$1945 (B1821$-$19):} At 610~MHz, the profile is clearly broadened by scattering; at 925~MHz, it is simple and approximately Gaussian. At higher frequencies, a new component emerges from the leading edge and strengthens.

\textbf{PSR~J1825$-$1446 (B1822$-$14):} The profile consists of two well-separated components between 1.369 and 8.60~GHz. The leading component is much weaker than the trailing one, and their amplitude ratio shows little variation with frequency.

\textbf{PSR~J1826$-$1334 (B1823$-$13):} The wide profile of this pulsar exhibits two distinct features, with the trailing one dominating at all frequencies. The leading feature seems to consist of two components, which are resolved at 1.369 and 2.25~GHz but merge into a single peak above 4.85~GHz.

\textbf{PSR~J1828$-$0611:} This pulsar is detected with low S/N at 8.60~GHz, and its profile shows few discernible features between 1.369 and 8.60~GHz.

\textbf{PSR~J1828$-$1101:} Both the main pulse and interpulse lack discernible components at 1.369 and 2.25~GHz because of scattering. The interpulse weakens with increasing frequency. At 8.60~GHz, the main pulse has a symmetric, triple-peaked shape, consisting of an extremely narrow central component that is flanked by two weak outer components separated from it by $\sim19^{\circ}$.

\textbf{PSR~J1830$-$1059 (B1828$-$11):} This pulsar has been reported to show quasi-periodic variations in pulse width ($W_{10}$) correlated with its spin-down rate \citep{lhk10}. Nevertheless, its profile remains single-peaked and exhibits little evolution between 1.369 and 8.60~GHz.

\textbf{PSR~J1832$-$0644:} The flat-topped profile at 1.284~GHz evolves into a double-peaked morphology at 2.25 and 8.60~GHz, with the leading component dominating.

\textbf{PSR~J1832$-$0827 (B1829$-$08):} The trailing component dominates at all frequencies, while the slowly rising leading edge seen at 910~MHz evolves with increasing frequency and becomes a resolved component at 8.60~GHz.

\textbf{PSR~J1833$-$0827 (B1830$-$08):} The profile comprises three components and undergoes pronounced frequency evolution. At 925~MHz, only the central component is discernible and is strongly affected by scattering. Above 1.369~GHz, all three components are well resolved. While the central component dominates at 1.369 and 2.25~GHz, the outer components strengthen rapidly with increasing frequency, with the trailing component becoming dominant at 8.60~GHz.

\textbf{PSR~J1834$-$0426 (B1831$-$04):} Following \citet{phs15}, the single prominent component at 149~MHz aligns with the dominant central component at 410~MHz. This component weakens with increasing frequency and becomes indiscernible above 2.25~GHz. Between 606~MHz and 2.25~GHz, the profile is dominated by the leading component, while an additional component emerges from the leading edge at 4.85~GHz and likely becomes the strongest feature at 8.60~GHz.

\textbf{PSR~J1835$-$1106:} Apart from the 408~MHz profile, which is affected by scattering broadening, the profile is simple and symmetric, showing no evident evolution between 1.369 and 8.60~GHz.

\textbf{PSR~J1836$-$0436 (B1834$-$04):} Although the 925~MHz profile may exhibit three peaks, a clear double-peaked morphology is observed above 1.369~GHz. The trailing component dominates below 2.25~GHz, whereas the leading component becomes dominant at 8.60~GHz.

\textbf{PSR~J1840+5640 (B1839+56):} Below $\sim$100~MHz, the profile is relatively simple, showing only a single prominent feature \citep{kts25}. Above 610~MHz, it appears to consist of two unresolved components, with the trailing one becoming indiscernible above 4.85~GHz. In contrast, the 168~MHz profile is markedly different, showing five components with a narrow, dominant central component.

\textbf{PSR~J1841$-$0157:} At 1.25~GHz, the profile consists of two overlapping components and is clearly broadened by scattering. The trailing component weakens with increasing frequency, becoming resolved at 2.25~GHz but difficult to discern again at 8.60~GHz.

\textbf{PSR~J1841$-$0345:} Owing to the absence of distinct features, the profile alignment for this pulsar is somewhat arbitrary. The 1.284~GHz profile, likely composed of two unresolved components, appears more asymmetric than those observed at 2.25 and 8.60~GHz.

\textbf{PSR~J1841$-$0425 (B1838$-$04):} The profile becomes increasingly asymmetric with frequency, evolving from a simple Gaussian shape at 1.369~GHz to three marginally detected peaks at 8.60~GHz. At the highest frequency, the leading component is the strongest, although the 8.60~GHz profile has relatively low S/N.

\textbf{PSR~J1843$-$0000:} The profile consists of three components, with the central one dominating at all frequencies. The outer components, resolved at 1.25~GHz, merge into the central component at higher frequencies, leaving few discernible features at 8.60~GHz.

\textbf{PSR~J1844+1454 (B1842+14):} The leading component that dominates the profile above 1.418~GHz does not appear to correspond to the strongest feature below 326~MHz; instead, it seems to emerge from the leading edge of the profile as frequency increases. The trailing component steadily weakens at higher frequencies.

\textbf{PSR~J1844$-$0538 (B1841$-$05):} Above 1.369~GHz, the profile appears single-peaked and shows modest evolution. At 8.60~GHz, however, the apparently single-peaked profile may comprise a strong central component blended with two weaker outer components.

\textbf{PSR~J1845$-$0434 (B1842$-$04):} The profile consists of two blended components, with the leading one dominating between 1.369 and 8.60~GHz. The trailing component weakens with increasing frequency and becomes nearly indiscernible at 8.60~GHz.

\textbf{PSR~J1847$-$0402 (B1844$-$04):} The trailing component dominates the profile at all frequencies and shows two distinct peaks at 1.369~GHz, which merge into a single peak above 2.25~GHz. Meanwhile, the leading component progressively weakens and becomes barely detectable at 8.60~GHz, leaving the trailing component as the only prominent feature.

\textbf{PSR~J1850$-$0026:} Scattering produces a pronounced tail at 1.25~GHz. By contrast, the profiles at 2.25 and 8.60~GHz are relatively simple, although both have low S/N.

\textbf{PSR~J1853+0545:} The pronounced tail seen at 1.25~GHz is attributable to scattering and rapidly diminishes with increasing frequency. A shallow tail-like feature, however, persists on the trailing edge at 4.92 and 8.60~GHz, suggesting an intrinsic emission component.

\textbf{PSR~J1857+0212 (B1855+02):} This double-peaked pulsar shows unusual frequency evolution, with the peak separation increasing steadily from 1.25 to 8.60~GHz. The trailing component dominates across this frequency range, while the leading component weakens between 1.25 and 2.25~GHz before strengthening again at higher frequencies.

\textbf{PSR~J1900$-$2600 (B1857$-$26):} The profile consists of at least five components. Below 410~MHz, the central component is dominant, whereas the outer components strengthen with increasing frequency, producing a flat-topped morphology between 925~MHz and 8.60~GHz.

\textbf{PSR~J1901+0331 (B1859+03):} The profile consists of three components and exhibits pronounced evolution above 2.25~GHz. The central component dominates below 2.25~GHz but weakens at higher frequencies, while the leading component rapidly strengthens and becomes the most prominent feature above 4.405~GHz.

\textbf{PSR~J1901+0435:} Severe scattering prevents the identification of distinct features at 1.25 and 2.25~GHz. At 8.60~GHz, the intrinsic double-peaked profile becomes apparent, with the two components having comparable amplitudes.

\textbf{PSR~J1901$-$0906:} This canonical double-peaked pulsar shows two distinct components connected by bridge emission. While the component separation remains nearly constant between 1.369 and 8.60~GHz, the amplitude ratio evolves with frequency. The trailing component dominates below 2.25~GHz but weakens toward higher frequencies, allowing the leading component to become dominant at 8.60~GHz.

\textbf{PSR~J1902+0615 (B1900+06):} At 410~MHz, the profile is affected by scattering broadening. It appears symmetric at 925~MHz and evolves into a slightly asymmetric, single-peaked profile with a sharper trailing edge, showing modest evolution between 1.25 and 8.60~GHz.

\textbf{PSR~J1903+0135 (B1900+01):} Above 925~MHz, the profile is symmetric and likely consists of three blended components dominated by a strong central feature, with little evolution up to 8.60~GHz.

\textbf{PSR~J1906+0641 (B1904+06):} Above 1.25~GHz, the double-peaked profile is dominated by the trailing component. The bridge emission appears as a partially resolved feature at 1.25~GHz but fades and becomes indiscernible at 8.60~GHz. The amplitude ratio of the two components shows little variation with frequency.

\textbf{PSR~J1909+1102 (B1907+10):} The amplitude ratio of the two components exhibits clear frequency evolution. The trailing component dominates below 2.25~GHz, whereas the leading component becomes the strongest feature above 4.92~GHz.

\textbf{PSR~J1910+0728:} This pulsar exhibits two distinct components. The component separation clearly decreases with increasing frequency, leaving the two components only partially resolved at 8.60~GHz. The trailing component dominates the profile across all frequencies.

\textbf{PSR~J1913$-$0440 (B1911$-$04):} The profile consists of three components and exhibits a moderate frequency evolution. Below 2.25~GHz, the trailing component is dominant, while the leading and central components become resolved at 2.25~GHz. Above 4.85~GHz, the profile clearly shows a triple-peaked structure, with the central component being the strongest.

\textbf{PSR~J1914+0219:} Above 1.25~GHz, the leading component dominates the profile, whereas the trailing component becomes increasingly distinct at higher frequencies.

\textbf{PSR~J1915+1009 (B1913+10):} Below 1.418~GHz, the profile is relatively simple. A blended component, suggested by the shoulder-like structure on the trailing edge of the 1.418 and 2.25~GHz profiles, strengthens with increasing frequency and reaches an amplitude comparable to that of the leading feature at 8.60~GHz.

\textbf{PSR~J1917+1353 (B1915+13):} The profile maintains a relatively simple morphology and shows only a modest frequency evolution between 346~MHz and 8.60~GHz. An additional trailing component appears at 1.25~GHz and is marginally detected at 4.555~GHz.

\textbf{PSR~J1918+1444 (B1916+14):} The profile consists of three components and is dominated by the central one across all frequencies. The weak leading component diminishes toward higher frequencies and is barely discernible at 8.60~GHz.

\textbf{PSR~J1922+1733:} At 1.25~GHz, the profile exhibits two distinct components. The leading component weakens with increasing frequency and becomes indiscernible at 8.60~GHz, while the leading edge of the trailing component seems to strengthen at higher frequencies.

\textbf{PSR~J1932+2220 (B1930+22):} Although the profiles at 408 and 610~MHz have relatively low time resolution, those above 925~MHz display a single-peaked morphology with a shallower trailing edge than the leading edge. Only modest evolution is observed up to 8.60~GHz.

\textbf{PSR~J1946+1805 (B1944+17):} The central component, which dominates the profile below 4.92~GHz, has the steepest spectrum and becomes indiscernible at 8.60~GHz. The 8.60~GHz profile consists of two distinct components, with the trailing one being the strongest.

\textbf{PSR~J1951+4724:} This pulsar was previously detected at frequencies up to 8~GHz by \citet{CCD21}. Its profile shows two partially resolved components at 1.4~GHz \citep{CCD21} and 2.25~GHz. The leading component dominates at all frequencies and remains the only prominent feature at 8.60~GHz.

\textbf{PSR~J1954+2923 (B1952+29):} At 1.25~GHz, the profile resembles, but is narrower than, that of PSR~J0125$-$2327 at a comparable frequency, while showing considerably stronger frequency evolution. The prominent central component seen below 610~MHz rapidly weakens toward higher frequencies. Above 1.25~GHz, the profile becomes double-peaked, with the leading component dominating between 1.25 and 2.25~GHz, while the trailing component becomes the strongest feature above 4.555~GHz.

\textbf{PSR~J1955+5059 (B1953+50):} At 129~MHz, the profile is double-peaked, with the leading peak absent at higher frequencies. Between 610~MHz and 8.60~GHz, the profile remains relatively simple and shows little evolution.

\textbf{PSR~J2002+3217 (B2000+32):} This pulsar exhibits a simple, Gaussian-like profile with no obvious changes between 408~MHz and 8.60~GHz.

\textbf{PSR~J2013+3845 (B2011+38):} The profile is relatively simple and shows little evolution across the observed frequency range.

\textbf{PSR~J2037+3621 (B2035+36):} The profile consists of three distinct components. At 606 and 1418~MHz, the leading component has an amplitude comparable to that of the central component, and it becomes dominant above 2.25~GHz. The trailing component weakens with increasing frequency and is not detected at 8.60~GHz.

\textbf{PSR~J2043+2740:} The profile likely consists of two overlapping components and shows a simple, asymmetric shape with a shallower trailing edge. Aside from a considerable narrowing of the pulse width between 129~MHz and 1.25~GHz, the profile exhibits little frequency evolution.

\textbf{PSR~J2055+3630 (B2053+36):} The profile consists of two components, with the leading component becoming detectable above 925~MHz. The trailing component remains the dominant feature at all frequencies.

\textbf{PSR~J2108+4441 (B2106+44):} Below 1.408~GHz, the profile shows two blended components. Due to the lack of distinct features at higher frequencies, the alignment of profiles above 2.25~GHz with those at lower frequencies may be somewhat uncertain. Nevertheless, the leading edge becomes noticeably shallower at 8.60~GHz.

\textbf{PSR~J2139+2242:} This pulsar exhibits considerable frequency evolution. The resolved components observed at 168~MHz gradually merge with increasing frequency, forming a flat-topped profile at 1.4 and 2.25~GHz. At higher frequencies, the central part of the profile weakens, and the profile evolves into a clearly double-peaked morphology at 4.82 and 8.60~GHz.

\textbf{PSR~J2150+5247 (B2148+52):} At 925~MHz, the profile exhibits two distinct components of comparable amplitude. Observations at 1.25 and 2.25~GHz reveal that the leading component is itself double-peaked; its two substructures merge into a single feature at 8.60~GHz. Although the relative amplitudes of the two main components vary only modestly between 925~MHz and 2.25~GHz, the trailing component becomes noticeably weaker at 8.60~GHz.

\textbf{PSR~J2157+4017 (B2154+40):} Below 408~MHz, the trailing half of the profile is noticeably more extended than the leading half. At frequencies above 925~MHz, the profile becomes asymmetric and likely consists of two blended components, with the leading one being stronger. At 8.60~GHz, these components appear partially resolved.

\textbf{PSR~J2206+6151:} At 2.25~GHz, the profile comprises two partially resolved components dominated by the leading one. At 8.60~GHz, however, the trailing component becomes indiscernible.

\textbf{PSR~J2215+1538:} Two distinct components are visible at 149~MHz, but they merge progressively with increasing frequency and are unresolved at 2.25~GHz. From 2.25 to 8.60~GHz, the profile retains a simple asymmetric shape with a steeper trailing edge.

\textbf{PSR~J2219+4754 (B2217+47):} The frequency evolution of this pulsar is more pronounced above 2.25~GHz than at lower frequencies. While profiles below 2.25~GHz are characterized by a single dominant feature, the 8.60~GHz profile splits into two distinct components, with the trailing component being the stronger one.

\textbf{PSR~J2222$-$0137:} A weak post-cursor is present in the 1.25~GHz profile and appears more prominent at 154~MHz, but it is not detected at 2.25 or 8.60~GHz. The main pulse consists of two components, dominated by the leading one. The trailing component weakens rapidly above 2.25~GHz and becomes undetectable at 8.60~GHz.

\textbf{PSR~J2240+5832:} Above 2.25~GHz, the profiles closely resemble the 1.4~GHz profile reported by \citet{Theureau11}, except that the shoulder emission on the trailing edge becomes progressively less prominent toward higher frequencies.

\textbf{PSR~J2257+5909 (B2255+58):} No distinct profile features are visible below 610~MHz. A new component emerges from the leading edge at 925~MHz and becomes the dominant feature above 2.25~GHz. Meanwhile, the component dominating below 925~MHz steadily weakens with increasing frequency, allowing an additional peak to be resolved on the trailing edge at 4.82 and 8.60~GHz.

\textbf{PSR~J2326+6113 (B2324+60):} The profile consists of two blended components, with the leading one remaining dominant above 606~MHz. As the trailing component weakens with increasing frequency, the profile evolves into a simple asymmetric shape with a shallower trailing edge above 1.42~GHz.

\textbf{PSR~J2330$-$2005 (B2327$-$20):} This pulsar has the lowest mean flux density at 8.60~GHz in our sample. Between 410~MHz and 4.92~GHz, the profile shows little evolution, with the sharp leading component consistently dominating. At 8.60~GHz, the profile has very low S/N, and only the leading component can be discerned.

\textbf{PSR~J2346$-$0609:} The leading component of this canonical double-peaked pulsar dominates the profile between 435~MHz and 8.60~GHz. With increasing frequency, the bridge emission weakens, while the trailing component becomes more prominent.

\end{CJK*}
\end{document}